\documentclass{aa}

\usepackage{graphicx}
\usepackage{txfonts}
\usepackage{lipsum}
\usepackage{subcaption}         
\usepackage{lscape}             
\usepackage{placeins}           
                                
\usepackage[breaklinks=True, colorlinks, citecolor=blue]{hyperref}

\newcommand{\rhocz}[1]{\rho_{\rm crit}(#1)}

\newcommand{\rhoc}{\rho_{\rm crit}}
\newcommand{\mcinqcent}{M_{\rm 500}}
\newcommand{\rcinqcent}{r_{\rm 500}}
\newcommand{\rcinqcentproj}{R_{\rm 500}}
\newcommand{\rhogas}{\rho_{\rm gas}}
\newcommand{\mvir}{\mathcal{M}}
\newcommand{\mvirfinal}{\mathcal{M}_0}
\newcommand{\dd}{\mathrm{d}}
\newcommand{\extlike}{\mathcal{L}_{\rm ext}}
\newcommand{\nelec}{n_{\rm e}}
\newcommand{\nproton}{n_{\rm p}}
\newcommand{\mproton}{m_{\rm p}}
\newcommand{\mue}{\mu_{\rm e}}
\newcommand{\alphaevol}{\tau}
\newcommand{\mbproj}{MBProj2D}

\begin{document}

   \title{The SRG/eROSITA all-sky survey}

   \subtitle{Gas density profiles and universality in the eRASS1 galaxy cluster sample}

   \author{N.~Clerc\inst{1}
        \and
        A.~Liu\inst{2, 3}
        \and
        J.~Sanders\inst{2}
        \and
        E.~Bulbul\inst{2, 4}
        \and
        E.~Artis\inst{2}
        \and
        Y.~E.~Bahar\inst{5}
        \and
        J.~Comparat\inst{2}
        \and
        Z.~Ding\inst{2}
        \and
        V.~Ghirardini\inst{5}
        \and
        S.~Grandis\inst{6}
        \and
        M.~Kluge\inst{2}
        \and
        N.~Malavasi\inst{2}
        \and
        A.~Merloni\inst{2}
        \and
        F.~Pacaud\inst{7}
        \and
        M.~E.~Ramos-Ceja\inst{2}
        \and
        X.~Zhang\inst{2}
        }

   \institute{Univ Toulouse, CNES, CNRS, IRAP, Toulouse, France\\
             \email{nicolas.clerc@cnrs.fr}
            \and
	Max Planck Institute for extraterrestrial Physics, Giessenbachstrasse 1, 85748 Garching, Germany
	\and
	Institute for Frontiers in Astronomy and Astrophysics, Beijing Normal University, Beijing 102206, China
	\and
	Fakult{\"a}t f{\"u}r Physik, LMU M{\"u}nchen, Schellingstr. 4, 80799 M{\"u}nchen, Germany
	\and
	INAF, Osservatorio di Astrofisica e Scienza dello Spazio, Via Piero Gobetti 93/3, 40129, Bologna, Italy
	\and
	Universit{\"a}t Innsbruck, Institut f{\"u}r Astro- und Teilchenphysik, Technikerstr. 25/8, 6020 Innsbruck, Austria
	\and
	Argelander-Institut f{\"u}r Astronomie (AIfA), Universit{\"a}t Bonn, Auf dem H{\"u}gel 71, 53121 Bonn, Germany
	 }

   \date{Received: -- ; Accepted: --}

  \abstract
   {}
   {This study aims to construct a unified or `universal' model representing the hot intracluster gas density profiles and following the growth history of massive halos down to $5\times 10^{13}\,M_{\odot}$ and up to 7\,Gyr in the past.} 
   {We take advantage of the large range of masses and epochs spanned by the galaxy cluster catalogue established from the first eROSITA all-sky survey in X-rays (eRASS1) that benefits from extensive optical follow-up and weak-lensing mass calibration. We construct average mass growth tracks and we follow the evolution of median density profiles along them after rescaling radial coordinates by each cluster's typical radius ($\rcinqcent$). We design a simple parametric model that captures most of the deviations from self-similarity across epochs, radii and mass growth tracks.}
   {Once morphological selection biases are corrected for, none of the mass growth tracks complies with self-similar evolution. We provide the set of parameters that best represents our median trends. We compare our findings to custom implementations of one-dimensional mass accretion models, including a recent model featuring baryon decoupling.}
   {The gas density profiles follow different build-up scenarios whether they form part of poor or massive galaxy clusters. Most massive systems seem to maintain a quasi self-similar structure, except in their core regions that detach from the bulk of the ICM by maintaining either fixed density or growing denser. Lower-mass objects are continuously subject to processes that deplete their gas content, up to the furthest regions explored in this study (2\,$\rcinqcent$).  Except for the highest-mass systems, we are unable to reconcile simple accretion models with our observations. We interpret this finding as an unexpected complexity in non-gravitational processes shaping the gas distribution. Comparisons of our results with past works also reveal striking differences, possibly attributable to our novel use of weak-lensing calibrated masses or to selection biases unaccounted for in either of those studies.}


   \maketitle
	\nolinenumbers

\section{Introduction}

Formation of large-scale structure proceeds by amplification of density inhomogeneities through gravitational infall of matter in the expanding Universe. Galaxy clusters are the last and the most massive collapsed structures, the largest reach masses up to several $10^{15}\,M_{\odot}$ today \citep[e.g.][]{1993BahcallCen, 2022Driver}. Their most massive baryonic constituent represents only about 10--12\% of their total mass \citep{2021Eckert} and is under the form of a hot plasma (the intra-cluster medium or ICM) that has accompanied the infall of Cold Dark Matter (CDM) along the filamentary structure of the cosmic web. Because collisionless dark matter defines almost entirely the gravitational potential, observable properties of the ICM can be explained at first order in terms of a series of continuous infall of fresh gas, progressively elevated to higher and higher temperatures ($10^{7-8}$\,K) as a result of shocks against the comparatively hotter material set into hydrostatic equilibrium within the dark matter potential well \citep[e.g.][]{1997KnightPonman, 2001TozziNorman, 2003Voit}. In this simplified scenario the entropy stratification of the medium implies that each newly accreted shell accumulates baryonic matter on top of previous material \citep{2005Voit}. Such a process mainly involves the scale-free gravitational force, hence it is expected to lead to self-similarity in the gas properties across the range of masses and epochs during which these objects form. The background cosmic density\footnote{In the cosmological model adopted in this study, the mean density in the early stages of structure formation was close to the critical density $\rhoc(z) = 3 H_0^2 E(z)^2/8 \pi G$ with $G$ the gravitation constant.} together with the mass accretion rate then should drive the amount of infalling baryonic matter onto halos, provided the infalling gas mass fraction is constant and universal.

Observations and detailed numerical simulations since long have revealed a much more complex formation history than the preceding idealised scenario suggests. Growth proceeds by a mixture of smooth and clumpy infall, sometimes involving merger events of the most spectacular kind \citep[e.g.][]{2019Gu, 2021Brueggen}.
Active galactic nuclei (AGN) sitting at the centre of galaxies respond to the infalling processed material by releasing vast amounts of energy into the intra-group and -cluster medium in a still incompletely understood `feedback' mechanism \citep[][and references therein]{2012mcnamara, 2022hlavacek} involving strong radiation and powerful jets that in particular carve cavities \citep{2024Pisek} and possibly displace and heat the gas, hence modifying the local, and possibly global, ICM state \citep[e.g.][]{2012Gitti}. While the most massive clusters are able to retain the gas within their deeper potential wells, it is believed a fraction of it is expelled from lower-mass halos due to its hotter, out-of-equilibrium state, so that groups and lower-mass halos end up severely depleted from their hot gas and display lower-than-expected gas mass fractions, as low as $\lesssim$5\% \citep{2009Sun, 2014LeBrun, 2015Lovisari, 2021Oppenheimer, 2022Akino, 2023Ayromlou, 2026Siegel}.

Understanding structure formation necessitates tracking the growth of halos of various final masses\footnote{$\mcinqcent$ is the mass enclosed within a radius $\rcinqcent$ from the cluster centre, such that the mean density within this radius equals 500 times the critical density of the Universe at the redshift of the cluster.} along their formation history. Large hydrodynamical simulations enable such approach \citep[e.g.][]{2025Lucie-Smith} and thus inform on the halo mass scale and epochs where AGN feedback most effectively impacts the hot gas distribution in halos. While individual observations only provide snapshots at several cosmological epochs along our past light-cone, it is possible to draw an averaged picture of structure formation by assembling large samples.
Motivated by the idealised build-up scenario depicted above, gas thermodynamic profiles stand as key tools used to trace the assembly of baryonic matter \citep[e.g][]{2006Croston}. This paper specifically focuses on the ICM density $\rhogas(r)$, $r$ denoting the radial distance from the centre of clusters. Throughout this paper, self-similarity is a short-hand reference to the canonical scaling: $\rhogas(r/\rcinqcent) \propto \rhocz{z}$. This is the purpose of this paper to explore extensions to this simple self-similar model.

Recent observations have led to a picture in which density in the $0.2 < r/\rcinqcent < 0.8$ radial range of massive clusters scales self-similarly in the local Universe, while notable deviations arise in the core and outskirts regions \citep{2019Ghirardini}.  Samples covering larger and larger regions in the mass--redshift space challenge self-similar evolution by showing dependence on mass and radius \citep[e.g.][]{2023Bartalucci, 2023Ettori}. By probing epochs out to 8\,Gyr in the past, \citet{2022Pratt} revealed slight deviations from the self-similar model, notably in the core which evolves differently from the bulk of the gas. This distinction also appears in studies at high X-ray spatial resolution of \citet{2013McDonald, 2021Ruppin} which reinforced the hypothesis of early ($z>1.3$) formation of a massive cluster's core. By statistically tracking clusters along a mass growth trajectory reaching $\mcinqcent \sim 10^{15}\,M_{\odot}$ at redshift $z=0$, these works indicated core properties remain fixed with redshift while matter in the bulk is accumulated and organises self-similarly. In general, self-similar evolution in the $0.2 \lesssim r/\rcinqcent \lesssim 0.8$ region of massive clusters is a finding common to a large body of literature \citep[e.g.][]{2006Vikhlinin, 2008Croston, 2016Mantz, 2017McDonald, 2023Bartalucci}.
In contrast to studies relying on ICM-selected samples, recent results reported in \citet{2026Popesso} use optically-selected groups at $z<0.2$ associated to dynamical mass estimates to infer the evolution of gas profiles in systems of total mass up to $10^{14}\,M_{\odot}$. The stacked X-ray signal indicates that poor clusters and groups may have lost a significant part of their hot gas due to AGN feedback (in addition to fuelling star formation), a key fingerprint being their lower gas concentration and lower gas content in comparison to massive clusters.

This paper complements previous works by exploiting the large catalogue of several thousands galaxy clusters assembled in the course of the first eROSITA X-ray all-sky survey \citep[eRASS1:][]{2024Bulbul}. This X-ray selected sample covers a wide range in halo masses and epochs and it allows one to statistically follow the growth of objects from nearly 8\,Gyr in the past until today along several growth trajectories (i.e.~several final masses). Gas density profiles are extracted directly from eRASS1 X-ray images thanks to the exquisite combination of sensitivity and resolution of the seven telescopes equipping eROSITA \citep{2021Predehl}. We attempt to find a `universal' gas density profile common to all system, that is a unified parametrised model that best explains the wide range of data. This easy to manipulate model then serves as comparison point with other studies and with theoretical predictions.

We present in Sect.~\ref{sect:data} our datasets and binning scheme. Sect.~\ref{sect:model_results} extensively describes the inferred `universal model'. Sect.~\ref{sect:discussion} discusses our results and compares to relevant studies.
Throughout the paper,  $\ln$ expresses natural logarithm, base 10 logarithm writes $\log_{10}$. The underlying cosmology is a flat $\Lambda$CDM model with $\Omega_{\rm m}=0.29$, $\sigma_8=0.8$, $\Omega_{\rm b}=0.047$ and $h = H_0/(100\,\mathrm{km/s/Mpc}) = 0.68$ \citep{2024Ghirardini}. We use $E(z)$, the ratio between the Hubble parameter at redshift $z$ and its present-day value $H_0$, $E(z)^2 = \Omega_{\rm m} (1+z)^3 + (1-\Omega_{\rm m})$.
\section{Data}\label{sect:data}

	\subsection{Parent eRASS1 catalogue and associated datasets}

\begin{figure*}
	\centering
	\begin{tabular}{cc}
		\includegraphics[width=0.5\linewidth]{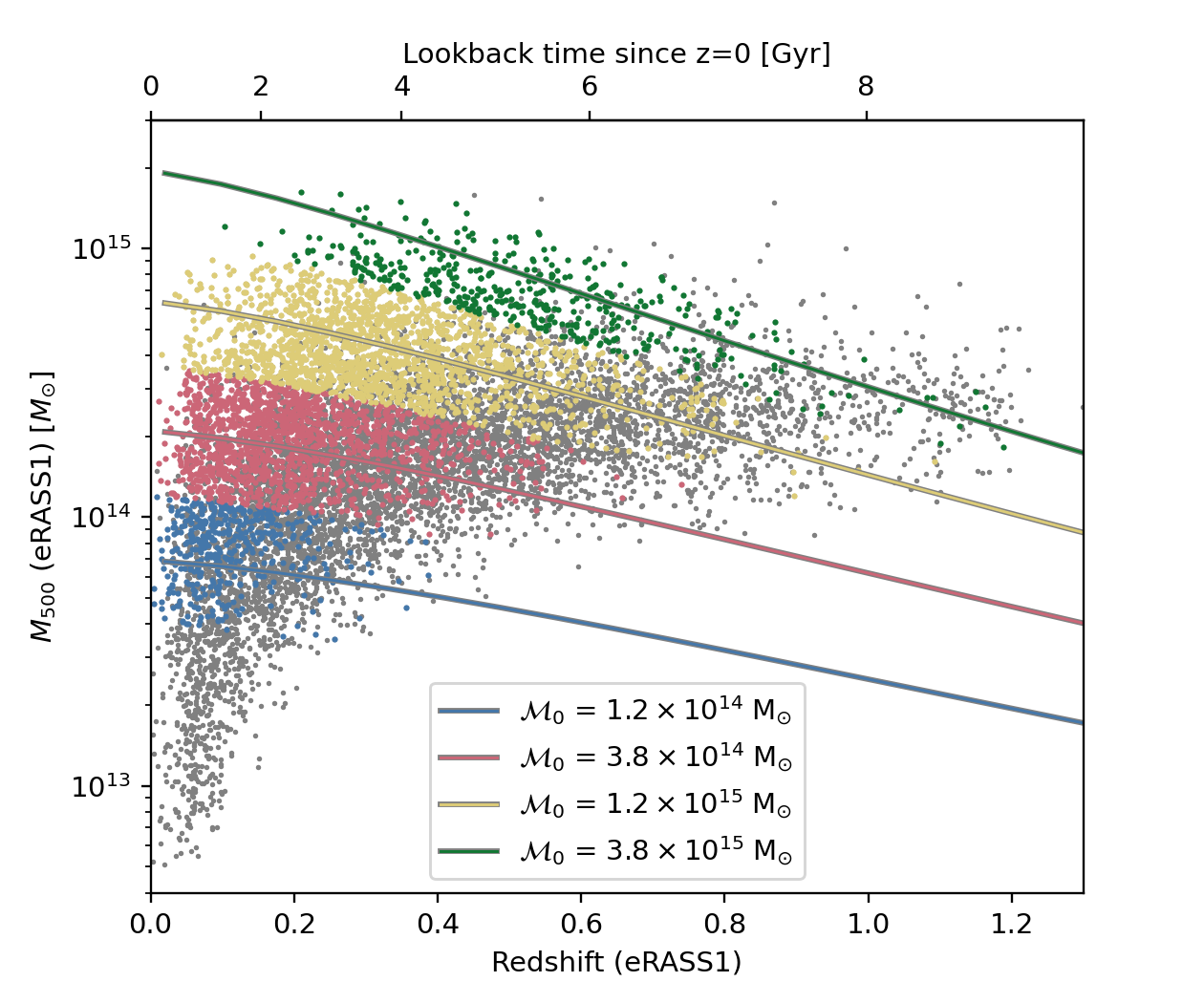} &
		\includegraphics[width=0.5\linewidth]{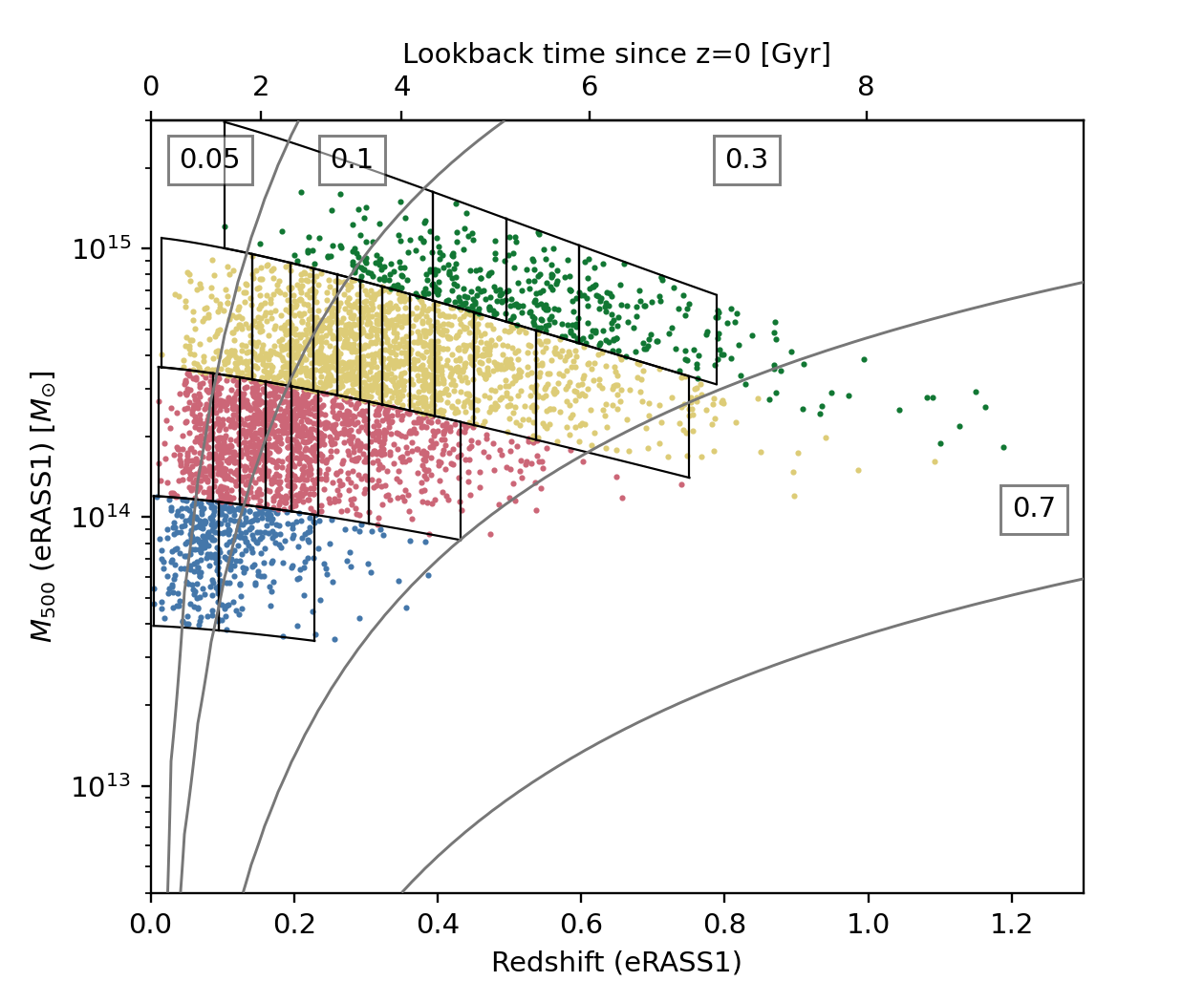} \\
	\end{tabular}
	\caption{Position of eRASS1 galaxy clusters in the mass--redshift space.
	\emph{Left:} the four subsamples relevant to this study are selected along mass growth tracks labelled by the final virial mass $\mvirfinal$. Those tracks are depicted as coloured lines.
	 We select only high signal-to-noise clusters $\extlike>10$ (coloured dots) among the entire list of eRASS1 objects (grey dots).
	\emph{Right:} thin grey lines delimitate regions in the $\mcinqcent-z$ plane where eRASS1 imaging resolution (around $30\arcsec$) is able to resolve a fraction $x=0.05, 0.1, 0.3, 0.7$ of the angular $\rcinqcentproj$ radius of a cluster. Black boxes show the bins designed for the analysis in Sect.~\ref{sect:binning}.}
	\label{fig:sample_mz}
\end{figure*}

This analysis relies on the catalogue of X-ray detected galaxy clusters presented in \citet{2024Bulbul}. The catalogue contains 12\,247 entries, each corresponding to an extended source detected in a 11\,316\,deg$^2$ region located in the western galactic half of the sky and imaged by the eROSITA instrument \citep{2021Predehl} in the $[0.2, 2.3]$\,keV energy range. These sources are identified in optical DESI Legacy Surveys DR10 multicolour data. Redshifts of the X-ray detected clusters are obtained through the red-sequence technique. Their values range between 0.003 and 1.32 with a typical precision $\delta z/(1+z) \lesssim 0.005$ \citep[for $z<0.9$][]{2024Kluge}.
The depth and wide coverage of the survey provide a sample of clusters spanning a large area in the mass-redshift parameter space (Fig.~\ref{fig:sample_mz}).
Combination of data extracted from the X-ray survey with precise redshifts enables deriving fundamental physical quantities for each identified cluster, such as its X-ray luminosity, its surface brightness distribution and an estimate of the temperature of the hot plasma. An estimate of the total mass of these clusters derives from scaling relations relating the X-ray observables (namely the count-rate delivered by these objects onto the eROSITA detectors) to the mass of the host halo $\mcinqcent$. These scaling relations were calibrated using a subset of the entire catalogue for which gravitational shear data is provided by three distinct weak-lensing surveys (KiDS, DES and HSC). The full mass calibration methodology is described in \citet{2024Grandis} and the computation of $\mcinqcent$ probability distribution functions (PDF) is depicted in \citet{2024Bulbul}. The calculation of masses is consistent with the cosmological parameters assumed in this study, that were derived by \citet{2024Ghirardini} from an analysis of the eRASS1 sample.

	\subsection{Definition of subsamples\label{sect:subsamples}}
	
The spread of eRASS1 clusters in the $\mcinqcent$--redshift space (Fig.~\ref{fig:sample_mz}) allows us to construct evolutionary sequences based on the expected mass accretion history (MAH) of matter halos. The semi-analytical model MergerTrees \citep{2014vandenBosch} enables derivation of average MAHs $\mvir(t)/\mvirfinal$ for halos, $\mvir(t)$ being the virial\footnote{This is the mass enclosed inside a radius within which the average density is $\Delta_{\rm vir} \rhoc$ with $\Delta_{\rm vir}(z)$ given by the fitting formula of \citet{1998BryanNorman}. Calculation of halo profiles, enclosed mass and virial overdensities rely on the \textsc{Colossus} library \citep{2018Diemer} and assume a NFW radial density distribution \citep{1997NFW}.} mass at cosmic time $t$ and $\mvirfinal$ the final virial mass at $z=0$. The free parameters in this model were fitted using a numerical cosmological simulation of dark matter halos. A given growth track reflects the merger trees of growing halos in this simulation and at each time it indicates the mass of the most massive progenitor of the descendant halo (usually it is the halo contributing most of the mass of the descendant). Specifying a final ($z=0$) mass $\mvirfinal$ uniquely defines a continuous track $\mcinqcent(z)$ in the mass--redshift space, which we identify in our study to the average mass growth track of a cluster.

We define four bins centred around the growth tracks specified by values $\mvirfinal=0.12, 0.38, 1.2, 3.8 \times 10^{15}\,M_{\odot}$. The bin width is 0.25 in $\log_{10}$ space, ensuring full coverage of the mass-redshift space (Fig.~\ref{fig:sample_mz}, left). We do not include low-mass, low-redshift groups in this analysis and refer to \citet{2024Bahar} for a study of those sources. We label each of the four bins with $\mvirfinal$ and follow evolution along each track using either redshift or equivalently, lookback time since $z=0$.
In order to lower contamination of our X-ray selected sample by non-cluster sources, we impose a cut-off on extent likelihood $\extlike>10$ in the eRASS1 catalogue, leading to less than 3\% contamination by non-cluster sources \citep{2024Bulbul}. Each bin (hereafter `growth track') contains 430, 1459, 1680 and 442 sources, from the least to the most massive respectively.

The angular resolution of the eROSITA all-sky survey images is about 30\,arcsec \citep{2024Merloni} in the energy band of interest. The range of physical scales informing our analysis hits a lower bound at each distinct redshift. The smallest achievable scale in units of the projected $\rcinqcentproj$ radius is determined by the mass and the angular distance of each cluster. Thin lines in Fig.~\ref{fig:sample_mz} (right) represent the loci of values $(\mcinqcent, z)$ where the eRASS1 angular resolution equals $0.05, 0.1, 0.3$ and $0.7$ times the projected $\rcinqcentproj$ radius of a cluster. The typical number of distinct resolution elements available in an image covering the $\rcinqcent$ radial extent of a cluster thus ranges from $1/0.5^2=4$ for the least resolved system to more than $1/0.05^2=400$ for low-redshift ones.
All objects in our sample are resolved at scales above $0.7\,\rcinqcentproj$, and a vast majority at scales beyond $0.3\,\rcinqcentproj$. However our eRASS1 images do resolve the inner core region $r<0.05\,\rcinqcent$ only of the most nearby objects ($z\lesssim 0.1$). 
The outermost radius that can be safely used for the analysis of individual systems slightly depends on each individual source and on its location in the survey, as well on model assumptions. It typically reaches values between $1$ and $2\times\rcinqcent$, higher values being attainable for bright systems.

	\subsection{Extraction of individual gas density profiles\label{sect:individual_profiles}}
	
The measurement of gas thermodynamic quantities follows the approach depicted in \citet{2023Liu} and \citet{2024Bulbul}. It relies on Bayesian model fitting using the \mbproj{} code \citep{2018Sanders}. This tool constructs parametrised models of background-included X-ray images of galaxy clusters with a realistic implementation of instrumental features (PSF, vignetting and energy response). A Markov Chain Monte Carlo (MCMC) process samples the joint posterior distribution combining the usual Poisson likelihood with priors on each model parameter. This analysis uses images in seven contiguous energy bands partitioning the $[0.3, 7.0]$\,keV range, each of size $8\,\rcinqcentproj \times 8\,\rcinqcentproj$ around the detection X-ray centre. Extension towards hard X-rays helps in constraining gas temperature in massive systems. The analysis region is sufficiently large to include significant background emission around each cluster and to provide an estimate of background level at its location. Faint X-ray point-sources detected in the main eRASS1 catalogue are masked and brighter point sources are fitted individually taking into account the energy-dependent PSF model. We assume cluster gas emissivity is spherically symmetric with radial coordinate $r$ (units kpc). Electron density profiles ($\nelec$ in units cm$^{-3}$) are described by a parametric model governed by 6 parameters $n_0, r_s, r_c, \alpha, \beta$ and $\epsilon$:
\begin{equation}\label{eq:vikhlininprofile}
 \nelec^2(r) = n_0^2 \, \frac{(r/r_c)^{-\alpha}}{(1+r^2/r_c^2)^{3 \beta-\alpha/2}} \frac{1}{(1+r^3/r_s^3)^{\epsilon/3}}
\end{equation}
This formula is a simplified version of the one proposed in \citet{2006Vikhlinin}; notably, it does not include a secondary $\beta$-model component for describing the central surface-brightness structure, as such a component cannot be robustly constrained for most clusters given the limited spatial resolution and photon statistics of the eRASS1 data used in this work. Plasma temperature is assumed constant throughout the cluster volume, with one parameter $kT$ (units keV) controlling its average value, and metal abundance is fixed at 0.3 solar \citep{2009Asplund}. The emissivity model is obtained through {\sc XSpec} \citep{1996Arnaud} with the APEC model \citep{2001Smith}. Galactic absorption follows the TBABS model \citep{2000Wilms}, it is parametrised by the hydrogen column density extracted from the HI4PI survey \citep{2016HI4PI}. Each cluster image is modelled individually by considering the associated energy-dependent instrumental responses computed at each source position. The following Gaussian\footnote{$\mathcal{N}(\mu, \sigma)$ indicates a normal distribution centred on $\mu$ with width $\sigma$.} prior distributions apply: $\epsilon \sim \mathcal{N}(0.5, 2)$; $\alpha \sim \mathcal{N}(1, 2)$; $\ln r_s \sim \mathcal{N}(\ln 500, 2.5)$; $\ln r_c \sim \mathcal{N}(\ln 100, 2)$; $\beta \sim \mathcal{N}(2/3, 2)$. Finally $\ln n_0$ follows uniform prior between $-14$ and $5$. As discussed in \citet{2025Sanders}, the choice of a strong prior on $\alpha$ likely induces a bias in the measurement of the inner slope\footnote{Here $\alpha$ corresponds to twice the inner slope of the density profile.}. We discuss this issue in App.~\ref{app:compare_sanders}. The radial coordinate $r$ in Eq.~\ref{eq:vikhlininprofile} is defined with respect to the X-ray centroid whose position is let free in the fit.

The end result of the \mbproj{} analysis is a list of 5000 values sampling the posterior distribution of the 6 parameters describing the electron density. For each cluster it leads to a median density profile and a (posterior) confidence interval around it. It is worth noting that the median density profile does not necessary follow a parametric form such as that in Eq.~\ref{eq:vikhlininprofile}.

\begin{figure}
\centering
            \includegraphics[width=\linewidth]{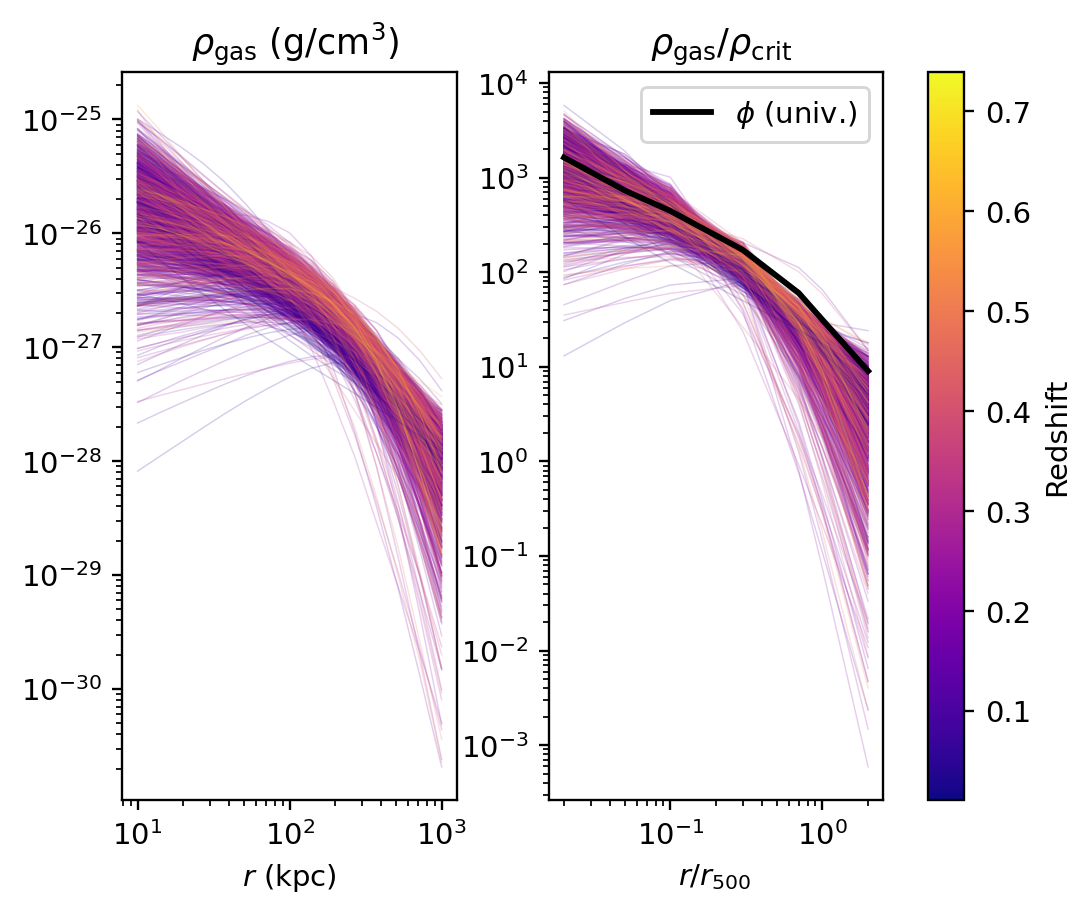}
      \caption{Gas density profiles of the 1459 clusters in the bin $\mvirfinal=3.8\times10^{14}\,M_{\odot}$. Shown is the median of the posterior distribution inferred by the analysis software \mbproj. Colour-coding denotes time evolution along the mass growth track. \emph{Left:} in physical units. \emph{Right:} in normalised units $\rcinqcent$ and $\rhocz{z}$.
      The thick black line shows the `universal' function $\phi(x)$ (Sect.~\ref{sect:model_results}).
}
         \label{fig:profile_lowmass}
\end{figure}

In Fig.~\ref{fig:profile_lowmass} we show the 1459 median profiles constituting the $\mvirfinal = 3.8\times 10^{14}\,M_{\odot}$ track. For clarity purposes, confidence interval around each profile are not displayed in this figure. The first panel displays quantities in physical units, i.e.~$\rhogas = \mue \mproton \nelec$ calculated using the average molecular weight per electron $\mue=1.167$ and $\mproton$ the mass of a proton. The second panel represents profiles in normalised units, that are radius $x=r/\rcinqcent$ and density divided by the critical density $\rhocz{z}$.

	\subsection{Binning and grouping profiles}
	\label{sect:binning}
	
For a given bin $\mvirfinal$, we group clusters along the time axis starting at the lowest-redshift object in the mass bin. The number of objects in each time bin depends on the mass track, it is set to 200, 200, 150 and 100 from the lowest- to the highest-mass track respectively. We discard the furthest epoch (i.e.~, highest redshift) bin as it does not reach the requested number of objects. The resulting time bins are shown as black boxes in Fig.~\ref{fig:sample_mz}.
We then picked six normalised radii $x_i=0.05, 0.1, 0.3, 0.7, 1$ and $2$. They conveniently sample the overall shape of the normalised profiles (e.g.~Fig.~\ref{fig:profile_lowmass}, right).

Central to this analysis is the assumption that all scaled density profiles within a given time bin (and a given growth track) are drawn from the same mean profile with some scatter around it. Therefore, in each bin we assume values of $y_j=\ln (\rhogas/\rhocz{z})$ for any cluster $j$ are distributed according to a single Gaussian probability distribution with parameters $\mu$ and $\Sigma$. We write the log-likelihood of the data as:
\begin{equation}\label{eq:likelihood_musigma}
L\left(\{y_j, \varepsilon_j\} \mathrel{}\middle|\mathrel{} \mu, \Sigma\right) = -\frac{1}{2} \sum_j \ln\left(\varepsilon_i^2+\Sigma^2\right) + \frac{(y_j-\mu)^2}{\varepsilon_j^2+\Sigma^2 }
\end{equation}
In this equation we have introduced $\varepsilon_j$, the symmetrised 68\% uncertainty around $y_j$ as estimated from the 5000 posterior samples issued by \mbproj{}\footnote{We have checked that the 16\% and 84\% quantiles of the posterior gas density profiles are usually symmetric around the median when those profiles are expressed in normalised units.}.
We then sample the posterior distribution of parameters $\mu$ and $\ln \Sigma$ using MCMC \citep{2013emcee}, with flat prior distributions $-5 < \ln \Sigma < 5$ and $-3 < \mu < 9$. We thus obtain a probabilistic distribution for $\mu$ and $\Sigma$. These parameters represent respectively the mean value and the intrinsic dispersion in $\ln( \rhogas/\rhoc )$.

\begin{figure*}
            \includegraphics[width=\linewidth]{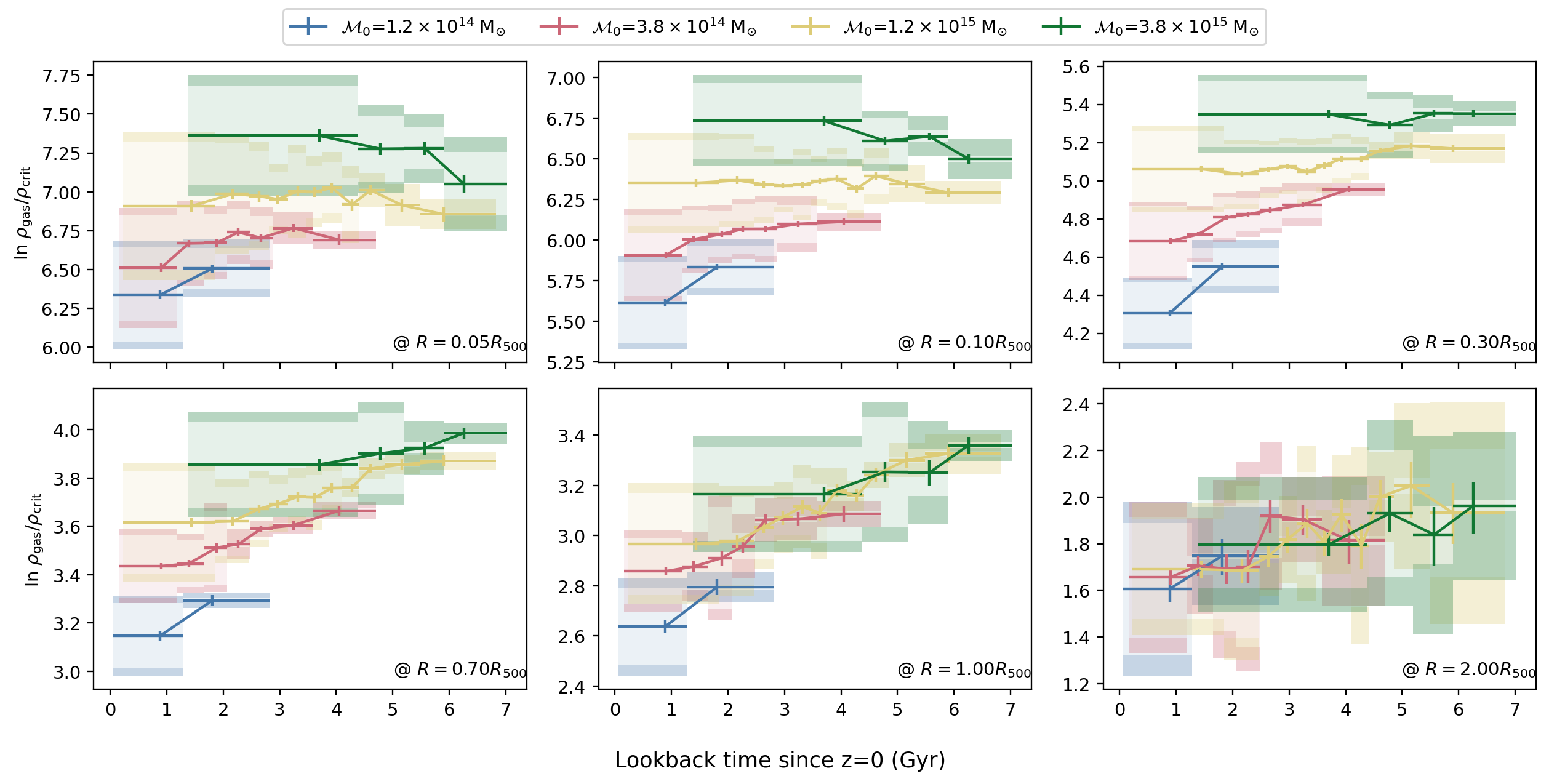}
      \caption{Mean normalised density profile (log) as a function of lookback time, for each growth track $\mvirfinal$ at six probe radii $x_i$ (one for each panel).
      Density profiles are grouped in bins along the time axis, such that each bin contains about 100 to 200 clusters. In each bin we have fit a mean $\mu$ and intrinsic dispersion $\Sigma$ assuming profiles are following a log-normal distribution. The best-fit value for $\mu$ and its associated uncertainty are reported as a coloured cross. The best-fit intrinsic dispersion is represented as shaded rectangles, darker region indicating the 68\% confidence interval.}
         \label{fig:pnormevol}
\end{figure*}

 We repeat the operation for each probe radius $x_i$, each time bin and each growth track. Fig.~\ref{fig:pnormevol} represents all best-fit values ($\mu$, $\Sigma$) together with their 68\% posterior uncertainty. The width of horizontal blocks delimitate bins along the time axis. The error bar around each data point reflects the uncertainty on $\mu$. Shaded rectangles reflect the inferred value of intrinsic scatter $\Sigma$, with darker shading indicating the 68\% confidence interval on $\Sigma$.

For all four mass growth tracks the intrinsic scatter reaches values compatible with zero at high redshifts. This behaviour is a consequence of increased statistical uncertainties in each individual gas profile.There, the \mbproj{} prior information takes over data and it dominates the posterior distribution almost entirely, leading to very similar profiles within a bin.

\section{Model and results}
\label{sect:model_results}

Modelling the observed evolution of ICM density profile along the four mass growth tracks necessitates to account for selection biases in order to properly relate the observed and actual populations of density profiles.

    \subsection{Construction of the intrinsic density model}
    
Following earlier works \citep[e.g.][]{2019Ghirardini, 2022Pratt}, we seek a universal density profile $\phi(x)$ defined in rescaled units, that are $x=r/\rcinqcent$ for the radial coordinate and $\phi = \rhogas/\rhocz{z}$ for the gas density values. Self-similar evolution predicts constant $\phi(x)$ across cluster masses and redshifts, ensuring in particular constant gas mass fractions within $\rcinqcent$.
Since $\phi(x)$ is assumed identical for all clusters at early epochs, regardless of the track under consideration, our model needs to incorporate corrections to the `universal' density profile, that depend on the considered growth track $\mvirfinal$, the epoch along the track (redshift $z$) and the normalised radius $x$.

Specifically, we assume that departure from self-similarity begins at a given epoch $z^{*}$ and scales with $E(z)$ raised to some power $\alphaevol$ \citep[similarly as in e.g.][]{2017McDonald, 2023Ettori}. The trigger epoch $z^{*}$ is distinct from each growth track to the other, hence $z^{*} \equiv z^{*}(\mvirfinal)$. In this model, the strength of departure $\alphaevol$ depends on radial distance $x$; it also differs from each growth track to the other: $\alphaevol \equiv \alphaevol(x, \mvirfinal)$. By construction, $\alphaevol=0$ implies self-similar evolution $\rhogas \propto \rhoc$. Negative $\alphaevol$ values tend to counteract the self-similar decrease in density (when expressed in physical units); in particular, $\alphaevol=-2$ exactly compensates the $\rho_{\rm crit} \propto E(z)^2$ factor; such a value would correspond to a region of constant density, regardless of cosmic epoch.
Assembling together those assumptions allows us to construct a multiplicative correction factor $c$ to account for non self-similar evolution. We write:

\begin{equation}\label{eq:evolution_rate}
    c(x, z, \mvirfinal) =  \left[\dfrac{E(z)}{E\left(z^{*}\right)}\right]^{\alphaevol(x, \mvirfinal)}, \quad \mathrm{for} \, z < z^{*}(\mvirfinal)
\end{equation}

At earlier epochs, i.e.~$z > z^{*}(\mvirfinal)$, the correction factor is set to $c=1$, i.e.~we enforce self-similar evolution at all radii.
In order to reflect the diversity of mechanisms impacting both the core, bulk and outskirts regions of the cluster, we parametrise $\alphaevol$ as a continuous broken linear relation with $p_{\rm in}$ ($p_{\rm out}$) the inner (outer) slope, $x_{\rm m}$ the breaking radius and $\alphaevol_{\rm m} \equiv \alphaevol(x_{\rm m})$:
\begin{equation}\label{eq:strength_alpha}
\alphaevol(x, \mvirfinal) = \left\{
\begin{array}{cl}
p_{\rm in} (x-x_{\rm m}) + \alphaevol_{\rm m} & \mathrm{if \ } x < x_{\rm m} \\
p_{\rm out} (x-x_{\rm m}) + \alphaevol_{\rm m} & \mathrm{if \ } x > x_{\rm m} \\
\end{array}
\right.
\end{equation}
All four coefficients depend on the considered growth track $\mvirfinal$.

The resulting profile associated to clusters evolving along a growth track labelled by $\mvirfinal$ at epoch $z$ thus writes:
\begin{equation}
\label{eq:evolution_equation}
    \rhogas^{\rm m}\left(r \mathrel{};\mathrel{}\mvirfinal, z \right) = c(x, z, \mvirfinal) \; \phi(x) \; \rhocz{z},
\end{equation}
with $c$ given by Eq.~\ref{eq:evolution_rate}.
Setting the epoch $z$ along a given growth track $\mvirfinal$ uniquely specifies the $\mcinqcent$ mass, and thus the $\rcinqcent$ radius needed to relate $r$ and $x$. In the following section we shall discuss how we model scatter around this median profile; the superscript `m' stands for `median profile'.

In practice, we define our universal profile $\phi_i \equiv \phi(x_i)$ at seven distinct locations $x_i = 0.02, 0.05, 0.1, 0.3, 0.7, 1$ and $2$. Then we compute the evolved values at a given redshift and radius following Eq.~\ref{eq:evolution_equation} and finally we interpolate between those values via cubic splines to obtain a profile defined over a complete radial range. The external logarithmic slope (beyond $r=2\,\rcinqcent$) remains fixed\footnote{Consistently with the eROSITA stacking analysis reporting a slope around $-2.7$ at that radius \citep{2026Zhang}.} to $-2.5$ while the inner slope below ($0.02\,\rcinqcent$) is set to $-0.8$. We detail the impact of these choices on our results in App.~\ref{app:choiceslopes}.
Our model contains 27 control parameters in total: seven values defining the universal profile $\phi_i$ at node points $x_i$; four trigger redshifts $z^{*}(\mvirfinal)$, one for each growth track; four distinct sets of values $(p_{\rm in}, p_{\rm out}, x_{\rm m}, \alphaevol_{\rm m})$, one for each track $\mvirfinal$.

    \subsection{Implementation of selection effects}
    \label{sect:selection_effects}

Selection biases relate to the shape and amplitude of gas density profiles, as density distribution governs much of the flux and morphology of an observed image at X-ray wavelengths \citep[e.g.][]{2017AndradeSantos, 2017Rossetti}. The non-negligible level of scatter among density profiles makes the interpretation of our ensemble study sensitive to the implementation of selection biases. We adopt a forward-modelling approach in order to replicate eRASS1 selection effects directly on simulated, scattered profiles.

At each epoch (i.e.,~redshift $z$) and for a given track corresponds a unique value of mass $\mcinqcent$ and radius $\rcinqcent$, i.e.~a unique point in the mass-redshift plane of galaxy clusters (Fig.~\ref{fig:sample_mz}).
We associate each $(\mcinqcent, z)$ to an intrinsic ICM profile, with given radial density profile $\rhogas^{\rm m}(r\mathrel{};\mathrel{}\mvirfinal, z)$ given by Eq.~\ref{eq:evolution_equation} and uniform metallicity fixed at $0.3$ solar metallicity. The plasma uniform temperature is fixed by the mass-temperature relation of \citet{2019Bulbul}, it depends solely on $\mcinqcent$ and redshift.

A certain number $N_{\rm sim}$ density profiles $\rhogas$ are randomly drawn around $\rhogas^{\rm m}$ in order to replicate the observed intrinsic dispersion\footnote{In order to reflect the statistics of the observed data in each time bin and each growth track (Fig.~\ref{fig:pnormevol}) we set $N_{\rm sim}$ so that the expected number of selected objects is about 200 and cap the value at $N_{\rm sim}<2000$ to maintain tractable computation times.}. The log-normal scatter in $\rhogas$ depends on radial distance and we interpolate the values reported by \citet{2022Pratt} at seven radii $x=0.01, 0.021, 0.046, 0.1, 0.215, 0.464, 1$ and extrapolate at $x=2$ by assuming identical value as $x=1$. When drawing random deviations from the median profiles, we ensure neighbouring radial shells are covariant by assuming a correlation length of 1 in $\ln(r/\rcinqcent)$.
We keep identical, uniform temperature and metal abundances among all scattered profiles, equal to that of the median profile.
A standard APEC plasma model provides the emissivity at each location in the ICM for each of the $N_{\rm sim}$ simulated models, which we assume spherically symmetric. We relate gas density profiles and the APEC norm in {\sc XSpec} through the electron number density $\nelec$, given by $\rhogas = \mue \mproton \nelec$, with the proton number density $\nproton = \nelec/1.173$. Using standard numerical quadrature, we perform the Abel transform of the emissivity and obtain a luminosity $L_{X}$ in the $[0.5, 2]$~\,keV band integrated\footnote{Integration in a cylinder infinitely extended along the line of sight.} out to any projected radius.

The selection function model is built following the methodology presented in \citet{2024Clerc}. It is calculated for $\extlike>10$, in order to match our sample selection threshold. It consists in a Gaussian Process classifier adjusted to a training set containing large numbers of simulated ICM images as seen by eROSITA in its first all-sky survey \citep{2022Seppi}. Relevant features in this selection model are: the galaxy cluster luminosity $L_X$ and redshift $z$, the apparent cluster extent $\rcinqcentproj$ (units arcmin) and $c_X = L_X(<0.15\,\rcinqcentproj)/L_X(<\rcinqcentproj)$. These four features capture the main dependence of eRASS1 cluster selection upon surface brightness: indeed $L_X$ and $z$ govern total flux, while $c_X$ and $\rcinqcentproj$ control the surface brightness distribution. In App.~\ref{app:visu_selfunc} (Fig.~\ref{fig:slice_selection_function}) we show a slice of the selection model for a typical cluster with a luminosity $L_X(<\rcinqcent)=10^{44}$\,erg\,s$^{-1}$ at $z=0.3$. Varying the concentration parameter $c_X$ and the apparent $\rcinqcentproj$ radius strongly impacts the probability of including such cluster in the sample. Objects with extremely compact morphologies (low values of $\rcinqcentproj$) are mistaken as point-sources, while highly extended objects are undistinguishable from background fluctuations; hence the low values of selection probability for those. Similarly, at fixed $\rcinqcentproj$, the probability of including a cluster in our sample attains a maximum for a certain concentration $c_X$.

\begin{figure}
   \centering
	   \includegraphics[width=\linewidth]{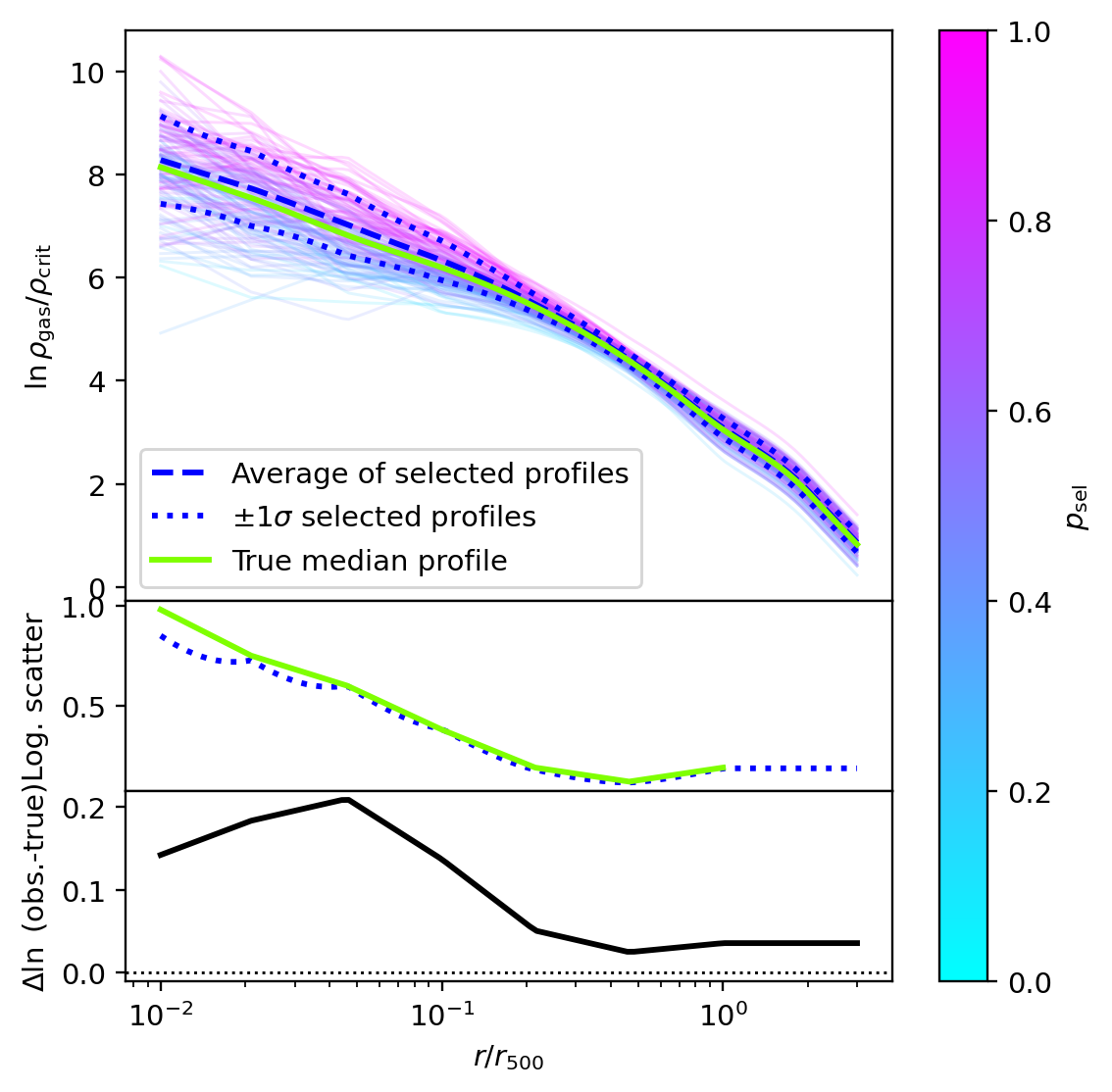}
   \caption{Illustrating the effect of sample selection on a set of synthetic gas density profiles associated with a putative galaxy cluster hosting a total mass $\mcinqcent = 4.5\times10^{14}\,M_{\odot}$ at $z=0.3$. Thin lines represent $N_{\rm sim}=150$ random profiles scattered around the input profile (plain green line). Colour-coding reflects selection probability for each profile. The resulting $p_{\rm sel}$-weighted average profile is shown as a thick dashed line. The middle panel compares the input scatter and the recovered 1-$\sigma$ scatter (dotted blue lines). The bottom panel displays the selection bias (in logarithmic units) in the recovered density profile.}
    \label{fig:example_selection_profile}
\end{figure}

Each of the $N_{\rm sim}$ simulated ICM profiles is associated to a value $p_{\rm sel}$ ranging from 0 to 1 reflecting the probability to have been included in the sample. We derive a `selection-folded' average profile and its associated scatter by weighting the simulated profiles with this individual probability. In general such selection-folded quantities differ noticeably from the input initial density profile and dispersion. Fig.~\ref{fig:example_selection_profile} shows one example of a simulation with $N_{\rm sim} = 150$, leading to $\left(\sum p_{\rm sel}\right) \simeq 90$ selected systems. This example was chosen to highlight the bias induced by selection effects. Flatter profiles are less likely to be selected in our sample, as reported in independent studies \citep[e.g.][]{2026AndreonMoretti}. As a consequence, in central parts ($r \lesssim 0.3\rcinqcent$), the recovered average density profile is biased up to $20\%$. This is sometimes referred to as `cool-core bias' in the literature.
Outside of the core, the bias on the retrieved gas density amounts to a few percent only as a consequence of milder dispersion values, thus lesser impact of selection effects.

    \subsection{Choice of parameters and model description}

Armed with a selection model, we are ready to put constraints on the parametric model governing the median profiles (Eq.~\ref{eq:evolution_equation}). A systematic exploration of the 27-dimension parameter space is out of reach because of high computing costs associated to the projection integrals during calculation of $L_X$ and $c_X$ . This computing time must be multiplied by the number of profile realisations (up to $N_{\rm sim}=2000$) needed to estimate the selection bias at each epoch and each growth track.
We have instead approached our resulting set of parameters manually and the results we present do not constitute a rigorous machine-based fit. To begin with, we obtained a first guess solution by neglecting selection effects and we performed simple least-squares fitting to find the best combination of 27 parameters explaining the observational trends appearing in Fig.~\ref{fig:pnormevol}. In a second step, we have manually adjusted those first-guess parameters to compensate for selection effects. Because selection biases intrinsically depend on the underlying density profiles, this search necessarily involves several iteration loops in order to find a suitable combination of values that passes through observed data.

We show our preferred set of parameters $\phi_i$, $z^{*}, p_{\rm in}, p_{\rm out}, x_{\rm m}$ and $\alphaevol_{\rm m}$ in Tables~\ref{tab:univ_profile} and~\ref{tab:coeff_values}. Because we do not perform a proper fit, we are not delivering uncertainties on these parameters, nor are we showing the degeneracies among them. Thus our model should be considered as a phenomenological rendering of the observed trends.

\begin{table}[h!]
    \centering
    \begin{tabular}{cccccccc}
    \hline\hline
         $x_i$  &	$0.02$	&  $0.05$   &   $0.1$   &   $0.3$   &   $0.7$   &   $1$   & $2$    \\
         \hline
         $\log_{10} \phi(x_i)$	&	$3.2$	&	$2.9$	&	$2.6$	&	$2.2$	&	$1.8$	&	$1.5$	&	$0.95$	\\
         \hline
    \end{tabular}
    \caption{Values of the universal normalised density profile $\phi_i \equiv \phi(x_i)$ at seven node values $x_i=r_i/\rcinqcent$.
    It is the seed for all model density profiles described by Eq.~\ref{eq:evolution_equation}.}
    \label{tab:univ_profile}
\end{table}

\begin{table}[h!]
    \centering
    \begin{tabular}{ccccc}
    \hline\hline
    & \multicolumn{4}{c}{$\mvirfinal \; [10^{15}\, M_{\odot}]$} \\
      &   $0.12$   &   $0.38$   &   $1.2$    &   $3.8$    \\
        \hline
    $z^{*}$ &	$0.6$	&	$0.75$	&	$0.95$	&	$1.35$	\\
    $\mcinqcent^* \; [10^{14}\, M_{\odot}]$	&	0.4	&	0.9	&	1.6	&	1.6	\\
    \hline
    $p_{\rm in}$		&	$0.5$	&	$1.35$	&	$3.0$	&	$3.1$	\\
    $p_{\rm out}$		&	$-1.0$	&	$-0.3$	&	$-0.1$	&	$0.15$	\\
    $x_{\rm m}$		&	$0.7$	&	$0.65$	&	$0.55$	&	$0.53$	\\
    $\alphaevol_{\rm m}$	&	$3.3$	&	$1.85$	&	$1.1$	&	$0.4$	\\
    \hline
    \end{tabular}
    \caption{Values for the redshift $z^{*}$ at which evolution of density profiles departs from self-similar evolution (first row in the table) and the typical mass $\mcinqcent^* \equiv \mcinqcent(z^*)$ (second row).The values of the four coefficients specifying the strength of the departure in Eq.~\ref{eq:strength_alpha} are shown in the last four rows. These are specific to each growth track labelled by $\mvirfinal$.}
    \label{tab:coeff_values}
\end{table}

\begin{figure*}
   \centering
	   \includegraphics[width=\linewidth]{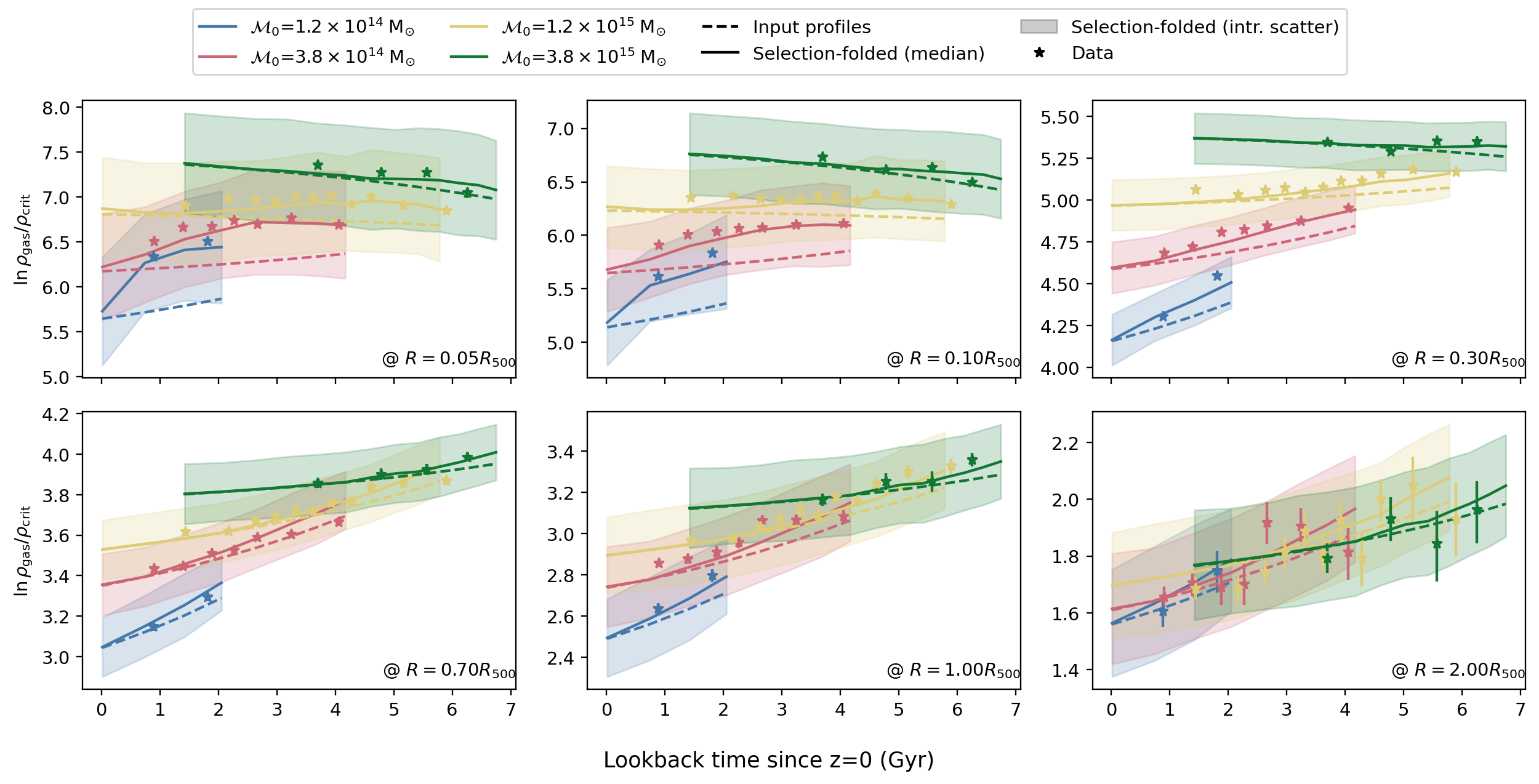}
   \caption{Similar figure as Fig.~\ref{fig:pnormevol}, here showing the outcome of our preferred model.
   The median density profiles are defined by Eq.~\ref{eq:evolution_equation} with coefficients from Tab.~\ref{tab:univ_profile} and~\ref{tab:coeff_values}; they are shown as dashed lines.
   The median density profiles and intrinsic scatter obtained after folding through the sample selection function are shown as plain lines and shaded envelopes respectively. We have tuned coefficients of the model so as to match the data points, shown with stars and error bars and replicated from Fig.~\ref{fig:pnormevol}.}
    \label{fig:simutevol_model}
\end{figure*}

We summarise our results in Fig.~\ref{fig:simutevol_model}; it shows the value of the (log) normalised density as a function of lookback time. Direct application of Eq.~\ref{eq:evolution_equation} provides the intrinsic model input of our simulations, shown in this figure as dashed lines. Folding this model through the sample selection function provides the values as they should be observed (i.e.~selection-biased); these are represented with plain lines.
The manual adjustment of those 27 control parameters was purposely designed to bring a close match between plain lines and data points (star symbols), those being replicated from Fig.~\ref{fig:pnormevol}. Shaded envelopes represent the selection-folded intrinsic scatter predicted by our model.

\begin{figure*}
   \centering
	   \includegraphics[width=\linewidth]{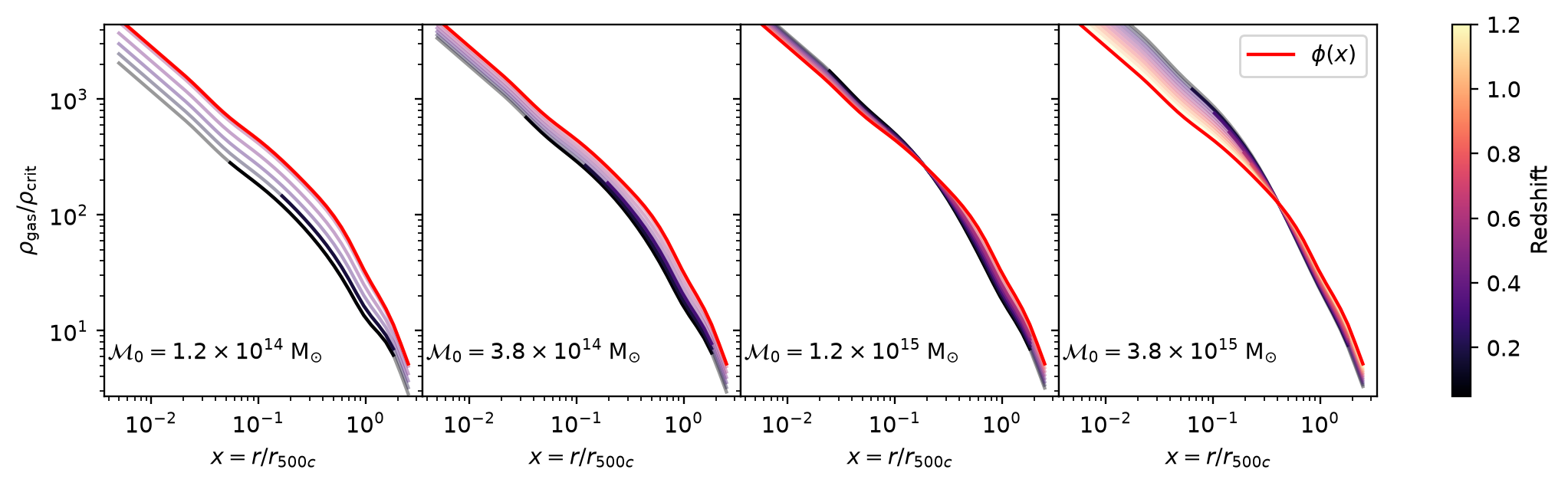}
   \caption{Median density profiles inferred from our preferred model (Eq.~\ref{eq:evolution_equation}, Tabs.~\ref{tab:univ_profile} \&~\ref{tab:coeff_values}). Each panel corresponds to a mass growth track $\mvirfinal$. Colour-coding follows the time evolution of these profiles from early (yellow) to late times (black). The `universal' profile is shown as a red thick line. Portions of curves with pale colours correspond to pure model extrapolations, where our data is not able to directly constrain the model.}
    \label{fig:model_profiles}
\end{figure*}

The prediction of this model is displayed in an explicit form in Fig.~\ref{fig:model_profiles}. In each panel we have also represented the `universal' $\phi(x)$ profile, it being the seed for all other profiles, see Eq.~\ref{eq:evolution_equation}. Because of its limited sensitivity and angular resolution, our data does not cover the entire mass--redshift space (Fig.~\ref{fig:sample_mz}). In Fig.~\ref{fig:model_profiles} we have used lighter colours to indicate pure model extrapolations, which are not directly supported by data.
Similarly, Fig.~\ref{fig:model_profiles_phys} in App.~\ref{app:modelprofilesphys} displays the gas density profiles inferred by our preferred model in physical units, both on the x-axis (radial coordinate) and on the y-axis (units g\,cm$^{-3}$).

\section{Discussion}\label{sect:discussion}

	\subsection{Departures from self-similarity}

Our model relies on the assumption (that is also a constraint) that all density profiles originate from a single form $\phi(r/\rcinqcent)$. This `universal', self-similar profile is supposedly pre-existing at early times until a certain epoch $z^*$. Then, each radial region departs from self-similar evolution by an amount that scales with the cosmic time (Eq.~\ref{eq:evolution_rate}). The typical epoch of the departure $z^*$ is distinct for each growth track (Tab.~\ref{tab:coeff_values}). Under this set of constraints, systems destined to form massive clusters depart earlier from self-similarity than those ending up as low-mass clusters and groups.
Importantly, our data does not probe directly $\phi(x)$ at early times (i.e.~at $z>z^*$), because of the limited redshift and mass selection of our sample. The `universal' profile presented in this work should be seen as a useful parametrisation of all other density profiles, rather than a real feature constrained by our observations.

\begin{figure}
   \centering
	   \includegraphics[width=\linewidth]{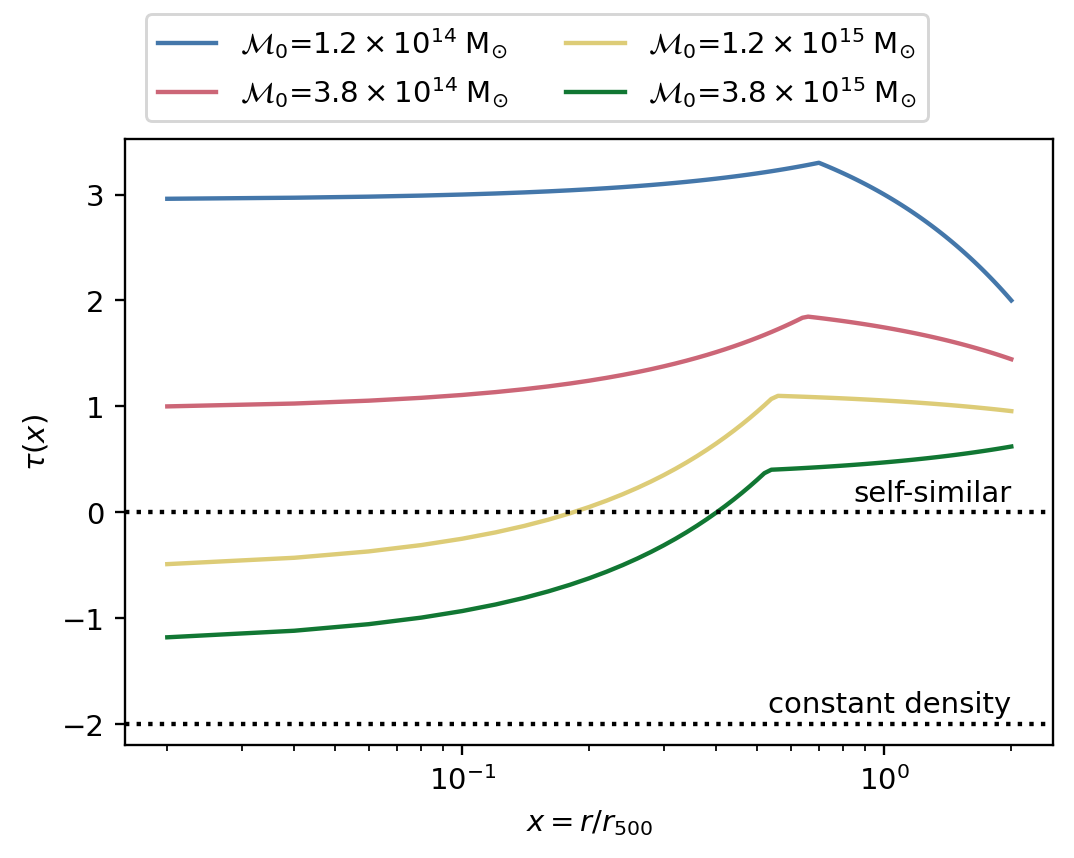}
   \caption{Exponent of the $E(z)^{\alphaevol}$ deviation of the density profiles from self-similarity, as inferred from our preferred combination of model parameters (Tab.~\ref{tab:coeff_values}). A value $\alphaevol=0$ corresponds to self-similar evolution, while $\alphaevol=-2$ would correspond to constant physical density at a certain radius $x$.}
    \label{fig:alphax}
\end{figure}

Based on the coefficients listed in Tab.~\ref{tab:coeff_values} we draw the model $\alphaevol(x)$ in Fig.~\ref{fig:alphax}. The rate of departure from self-similarity (parameter $\alphaevol$) follows a hierarchy among the four growth tracks.
At a given radius (in $\rcinqcent$ units), the physical value of the gas density is always decreasing ($\alphaevol > -2$) and the rate of the decrease is always stronger in systems following a low-mass trajectory than in those destined to become massive clusters.
Only clusters growing along the two most massive tracks host density profiles that switch between slower-than-self-similar ($\alphaevol < 0$) and faster-than-self-similar ($\alphaevol > 0$), the former occurring in the centre and the latter in the bulk of the gas. The transition radius maintaining self-similarity throughout cluster growth is $r \simeq 0.2\, \rcinqcent$ and $\simeq 0.4\, \rcinqcent$ for the $\mvirfinal = 1.2 \times 10^{15}$ and $3.8 \times 10^{15}\,M_{\odot}$ tracks respectively.
Regardless of the selected growth track, the rate of density evolution increases steadily with radius in the central parts of clusters. Past a certain radius ($x_{\rm m}$ in our model), the behaviour differs according to the growth track. In less massive clusters, the rate steeply decreases from its maximum $\alphaevol_{\rm m} = 3.3$ reached at $r \sim 0.7\,\rcinqcent$ to a value $\alphaevol=2$ at $r \sim 2\,\rcinqcent$. In the most massive clusters, the rate keeps increasing with radius, although not as steeply as in the centre.

\begin{figure}
   \centering
	   \includegraphics[width=\linewidth]{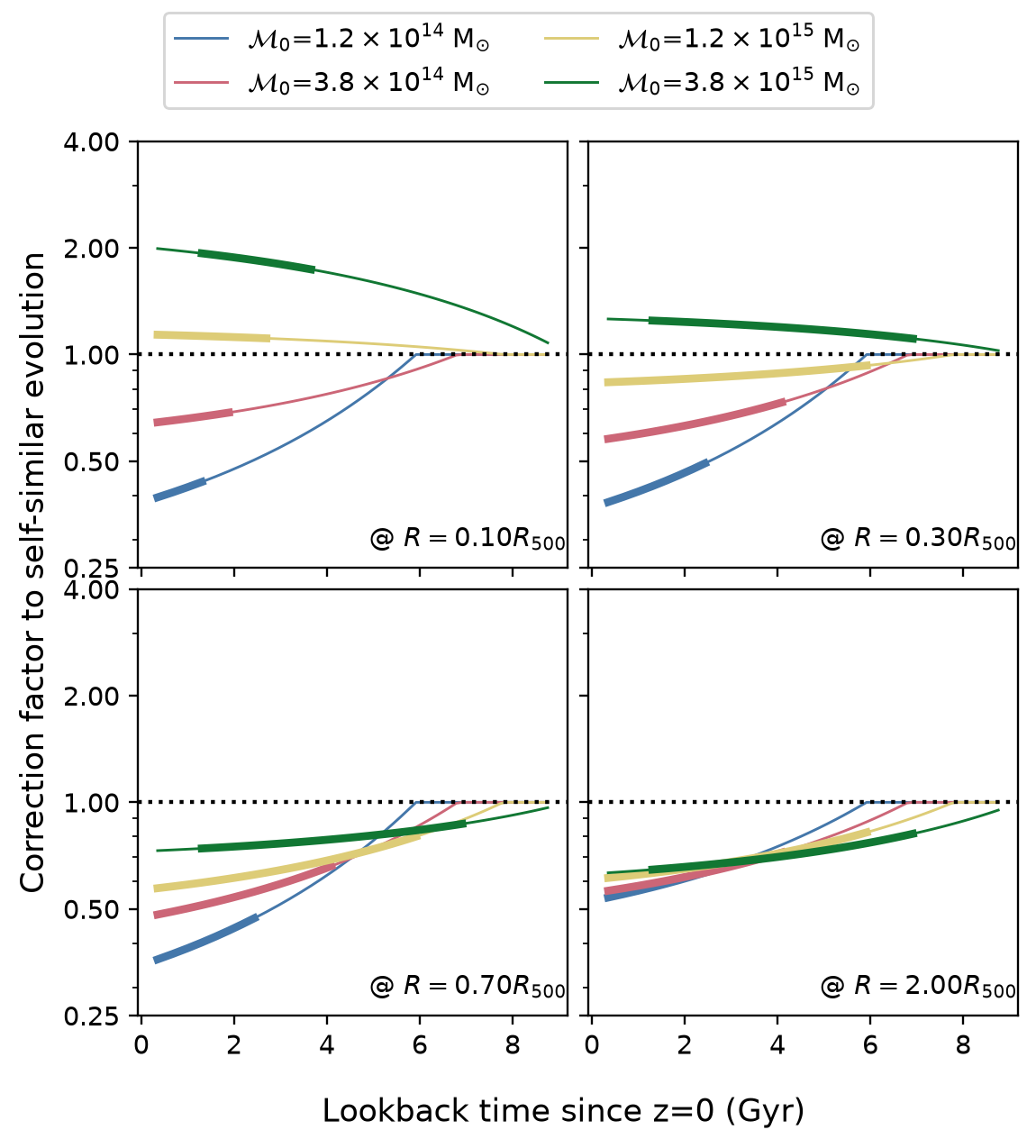}
   \caption{Deviation of model density profiles from self-similar evolution, represented as a function of redshift at four normalised radii. These curves represent the parameter $c(x, z, \mvirfinal)$ in Eq.~\ref{eq:evolution_equation}. Thin lines indicate regions where our model is not robustly constrained by our dataset (extrapolations).}
    \label{fig:correctionfactor_model}
\end{figure}

Fig.~\ref{fig:correctionfactor_model} eases visualisation of those departures for each growth track. It represents the correction factor $c(x, z, \mvirfinal)$ defined in Eq.~\ref{eq:evolution_equation} at four characteristic radii: $0.1$, $0.3$, $0.7$ and $2\,\rcinqcent$ as a function of cosmic time. We have highlighted with thick lines the epochs and radii where our model is effectively constrained by data; thin lines therefore indicate model extrapolation.

	\subsection{Gas masses and gas mass fractions}

Our model enables computation of median gas masses for any galaxy cluster of given mass and at a given redshift, through:
\begin{equation}
\label{eq:gasmass}
M_{\rm gas} (< x \times \rcinqcent) = 4 \pi \rcinqcent^3 \int_0^x x^{\prime 2} \rhogas^{\rm m}(x^{\prime}) \dd x^{\prime}
\end{equation}

\begin{figure}
   \centering
	   \includegraphics[width=\linewidth]{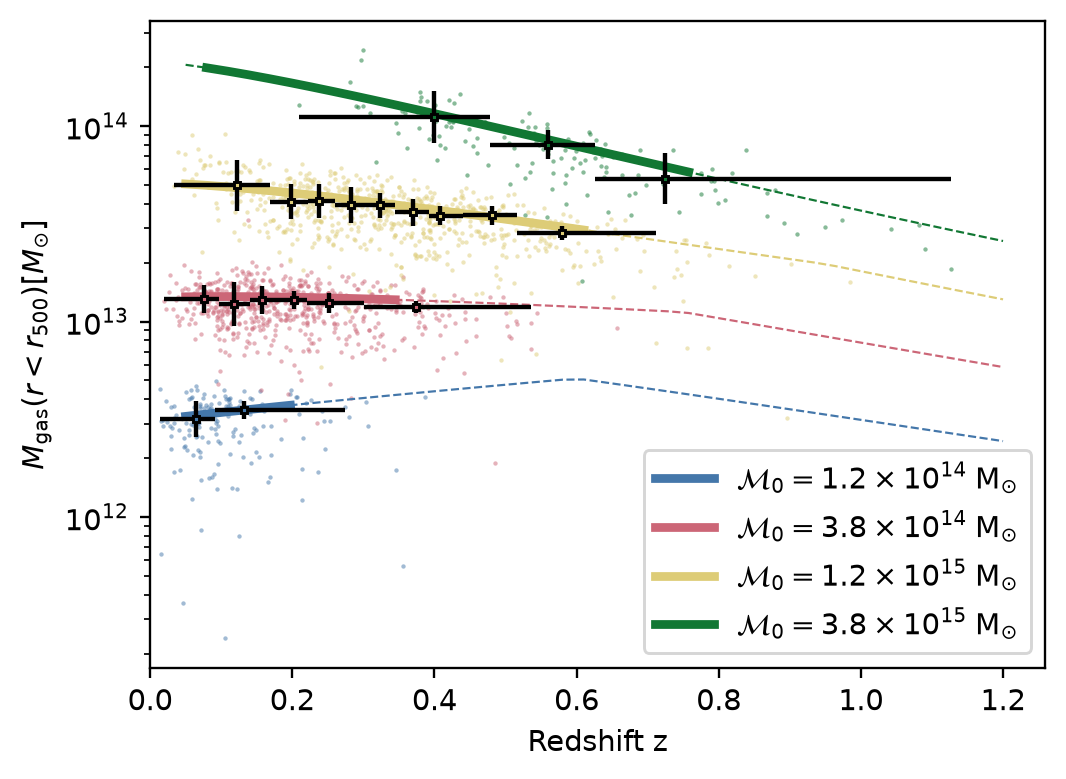}
   \caption{Coloured curves represent the gas mass $M_{\rm gas, 500}$ predicted by our preferred model along the four evolutionary tracks. Dashed lines indicate model extrapolations. Coloured dots stand for gas masses listed in the eRASS1 catalogue, whose average values in redshift bins are shown with large crosses.
   }
    \label{fig:model_mgas}
\end{figure}

We show in Fig.~\ref{fig:model_mgas} the evolution of gas mass along each of the mass accretion tracks. These values are computed within a radius $\rcinqcent$.
We use thick lines in order to clearly differentiate epochs (i.e.~redshifts) at which our dataset contains a sufficient number of systems to effectively constrain our model. Epochs depicted with thin dashed lines therefore rely on extrapolation through Eq.~\ref{eq:evolution_equation}.
The individual gas mass values listed in the eRASS1 catalogue are shown as coloured dots, they are displayed for clusters whose total mass aligns along each track by $\pm 0.1$ in $\log_{10}(M_{500})$. By construction, there is satisfactory agreement between our model and data. This is most easily seen when comparing the mean of the gas masses listed in the catalogue in several bins (large crosses in Fig.~\ref{fig:model_mgas}) with the model prediction (lines). The width of the crosses corresponds to the bin width. The y-position of those crosses corresponds to the average gas mass in each bin and their height to the variance. Both were obtained by accounting for measurement uncertainties (i.e.~we estimated the mean and variance by maximising a likelihood formula similar to Eq.~\ref{eq:likelihood_musigma}) .
Interestingly, the model predicts increasing gas masses $M_{\rm gas, 500}$ along all evolutionary tracks but the low-mass ones. This is due to the strong density depletion at around $r \sim \rcinqcent$ in those low-mass systems. However, this result is only weakly supported by our data, given the limited number of epochs (2) probed in that lowest mass regime.

\begin{figure}
   \centering
	   \includegraphics[width=\linewidth]{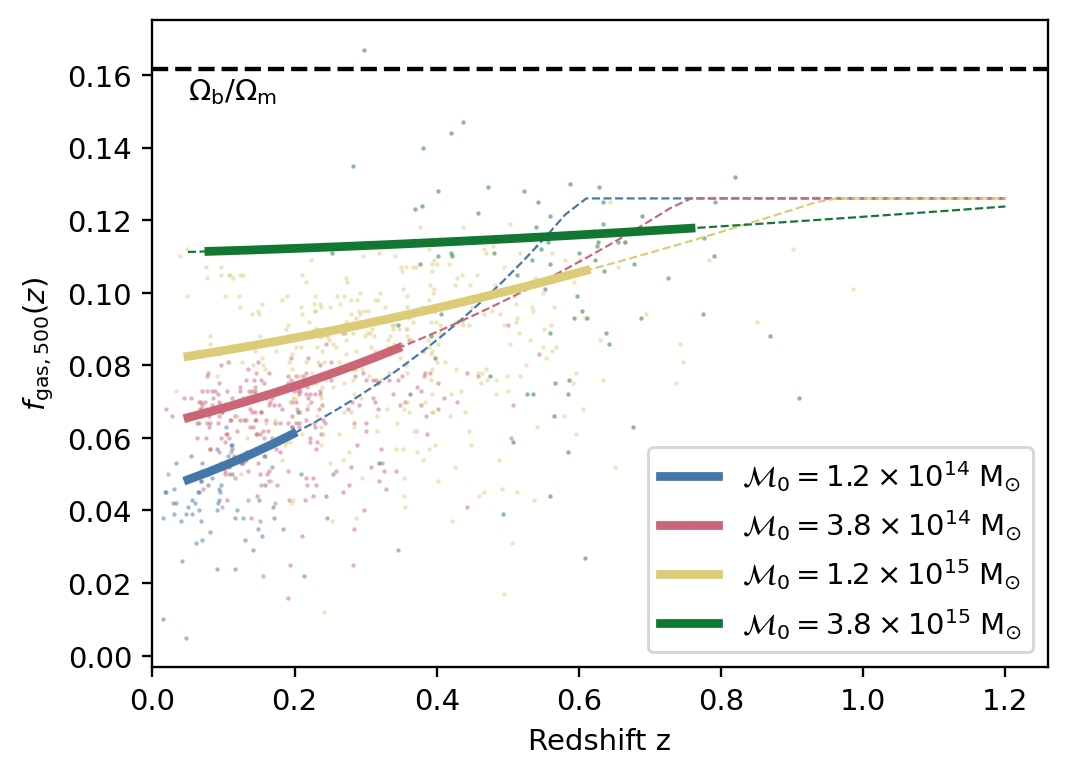}
   \caption{Gas mass fractions $f_{\rm gas}(r<\rcinqcent)$ predicted by our preferred model along each growth track (plain lines). Dashed lines indicate regions where the model is not directly constrained by data. Small dots are individual values extracted from the eRASS1 catalogue.
   }
    \label{fig:model_fgas}
\end{figure}

Gas mass fraction $f_{\rm gas, 500}$ is defined as the ratio between the gas and total mass enclosed within a radius $\rcinqcent$. Our model provides an expected value for $f_{\rm gas}$ along each track $\mvirfinal$ that is corrected from selection effects (Fig.~\ref{fig:model_fgas}). Thin dashed lines indicate regions where the model is not directly constrained by data (i.e.,~model extrapolations).
Dots report the values of $f_{\rm gas, 500}$ computed within $\rcinqcent$ and taken from the eRASS1 catalogue (we omitted error bars for clarity). 
We checked that for each eRASS1 cluster selected to closely align along one of the four model growth tracks $\mvirfinal=0.12$ (resp.~$0.38, 1.2, 3.8$) $\times10^{15}\,M_{\odot}$, the model-predicted gas fraction for this cluster is within the 1-$\sigma$ measurement uncertainty in 83\% (resp.~75\%, 68\%, 58\%) of the cases, see Fig.~\ref{fig:gasfractions_histograms} and details in App.~\ref{app:fgas_details}. In other terms, our model provides estimates of the gas mass fraction in good statistical agreement with the catalogue measurements.

Our model predicts gas fraction within $\rcinqcent$ as high as 12\% in massive clusters and reaching down to 5\% for the least massive objects in the nearby Universe. These values at $z \sim 0$ agree with predictions from the strong feedback model `fgas-8$\sigma$' implemented in FLAMINGO simulations \citep{2025Lucie-Smith}, but late-time trends do not. In our dataset, gas fraction decreases with time, regardless of the selected track, while simulations indicate all halos increase their gas fractions after reaching a typical mass $10^{13}\,M_{\odot}$.

	\subsection{Interpretation: one-dimensional accretion models}

Our data does not favour self-similar evolution (i.e.~$\rhogas \propto \rhoc$) of gas density profiles in the mass and redshift range spanned by the eROSITA all-sky survey. Acknowledgedly, self-similar evolution is not necessarily implied by gravitation-dominated formation of galaxy clusters. Reciprocally, various hydrodynamical simulations incorporating complex gas astrophysics, including AGN feedback, also indicate self-similar evolution of density profiles in massive clusters \citep[e.g.][]{2015Lau, 2024Braspenning}.

In order to clarify the basic expected evolution pattern, we investigated whether a simplified gas accretion model tailored to our sample characteristics is able to explain the observed trends. We built a one-dimensional model for the accretion of gas and dark matter shells by following the equations presented in \citet[][]{2013McCourt}, see also \citet[][]{2023Kempf}. Our modifications to this model are detailed in App.~\ref{app:onedimensional_models}, they implement conditions for weak shock at the shock radius \citep{2003Voit} and preheating of accreted gas, parametrised by a constant entropy value $K_{*}$. We forced total mass growth as a function of time $\mvir(t)$ to follow the growth tracks used throughout this study (Sect.~\ref{sect:subsamples}). In particular the evolution of shape and concentration of total matter profiles consistently follows the \citet{2014vandenBosch} prescription.
Relevant assumptions entering this simplistic model are: a constant gas mass fraction in each accreted shell, always set to $f_{\rm b} = \Omega_{\rm b}/\Omega_{\rm m} = 0.16$; the turnaround radius being fixed at twice the virial radius; hydrostatic equilibrium rearranging gas between each accretion step. 

\begin{figure*}
   \centering
	   \includegraphics[width=\linewidth]{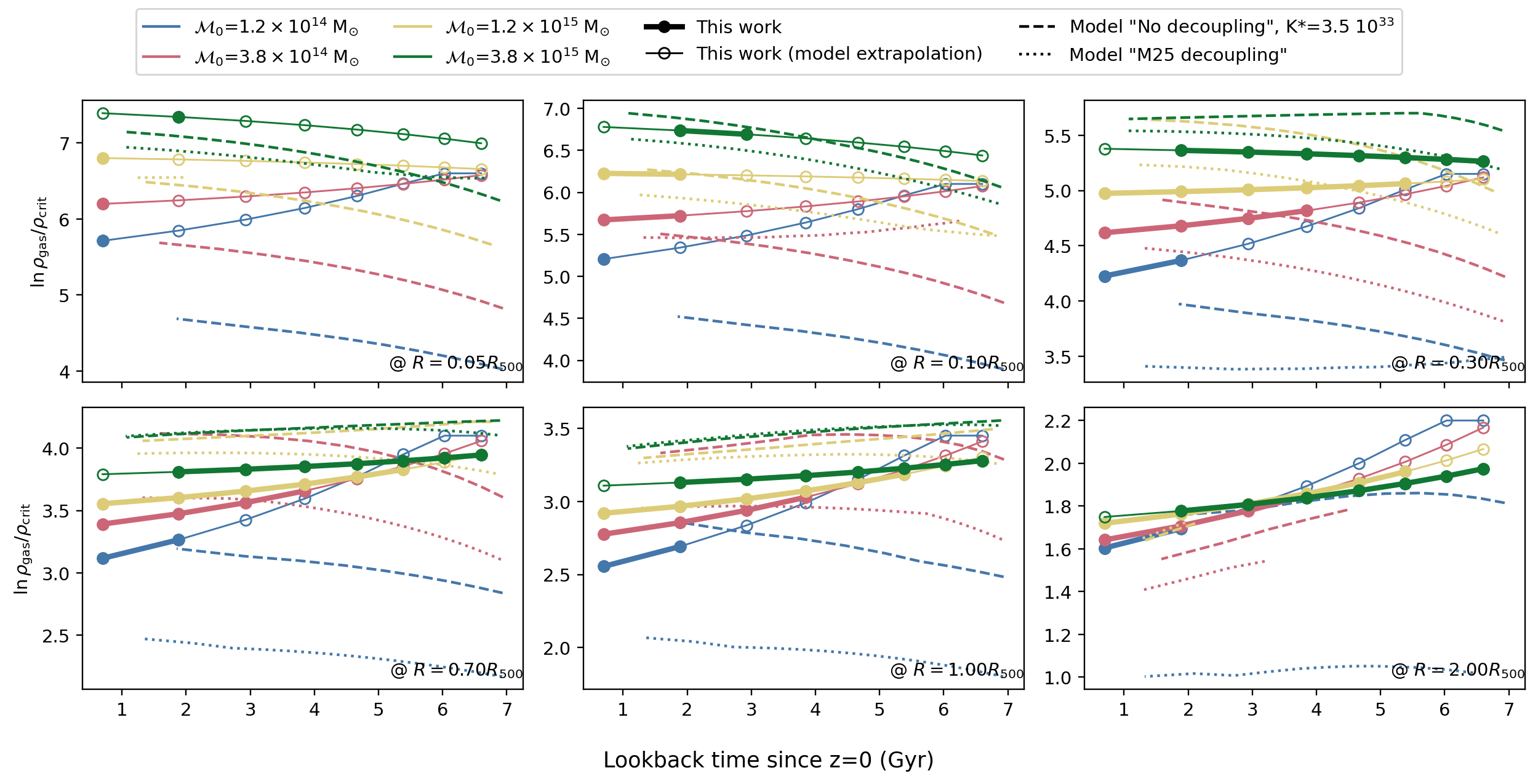}
   \caption{Comparison between the density profiles of our empirical model (Eq.~\ref{eq:evolution_equation}, plain lines and symbols) and predictions from one-dimensional gas accretion models. Dashed lines result from accreting matter shells of constant gas fraction \citep[e.g.][]{2013McCourt} around halos growing along tracks $\mvirfinal$. Dotted lines refers to a `baryon decoupling' model \citep{2025Molendi}.}
    \label{fig:simutevol_model_comparison_1dmodels}
\end{figure*}

Dashed lines in Fig.~\ref{fig:simutevol_model_comparison_1dmodels} show the outcome of this numerical, one-dimensional model, along each growth track. The single free control parameter $K_{*}$ is set to $3.5\times10^{33}$\,erg\,cm$^{2}$\,g$^{-5/3}$ \citep[following arguments presented in][]{2025Molendi}. The result is shown only for radii and epochs at which the cooling time of the gas is greater than the age of the Universe at that epoch, i.e.~where gas radiative losses can be neglected. While the order of magnitude of the predicted gas density matches roughly that of our universal model calibrated on eRASS1 data, there is no clear agreement between observed trends and that accretion model. At best, the evolutionary trends are reproduced for the most massive bin, although those massive clusters are observed with lower gas density than such model predicts. We note however that a closer match with data in the most massive bin is achieved at all radii $x>0.1$ if we replace $f_{\rm b} = \Omega_{\rm b}/\Omega_{\rm m}$ with $f_{\rm b}-f_{*}$ with $f_{*} \simeq 4\%$ in the accretion model, which would express that 25\% of the accreted baryons are not in the hot phase but rather in the form of colder material such as stars (App.~\ref{app:fb_minus_fstar}).

The one-dimensional accretion model depicted above may be further improved by dropping the assumption of constant gas fraction in infalling shells. We implement a version of the so-called `baryon decoupling model' discussed in \citet{2025Molendi}. This accounts for the fact that shells accreted around a halo of a certain $\log_{10}$ mass $l_{\rm m} \pm l_{\sigma}$ have gas fractions lower than $f_{\rm b}$ by a factor $10^{l_{\rm n}}$ (see Eq.~\ref{eq:fgas_decoupling_formula}). Dotted lines in Fig.~\ref{fig:simutevol_model_comparison_1dmodels} show the result obtained after running the model with the best-fit parameters of \citet{2025Molendi}: $l_{\rm m}=13.2$, $l_{\rm n}=-0.7$ and $l_{\sigma}=0.75$, obtained by comparison with the HIGHMZ sample of high-mass clusters. We keep a similar level of preheating $K_{*}$ as previously\footnote{Following \citet{2025Molendi} here we also damp the preheating entropy by a factor $\exp\left(-\mvir_{*}/\mvir\right)$ with $\mvir_{*}=10^{13}\,M_{\odot}$.}. We display the result only in regions of negligible radiative losses.
None of the evolutionary trends predicted by the `baryon decoupling model' does match our observed template, except perhaps in the highest-mass bin. On a positive note though, the density at $z \simeq 0$  in the $\mvirfinal=3.8\times10^{14}\,M_{\odot}$ bin is considerably decreased in comparison to the constant-$f_{\rm gas}$ accretion model, with values being closer to observations. Future work should be dedicated to search for the set of parameters $(l_{\rm m}, l_{\rm n}, l_{\sigma})$ that brings predictions as close as possible to the data. However, it is unlikely the apparent decrease in $f_{\rm gas}$ (Fig.~\ref{fig:model_fgas}) present in our sample can be reproduced with solely the prescription in Eq.~\ref{eq:fgas_decoupling_formula}. Our results call for alternative gas fraction depletion models, possibly involving the impact of late-time AGN heating, a process that is not accounted for in the `baryon decoupling model'.

	\subsection{Phenomenology of the universal density profile}\label{sect:discussion_phenomenology}
While more work is needed to interpret those observational findings in a consistent theoretical framework, we now turn to discussing the phenomenology of our so-called universal model.

Systems growing along the highest-mass track ($\mvirfinal=3.8 \times 10^{15}\,M_{\odot}$) maintain a nearly self-similar profile in the radial range $r \sim [0.3-1]\,\rcinqcent$, with values $\alphaevol$ close to zero, in agreement with earlier studies \citep[e.g.][]{2008Croston, 2016Mantz}. Nevertheless, these massive objects start building a high-density core early during their evolution, at least as early as $z=1.4$. When examined in terms of physical units, our model suggests a nearly constant-density and constant-size core may survive from early times for those massive objects, while matter gets accumulated around it when it grows (Fig.~\ref{fig:model_profiles_phys}, third and fourth panel). Interestingly, clusters in the $\mvirfinal=1.2\times10^{15}\,M_{\odot}$ bin keep quasi-identical physical density profiles throughout their growth, possibly marking a balance regime between gravitational and non-gravitational processes in the formation of these systems. As discussed in Sect.~\ref{sect:discussion_literature} this behaviour in the core resembles that reported in high-resolution \emph{Chandra} analyses \citep[e.g.][]{2013McDonald, 2017McDonald, 2021Ruppin}. 

Lower-mass systems ($\mvirfinal = 1.2 - 3.8 \times 10^{14}\,M_{\odot}$) experience strong negative evolution in their scaled density profiles, as indicated by positive values of $\alphaevol$ in Fig.~\ref{fig:alphax}. The lower the mass, the faster the decrease in density compared to a self-similar expectation, regardless of the considered radial position. Even in core regions the decrease is severe, that is in contrast with higher-mass objects. Such an evolution may be attributed to feedback mechanisms imprinting noticeable gas density depletion throughout the formation of low-mass systems, anywhere in their shallow potential wells. It is worth noting that reconciling such a steep evolution with our postulate of a `universal' profile at large redshifts imposes to trigger those mechanisms relatively late in time -- as late as $z^*=0.6$ lowest-mass bin, albeit this relies only on two epochs. In general, the rate of evolution $\alphaevol$ attains a peak in the bulk regions of clusters (at $x_{\rm m} \sim 0.5 - 0.7$ in terms of $\rcinqcent$); in particular it is faster than in the core ($r \lesssim 0.3\,\rcinqcent$) either due to a enhanced imprint of feedback in these regions or to the shallower potential well not being able to retain the heated medium.

Finally, external regions ($1 \lesssim r/\rcinqcent \lesssim 2$) are located closer to the outskirts where fresh gas is accreted from the cosmic web. In this region, all tracks tend to converge toward a similar value of the self-similarity correction factor $c(x, z, \mvirfinal)$ as shown in the lower-right panel of Fig.~\ref{fig:correctionfactor_model}. This value depends on cosmic time. The increased influence of surrounding large-scale structure, relative to processes occurring within a cluster, may be a reason for the quasi-universal correction to self-similarity.

	\subsection{Comparison to previous observational works}\label{sect:discussion_literature}

\begin{figure*}
   \centering
	   \includegraphics[width=\linewidth]{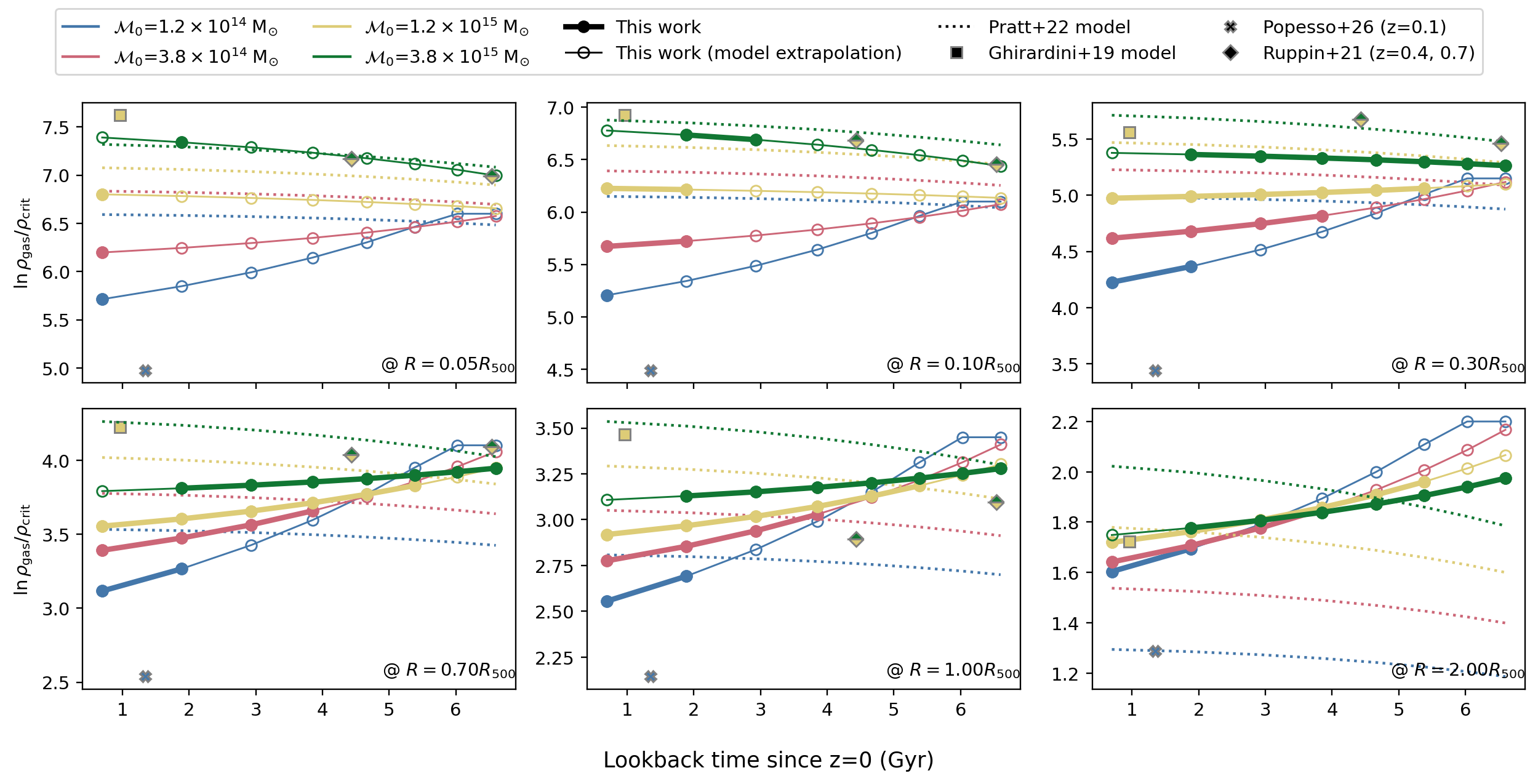}
   \caption{Figure similar to Fig.~\ref{fig:simutevol_model_comparison_1dmodels}, comparing with a selection of gas density models retrieved from observations with \emph{XMM-Newton} \citep{2019Ghirardini, 2022Pratt}, \emph{Chandra} \citep{2021Ruppin} and eROSITA/eFEDS \citep{2026Popesso}.}
    \label{fig:simutevol_model_comparison_literature}
\end{figure*}

Fig.~\ref{fig:simutevol_model_comparison_literature} overlays a selection of gas density profiles obtained from X-ray observations of galaxy clusters and groups in recent works, together with our universal model.

\citet{2019Ghirardini} selected 12 massive clusters in a narrow redshift range $0.04<z<0.1$ in the \emph{Planck} all-sky survey, forming the X-COP sample. The gas density profiles deduced from \emph{XMM-Newton} data scale well with normalised radius and critical density. The mass range of this sample roughly corresponds to our $\mvirfinal=1.2 \times 10^{15}\,M_{\odot}$ bin in the relevant redshift range. We report the value from their best-fit model with a green square marker.
The analysis of 118 clusters selected from X-ray and millimetre-band surveys by \citet{2022Pratt} covers large redshift ($0.05 < z < 1.13$) and mass ($\mcinqcent \sim 0.5-20\times10^{14}\,M_{\odot}$) ranges. We used their best-fit model accounting for evolution in both redshift and mass to obtain the dotted curves in Fig.~\ref{fig:simutevol_model_comparison_literature}. To do so, we computed the value of a cluster mass at each epoch (redshift) along a given track to feed Eq.~(5)--(7) in \citet{2022Pratt}.

Our retrieved densities generally show lower gas density values than these two studies report, regardless of radial position. The evolutionary trends are also reversed at $r > 0.3\,\rcinqcent$. \citet{2022Pratt} derive a positive increase of scaled profiles with mass (at fixed redshift), while our data consistently shows a negative evolution in these regions when following the growth of a halo (Fig.~\ref{fig:correctionfactor_model}).
An explanation for the discrepancy may originate from the values of mass attached to each cluster. Our study relies on weak-lensing calibrated masses in order to draw the growth tracks $\mvirfinal$ and rescale with $\rcinqcent$. On the other hand, \citet{2019Ghirardini} derived masses based on the assumption of hydrostatic equilibrium and \citet{2022Pratt} from a calibrated $Y_X-\mcinqcent$ scaling \citep{2010Arnaud}. Any systematic or trend (with mass, epoch) in either of those mass measurements may result in the observed discrepancy. For instance, underestimated hydrostatic masses would lead to underestimated $\rcinqcent$ scaling values, hence to overestimated gas density values (at fixed $r/\rcinqcent$).

Our results show closer agreement with the \emph{Chandra} analysis by \citet{2021Ruppin} of 67 clusters selected from the South Pole Telescope survey. These objects lie along a mass growth track that is located somewhat between our two higher mass tracks. Fig.~\ref{fig:simutevol_model_comparison_literature} reports the values of their scaled profiles at $z<0.5$ (median $z \simeq 0.4$) and $z>0.5$ (median $z \simeq 0.7$) using two-tone symbols. Remarkably, our evolutionary trends look almost identical at all radii, even though eRASS1-inferred densities still appear generally lower than \emph{Chandra}-derived ones. Interestingly, core densities (below $0.1 \, \rcinqcent$) match well our values in the highest-mass track, reflecting our common finding of a quasi non-evolving core (Sect.~\ref{sect:discussion_phenomenology}).

Finally, we report the eFEDS gas profile measurement for systems forming the highest-mass bin of optically-selected groups by \citet{2026Popesso}, at redshifts around $z \sim 0.1$. These measurements were obtained by stacking the eROSITA X-ray signal around multiple sources. This study benefits from a selection that is independent on ICM signal, hence reducing issues related to X-ray selection. In this case, our eRASS1 density profiles lie above those measurements by a factor $1.6-2$ across the entire radial range.
This additional discrepancy may hint towards our sample still being preferentially biased towards gas-rich systems; conversely, stacking optically-selected groups may suffer from miscentring or other unknown selection effects that bias the signal low. 

	\subsection{Sensitivity to the estimated cluster mass}
	\label{sect:systematics_mass}
The estimated cluster mass $\mcinqcent$ and its associated characteristic radius $\rcinqcent$ play important roles in our analysis. Cluster mass in the eRASS1 catalogue is inferred from a scaling relation between X-ray count-rate and total mass, which includes scatter. This relation is calibrated via a self-consistent weak-lensing analysis \citep{2024Grandis} of a large subset of eRASS1 systems (about 2300). The end product is a probability density function (PDF) for the $\mcinqcent$ value \citep{2024Bulbul}, from which one derives a 68\% confidence interval $[\mcinqcent^L, \mcinqcent^H]$. Throughout this analysis we have identified $\mcinqcent$ with the median of the PDF consistently with the eRASS1 catalogue. Performing our analysis with samples from the PDF of all cluster masses would be too computationally demanding. We show in Fig.~\ref{fig:pnormevol_m500var} the impact of assigning the lower (upper) value $\mcinqcent^L$ ($\mcinqcent^H$) to all clusters simultaneously. Such modification of the mass value only marginally changes the selection of clusters along the four tracks $\mvirfinal$, with $\sim 90\%$ of the population in each track being similar to the fiducial selection. However, the corresponding systematic reduction (increase) in $\rcinqcent$ induces a systematic increase (decrease) of $\rhogas(x \equiv r/\rcinqcent)$, that follows the local slope of the density profile. Therefore, $\mcinqcent^L$ ($\mcinqcent^H$) values lead to systematically higher (lower) values for the scaled density. The variations remain in all cases well within the intrinsic scatter inferred from the fiducial analysis and the overall trends across redshift and track $\mvirfinal$ remain similar.

	\subsection{Sensitivity to the sample signal-to-noise ratio}

Our selection of clusters involves a condition $\extlike > 10$ to reduce the contamination of the sample by non-cluster sources (Sect.~\ref{sect:subsamples}). Because X-ray count-rate and $\extlike$ tightly correlate \citep{2024Bulbul}, this selection also enables a derivation of density profiles by \mbproj{} at high signal-to-noise ratios. We have checked that decreasing the threshold to 6 or increasing it to 12 and 20 does not change the overall trends and orderings displayed in Fig.~\ref{fig:pnormevol}, even though some points in this diagram do slightly shift around their fiducial position. These shifts especially occur at high redshift and low masses and innermost radii, as is expected due to the change in purity levels in the sample and the change in selection function and associated up-scattering of low-surface-brightness systems.
We interpret this relative insensitivity to the exact choice of selection threshold as a robustness test in our study. Grouping clusters in the mass-redshift plane ensures that systems within a given bin are roughly similar in terms of signal-to-noise and characteristics  -- hence they mostly share the same $\extlike$ values and similar error bars on their density profiles -- and the first-order correction scheme (Sect.~\ref{sect:selection_effects}) is sufficient to remove most of the selection biases in each bin.

\section{Conclusions}\label{sect:conclusion}

We have exploited the vast content of the eROSITA first all-sky survey in order to associate intra-cluster (ICM) gas density profiles to massive ($> 5 \times 10^{13}\,M_{\odot}$) halos listed in the eRASS1 cluster catalogue \citep{2024Bulbul}. Thanks to weak-lensing calibrated mass information we have binned galaxy clusters along four average mass growth tracks, in an attempt to follow the build-up of the ICM from $7$\,Gyr in the past until today.
After rescaling radial coordinates by each cluster's $\rcinqcent$ we searched for a median gas density profile representing the observed evolution along a given track at each radius $r < 2\,\rcinqcent$. Our main result is an empirically-derived, 27-parameter model capturing the most salient trends present in 144 independent data points extracted from our eRASS1 data. We have taken particular care in estimating and correcting for known selection biases, especially those biases related to the morphology of X-ray clusters.

This analysis reveals a variety of gas density evolution patterns, depending on the considered track and on the radial position, whether one is looking into the core ($r \lesssim 0.3\,\rcinqcent$), bulk (up to $\rcinqcent$) or outer regions. Most massive systems tend to maintain a nearly self-similar evolution, except in the core where density increases faster. Less massive systems appear to be dramatically impacted by non-gravitational effects depleting their gas density at all radii; they never show a self-similar evolution at any radius.
Our results do not match well to past measurements \citep[e.g.][]{2019Ghirardini, 2022Pratt}, perhaps due to our use of weak-lensing calibrated masses, that are deemed to be less biased than others. Uncorrected for, remaining selection biases could also drive these discrepancies. Nevertheless our results do share some similarities with the \emph{Chandra} study of \citet{2021Ruppin}, notably regarding the evolution trends.
Acknowledging the fact that self-similar evolution may not necessarily be well-described by a mere scaling with critical density, we implemented two simple halo formation models. Neither a simple one-dimensional accretion model with constant gas fraction nor our implementation of the `baryon decoupling model' \citep{2025Molendi} can entirely reproduce the observed trends.
A phenomenological interpretation of our results points the likely impact of feedback processes in shaping the gas distribution in halos of various masses. However, much work is needed to properly interpret those findings in a complete theoretical framework, involving hydrodynamical simulations \citep[e.g.][]{2025Lucie-Smith}.

Limitations in the size and imaging quality of the sample constituting this study make some of our conclusions strongly dependent on model extrapolations; this is especially the case in the lower-mass bin for which only two epochs could be analysed. Future work relying on five-times deeper eRASS:5 data will improve such analysis by increasing the number of systems, by extending the coverage of the mass-redshift plane and by increasing the overall precision of retrieved gas profiles. In particular, increased statistical power should enable constraints on the intrinsic scatter of density profiles in each mass-epoch bin, a critical input to correct for selection biases and to decide for rescaling quantities. Going one step further, deeper data will enable deciphering the origin of intrinsic scatter by splitting analyses into subsamples of various dynamical states, according to values of central gas entropy or cooling time -- i.e.~according to cool-core status. Alternatively, we expect dynamical state indicators sourced externally from X-ray data (e.g.~derived from optical observations) should provide independent ways to pinpoint the origin of scatter among density profiles.

\begin{acknowledgements}
	The authors thank the anonymous referee for providing a thorough report that helped improve the quality of this manuscript.
      NC acknowledges financial support from the Centre national d’études spatiales (CNES), France.
	NC thanks F.~Rincon and J.~M.~Kempf for providing him with a working version of the McCourt+13 model.
	AL acknowledges the support from the National Natural Science Foundation of China (Grant No. 12588202). AL is supported by the China Manned Space Program with grant no. CMS-CSST2025-A04.
      This work is based on data from eROSITA, the soft X-ray instrument aboard SRG, a joint Russian-German science mission supported by the Russian Space Agency (Roskosmos), in the interests of the Russian Academy of Sciences represented by its Space Research Institute (IKI), and the Deutsches Zentrum für Luft- und Raumfahrt (DLR). The SRG spacecraft was built by Lavochkin Association (NPOL) and its subcontractors, and is operated by NPOL with support from the Max Planck Institute for Extraterrestrial Physics (MPE).

The development and construction of the eROSITA X-ray instrument was led by MPE, with contributions from the Dr. Karl Remeis Observatory Bamberg \& ECAP (FAU Erlangen-Nuernberg), the University of Hamburg Observatory, the Leibniz Institute for Astrophysics Potsdam (AIP), and the Institute for Astronomy and Astrophysics of the University of Tübingen, with the support of DLR and the Max Planck Society. The Argelander Institute for Astronomy of the University of Bonn and the Ludwig Maximilians Universität Munich also participated in the science preparation for eROSITA.

The eROSITA data shown here were processed using the eSASS software system developed by the German eROSITA consortium.
\end{acknowledgements}

%
\bibliographystyle{aa} 
\bibliography{biblio} 

@ARTICLE{1993BahcallCen,
       author = {{Bahcall}, Neta A. and {Cen}, Renyue},
        title = "{The Mass Function of Clusters of Galaxies}",
      journal = {\apjl},
         year = 1993,
        month = apr,
       volume = {407},
        pages = {L49},
          doi = {10.1086/186803},
       adsurl = {https://ui.adsabs.harvard.edu/abs/1993ApJ...407L..49B}
}

@INPROCEEDINGS{1996Arnaud,
       author = {{Arnaud}, K.~A.},
        title = "{XSPEC: The First Ten Years}",
    booktitle = {Astronomical Data Analysis Software and Systems V},
         year = 1996,
       editor = {{Jacoby}, George H. and {Barnes}, Jeannette},
       series = {Astronomical Society of the Pacific Conference Series},
       volume = {101},
        month = jan,
        pages = {17},
       adsurl = {https://ui.adsabs.harvard.edu/abs/1996ASPC..101...17A}
}

@ARTICLE{1997KnightPonman,
       author = {{Knight}, P.~A. and {Ponman}, T.~J.},
        title = "{The properties of the hot gas in galaxy groups and clusters from 1D hydrodynamical simulations - I. Cosmological infall models}",
      journal = {\mnras},
         year = 1997,
        month = aug,
       volume = {289},
       number = {4},
        pages = {955-972},
          doi = {10.1093/mnras/289.4.955},
archivePrefix = {arXiv},
       eprint = {astro-ph/9704064},
 primaryClass = {astro-ph},
       adsurl = {https://ui.adsabs.harvard.edu/abs/1997MNRAS.289..955K}
}

@ARTICLE{1997NFW,
       author = {{Navarro}, Julio F. and {Frenk}, Carlos S. and {White}, Simon D.~M.},
        title = "{A Universal Density Profile from Hierarchical Clustering}",
      journal = {\apj},
         year = 1997,
        month = dec,
       volume = {490},
       number = {2},
        pages = {493-508},
          doi = {10.1086/304888},
archivePrefix = {arXiv},
       eprint = {astro-ph/9611107},
 primaryClass = {astro-ph},
       adsurl = {https://ui.adsabs.harvard.edu/abs/1997ApJ...490..493N}
}

@ARTICLE{1998BryanNorman,
       author = {{Bryan}, Greg L. and {Norman}, Michael L.},
        title = "{Statistical Properties of X-Ray Clusters: Analytic and Numerical Comparisons}",
      journal = {\apj},
         year = 1998,
        month = mar,
       volume = {495},
       number = {1},
        pages = {80-99},
          doi = {10.1086/305262},
archivePrefix = {arXiv},
       eprint = {astro-ph/9710107},
 primaryClass = {astro-ph},
       adsurl = {https://ui.adsabs.harvard.edu/abs/1998ApJ...495...80B}
}

@ARTICLE{2000Wilms,
       author = {{Wilms}, J. and {Allen}, A. and {McCray}, R.},
        title = "{On the Absorption of X-Rays in the Interstellar Medium}",
      journal = {\apj},
         year = 2000,
        month = oct,
       volume = {542},
       number = {2},
        pages = {914-924},
          doi = {10.1086/317016},
archivePrefix = {arXiv},
       eprint = {astro-ph/0008425},
 primaryClass = {astro-ph},
       adsurl = {https://ui.adsabs.harvard.edu/abs/2000ApJ...542..914W}
}

@ARTICLE{2001Smith,
       author = {{Smith}, Randall K. and {Brickhouse}, Nancy S. and {Liedahl}, Duane A. and {Raymond}, John C.},
        title = "{Collisional Plasma Models with APEC/APED: Emission-Line Diagnostics of Hydrogen-like and Helium-like Ions}",
      journal = {\apjl},
         year = 2001,
        month = aug,
       volume = {556},
       number = {2},
        pages = {L91-L95},
          doi = {10.1086/322992},
archivePrefix = {arXiv},
       eprint = {astro-ph/0106478},
 primaryClass = {astro-ph},
       adsurl = {https://ui.adsabs.harvard.edu/abs/2001ApJ...556L..91S}
}

@ARTICLE{2001TozziNorman,
       author = {{Tozzi}, Paolo and {Norman}, Colin},
        title = "{The Evolution of X-Ray Clusters and the Entropy of the Intracluster Medium}",
      journal = {\apj},
         year = 2001,
        month = jan,
       volume = {546},
       number = {1},
        pages = {63-84},
          doi = {10.1086/318237},
archivePrefix = {arXiv},
       eprint = {astro-ph/0003289},
 primaryClass = {astro-ph},
       adsurl = {https://ui.adsabs.harvard.edu/abs/2001ApJ...546...63T}
}

@ARTICLE{2003Voit,
       author = {{Voit}, G. Mark and {Balogh}, Michael L. and {Bower}, Richard G. and {Lacey}, Cedric G. and {Bryan}, Greg L.},
        title = "{On the Origin of Intracluster Entropy}",
      journal = {\apj},
         year = 2003,
        month = aug,
       volume = {593},
       number = {1},
        pages = {272-290},
          doi = {10.1086/376499},
archivePrefix = {arXiv},
       eprint = {astro-ph/0304447},
 primaryClass = {astro-ph},
       adsurl = {https://ui.adsabs.harvard.edu/abs/2003ApJ...593..272V}
}

@ARTICLE{2005Voit,
       author = {{Voit}, G. Mark},
        title = "{Tracing cosmic evolution with clusters of galaxies}",
      journal = {Reviews of Modern Physics},
         year = 2005,
        month = apr,
       volume = {77},
       number = {1},
        pages = {207-258},
          doi = {10.1103/RevModPhys.77.207},
archivePrefix = {arXiv},
       eprint = {astro-ph/0410173},
 primaryClass = {astro-ph},
       adsurl = {https://ui.adsabs.harvard.edu/abs/2005RvMP...77..207V}
}

@ARTICLE{2006Croston,
       author = {{Croston}, J.~H. and {Arnaud}, M. and {Pointecouteau}, E. and {Pratt}, G.~W.},
        title = "{An improved deprojection and PSF-deconvolution technique for galaxy-cluster X-ray surface-brightness profiles}",
      journal = {\aap},
         year = 2006,
        month = dec,
       volume = {459},
       number = {3},
        pages = {1007-1019},
          doi = {10.1051/0004-6361:20065795},
archivePrefix = {arXiv},
       eprint = {astro-ph/0608700},
 primaryClass = {astro-ph},
       adsurl = {https://ui.adsabs.harvard.edu/abs/2006A&A...459.1007C}
}

@ARTICLE{2006Vikhlinin,
       author = {{Vikhlinin}, A. and {Kravtsov}, A. and {Forman}, W. and {Jones}, C. and {Markevitch}, M. and {Murray}, S.~S. and {Van Speybroeck}, L.},
        title = "{Chandra Sample of Nearby Relaxed Galaxy Clusters: Mass, Gas Fraction, and Mass-Temperature Relation}",
      journal = {\apj},
         year = 2006,
        month = apr,
       volume = {640},
       number = {2},
        pages = {691-709},
          doi = {10.1086/500288},
archivePrefix = {arXiv},
       eprint = {astro-ph/0507092},
 primaryClass = {astro-ph},
       adsurl = {https://ui.adsabs.harvard.edu/abs/2006ApJ...640..691V}
}

@ARTICLE{2008Croston,
       author = {{Croston}, J.~H. and {Pratt}, G.~W. and {B{\"o}hringer}, H. and {Arnaud}, M. and {Pointecouteau}, E. and {Ponman}, T.~J. and {Sanderson}, A.~J.~R. and {Temple}, R.~F. and {Bower}, R.~G. and {Donahue}, M.},
        title = "{Galaxy-cluster gas-density distributions of the representative XMM-Newton cluster structure survey (REXCESS)}",
      journal = {\aap},
         year = 2008,
        month = aug,
       volume = {487},
       number = {2},
        pages = {431-443},
          doi = {10.1051/0004-6361:20079154},
archivePrefix = {arXiv},
       eprint = {0801.3430},
 primaryClass = {astro-ph},
       adsurl = {https://ui.adsabs.harvard.edu/abs/2008A&A...487..431C}
}

@ARTICLE{2009Asplund,
       author = {{Asplund}, Martin and {Grevesse}, Nicolas and {Sauval}, A. Jacques and {Scott}, Pat},
        title = "{The Chemical Composition of the Sun}",
      journal = {\araa},
         year = 2009,
        month = sep,
       volume = {47},
       number = {1},
        pages = {481-522},
          doi = {10.1146/annurev.astro.46.060407.145222},
archivePrefix = {arXiv},
       eprint = {0909.0948},
 primaryClass = {astro-ph.SR},
       adsurl = {https://ui.adsabs.harvard.edu/abs/2009ARA&A..47..481A}
}

@ARTICLE{2009Sun,
       author = {{Sun}, M. and {Voit}, G.~M. and {Donahue}, M. and {Jones}, C. and {Forman}, W. and {Vikhlinin}, A.},
        title = "{Chandra Studies of the X-Ray Gas Properties of Galaxy Groups}",
      journal = {\apj},
         year = 2009,
        month = mar,
       volume = {693},
       number = {2},
        pages = {1142-1172},
          doi = {10.1088/0004-637X/693/2/1142},
archivePrefix = {arXiv},
       eprint = {0805.2320},
 primaryClass = {astro-ph},
       adsurl = {https://ui.adsabs.harvard.edu/abs/2009ApJ...693.1142S}
}

@ARTICLE{2010Arnaud,
       author = {{Arnaud}, M. and {Pratt}, G.~W. and {Piffaretti}, R. and {B{\"o}hringer}, H. and {Croston}, J.~H. and {Pointecouteau}, E.},
        title = "{The universal galaxy cluster pressure profile from a representative sample of nearby systems (REXCESS) and the Y$_{SZ}$ - M$_{500}$ relation}",
      journal = {\aap},
         year = 2010,
        month = jul,
       volume = {517},
          eid = {A92},
        pages = {A92},
          doi = {10.1051/0004-6361/200913416},
archivePrefix = {arXiv},
       eprint = {0910.1234},
 primaryClass = {astro-ph.CO},
       adsurl = {https://ui.adsabs.harvard.edu/abs/2010A&A...517A..92A}
}

@ARTICLE{2012Gitti,
       author = {{Gitti}, Myriam and {Brighenti}, Fabrizio and {McNamara}, Brian R.},
        title = "{Evidence for AGN Feedback in Galaxy Clusters and Groups}",
      journal = {Advances in Astronomy},
         year = 2012,
        month = jan,
       volume = {2012},
          eid = {950641},
        pages = {950641},
          doi = {10.1155/2012/950641},
archivePrefix = {arXiv},
       eprint = {1109.3334},
 primaryClass = {astro-ph.CO},
       adsurl = {https://ui.adsabs.harvard.edu/abs/2012AdAst2012E...6G}
}

@ARTICLE{2012mcnamara,
       author = {{McNamara}, B.~R. and {Nulsen}, P.~E.~J.},
        title = "{Mechanical feedback from active galactic nuclei in galaxies, groups and clusters}",
      journal = {New Journal of Physics},
         year = 2012,
        month = may,
       volume = {14},
       number = {5},
          eid = {055023},
        pages = {055023},
          doi = {10.1088/1367-2630/14/5/055023},
archivePrefix = {arXiv},
       eprint = {1204.0006},
 primaryClass = {astro-ph.CO},
       adsurl = {https://ui.adsabs.harvard.edu/abs/2012NJPh...14e5023M}
}

@ARTICLE{2013emcee,
       author = {{Foreman-Mackey}, Daniel and {Hogg}, David W. and {Lang}, Dustin and {Goodman}, Jonathan},
        title = "{emcee: The MCMC Hammer}",
      journal = {\pasp},
         year = 2013,
        month = mar,
       volume = {125},
       number = {925},
        pages = {306},
          doi = {10.1086/670067},
archivePrefix = {arXiv},
       eprint = {1202.3665},
 primaryClass = {astro-ph.IM},
       adsurl = {https://ui.adsabs.harvard.edu/abs/2013PASP..125..306F}
}

@ARTICLE{2013McCourt,
       author = {{McCourt}, Michael and {Quataert}, Eliot and {Parrish}, Ian J.},
        title = "{What sets temperature gradients in galaxy clusters? Implications for non-thermal pressure support and mass-observable scaling relations}",
      journal = {\mnras},
         year = 2013,
        month = jun,
       volume = {432},
       number = {1},
        pages = {404-416},
          doi = {10.1093/mnras/stt476},
archivePrefix = {arXiv},
       eprint = {1212.0543},
 primaryClass = {astro-ph.CO},
       adsurl = {https://ui.adsabs.harvard.edu/abs/2013MNRAS.432..404M}
}

@ARTICLE{2013McDonald,
       author = {{McDonald}, M. and {Benson}, B.~A. and {Vikhlinin}, A. and {Stalder}, B. and {Bleem}, L.~E. and {de Haan}, T. and {Lin}, H.~W. and {Aird}, K.~A. and {Ashby}, M.~L.~N. and {Bautz}, M.~W. and {Bayliss}, M. and {Bocquet}, S. and {Brodwin}, M. and {Carlstrom}, J.~E. and {Chang}, C.~L. and {Cho}, H.~M. and {Clocchiatti}, A. and {Crawford}, T.~M. and {Crites}, A.~T. and {Desai}, S. and {Dobbs}, M.~A. and {Dudley}, J.~P. and {Foley}, R.~J. and {Forman}, W.~R. and {George}, E.~M. and {Gettings}, D. and {Gladders}, M.~D. and {Gonzalez}, A.~H. and {Halverson}, N.~W. and {High}, F.~W. and {Holder}, G.~P. and {Holzapfel}, W.~L. and {Hoover}, S. and {Hrubes}, J.~D. and {Jones}, C. and {Joy}, M. and {Keisler}, R. and {Knox}, L. and {Lee}, A.~T. and {Leitch}, E.~M. and {Liu}, J. and {Lueker}, M. and {Luong-Van}, D. and {Mantz}, A. and {Marrone}, D.~P. and {McMahon}, J.~J. and {Mehl}, J. and {Meyer}, S.~S. and {Miller}, E.~D. and {Mocanu}, L. and {Mohr}, J.~J. and {Montroy}, T.~E. and {Murray}, S.~S. and {Nurgaliev}, D. and {Padin}, S. and {Plagge}, T. and {Pryke}, C. and {Reichardt}, C.~L. and {Rest}, A. and {Ruel}, J. and {Ruhl}, J.~E. and {Saliwanchik}, B.~R. and {Saro}, A. and {Sayre}, J.~T. and {Schaffer}, K.~K. and {Shirokoff}, E. and {Song}, J. and {{\v{S}}uhada}, R. and {Spieler}, H.~G. and {Stanford}, S.~A. and {Staniszewski}, Z. and {Stark}, A.~A. and {Story}, K. and {van Engelen}, A. and {Vanderlinde}, K. and {Vieira}, J.~D. and {Williamson}, R. and {Zahn}, O. and {Zenteno}, A.},
        title = "{The Growth of Cool Cores and Evolution of Cooling Properties in a Sample of 83 Galaxy Clusters at 0.3 < z < 1.2 Selected from the SPT-SZ Survey}",
      journal = {\apj},
         year = 2013,
        month = sep,
       volume = {774},
       number = {1},
          eid = {23},
        pages = {23},
          doi = {10.1088/0004-637X/774/1/23},
archivePrefix = {arXiv},
       eprint = {1305.2915},
 primaryClass = {astro-ph.CO},
       adsurl = {https://ui.adsabs.harvard.edu/abs/2013ApJ...774...23M}
}

@ARTICLE{2014LeBrun,
       author = {{Le Brun}, Amandine M.~C. and {McCarthy}, Ian G. and {Schaye}, Joop and {Ponman}, Trevor J.},
        title = "{Towards a realistic population of simulated galaxy groups and clusters}",
      journal = {\mnras},
         year = 2014,
        month = jun,
       volume = {441},
       number = {2},
        pages = {1270-1290},
          doi = {10.1093/mnras/stu608},
archivePrefix = {arXiv},
       eprint = {1312.5462},
 primaryClass = {astro-ph.CO},
       adsurl = {https://ui.adsabs.harvard.edu/abs/2014MNRAS.441.1270L}
}

@ARTICLE{2014vandenBosch,
       author = {{van den Bosch}, Frank C. and {Jiang}, Fangzhou and {Hearin}, Andrew and {Campbell}, Duncan and {Watson}, Douglas and {Padmanabhan}, Nikhil},
        title = "{Coming of age in the dark sector: how dark matter haloes grow their gravitational potential wells}",
      journal = {\mnras},
         year = 2014,
        month = dec,
       volume = {445},
       number = {2},
        pages = {1713-1730},
          doi = {10.1093/mnras/stu1872},
archivePrefix = {arXiv},
       eprint = {1409.2750},
 primaryClass = {astro-ph.GA},
       adsurl = {https://ui.adsabs.harvard.edu/abs/2014MNRAS.445.1713V}
}

@ARTICLE{2015Lau,
       author = {{Lau}, Erwin T. and {Nagai}, Daisuke and {Avestruz}, Camille and {Nelson}, Kaylea and {Vikhlinin}, Alexey},
        title = "{Mass Accretion and its Effects on the Self-similarity of Gas Profiles in the Outskirts of Galaxy Clusters}",
      journal = {\apj},
         year = 2015,
        month = jun,
       volume = {806},
       number = {1},
          eid = {68},
        pages = {68},
          doi = {10.1088/0004-637X/806/1/68},
archivePrefix = {arXiv},
       eprint = {1411.5361},
 primaryClass = {astro-ph.CO},
       adsurl = {https://ui.adsabs.harvard.edu/abs/2015ApJ...806...68L}
}

@ARTICLE{2015Lovisari,
       author = {{Lovisari}, L. and {Reiprich}, T.~H. and {Schellenberger}, G.},
        title = "{Scaling properties of a complete X-ray selected galaxy group sample}",
      journal = {\aap},
         year = 2015,
        month = jan,
       volume = {573},
          eid = {A118},
        pages = {A118},
          doi = {10.1051/0004-6361/201423954},
archivePrefix = {arXiv},
       eprint = {1409.3845},
 primaryClass = {astro-ph.CO},
       adsurl = {https://ui.adsabs.harvard.edu/abs/2015A&A...573A.118L}
}

@ARTICLE{2016HI4PI,
       author = {{HI4PI Collaboration} and {Ben Bekhti}, N. and {Fl{\"o}er}, L. and {Keller}, R. and {Kerp}, J. and {Lenz}, D. and {Winkel}, B. and {Bailin}, J. and {Calabretta}, M.~R. and {Dedes}, L. and {Ford}, H.~A. and {Gibson}, B.~K. and {Haud}, U. and {Janowiecki}, S. and {Kalberla}, P.~M.~W. and {Lockman}, F.~J. and {McClure-Griffiths}, N.~M. and {Murphy}, T. and {Nakanishi}, H. and {Pisano}, D.~J. and {Staveley-Smith}, L.},
        title = "{HI4PI: A full-sky H I survey based on EBHIS and GASS}",
      journal = {\aap},
         year = 2016,
        month = oct,
       volume = {594},
          eid = {A116},
        pages = {A116},
          doi = {10.1051/0004-6361/201629178},
archivePrefix = {arXiv},
       eprint = {1610.06175},
 primaryClass = {astro-ph.GA},
       adsurl = {https://ui.adsabs.harvard.edu/abs/2016A&A...594A.116H}
}

@ARTICLE{2016Mantz,
       author = {{Mantz}, A.~B. and {Allen}, S.~W. and {Morris}, R.~G. and {Schmidt}, R.~W.},
        title = "{Cosmology and astrophysics from relaxed galaxy clusters - III. Thermodynamic profiles and scaling relations}",
      journal = {\mnras},
         year = 2016,
        month = mar,
       volume = {456},
       number = {4},
        pages = {4020-4039},
          doi = {10.1093/mnras/stv2899},
archivePrefix = {arXiv},
       eprint = {1509.01322},
 primaryClass = {astro-ph.CO},
       adsurl = {https://ui.adsabs.harvard.edu/abs/2016MNRAS.456.4020M}
}

@ARTICLE{2017AndradeSantos,
       author = {{Andrade-Santos}, Felipe and {Jones}, Christine and {Forman}, William R. and {Lovisari}, Lorenzo and {Vikhlinin}, Alexey and {van Weeren}, Reinout J. and {Murray}, Stephen S. and {Arnaud}, Monique and {Pratt}, Gabriel W. and {D{\'e}mocl{\`e}s}, Jessica and et al.},
        title = "{The Fraction of Cool-core Clusters in X-Ray versus SZ Samples Using Chandra Observations}",
      journal = {\apj},
         year = 2017,
        month = jul,
       volume = {843},
       number = {1},
          eid = {76},
        pages = {76},
          doi = {10.3847/1538-4357/aa7461},
archivePrefix = {arXiv},
       eprint = {1703.08690},
 primaryClass = {astro-ph.CO},
       adsurl = {https://ui.adsabs.harvard.edu/abs/2017ApJ...843...76A}
}

@ARTICLE{2017McDonald,
       author = {{McDonald}, M. and {Allen}, S.~W. and {Bayliss}, M. and {Benson}, B.~A. and {Bleem}, L.~E. and {Brodwin}, M. and {Bulbul}, E. and {Carlstrom}, J.~E. and {Forman}, W.~R. and {Hlavacek-Larrondo}, J. and {Garmire}, G.~P. and {Gaspari}, M. and {Gladders}, M.~D. and {Mantz}, A.~B. and {Murray}, S.~S.},
        title = "{The Remarkable Similarity of Massive Galaxy Clusters from z {\ensuremath{\sim}} 0 to z {\ensuremath{\sim}} 1.9}",
      journal = {\apj},
         year = 2017,
        month = jul,
       volume = {843},
       number = {1},
          eid = {28},
        pages = {28},
          doi = {10.3847/1538-4357/aa7740},
archivePrefix = {arXiv},
       eprint = {1702.05094},
 primaryClass = {astro-ph.CO},
       adsurl = {https://ui.adsabs.harvard.edu/abs/2017ApJ...843...28M}
}

@ARTICLE{2017Rossetti,
       author = {{Rossetti}, M. and {Gastaldello}, F. and {Eckert}, D. and {Della Torre}, M. and {Pantiri}, G. and {Cazzoletti}, P. and {Molendi}, S.},
        title = "{The cool-core state of Planck SZ-selected clusters versus X-ray-selected samples: evidence for cool-core bias}",
      journal = {\mnras},
         year = 2017,
        month = jun,
       volume = {468},
       number = {2},
        pages = {1917-1930},
          doi = {10.1093/mnras/stx493},
archivePrefix = {arXiv},
       eprint = {1702.06961},
 primaryClass = {astro-ph.CO},
       adsurl = {https://ui.adsabs.harvard.edu/abs/2017MNRAS.468.1917R}
}

@ARTICLE{2018Diemer,
       author = {{Diemer}, Benedikt},
        title = "{COLOSSUS: A Python Toolkit for Cosmology, Large-scale Structure, and Dark Matter Halos}",
      journal = {\apjs},
         year = 2018,
        month = dec,
       volume = {239},
       number = {2},
          eid = {35},
        pages = {35},
          doi = {10.3847/1538-4365/aaee8c},
archivePrefix = {arXiv},
       eprint = {1712.04512},
 primaryClass = {astro-ph.CO},
       adsurl = {https://ui.adsabs.harvard.edu/abs/2018ApJS..239...35D}
}

@ARTICLE{2018Sanders,
       author = {{Sanders}, J.~S. and {Fabian}, A.~C. and {Russell}, H.~R. and {Walker}, S.~A.},
        title = "{Hydrostatic Chandra X-ray analysis of SPT-selected galaxy clusters - I. Evolution of profiles and core properties}",
      journal = {\mnras},
         year = 2018,
        month = feb,
       volume = {474},
       number = {1},
        pages = {1065-1098},
          doi = {10.1093/mnras/stx2796},
archivePrefix = {arXiv},
       eprint = {1705.09299},
 primaryClass = {astro-ph.CO},
       adsurl = {https://ui.adsabs.harvard.edu/abs/2018MNRAS.474.1065S}
}

@ARTICLE{2019Bulbul,
       author = {{Bulbul}, Esra and {Chiu}, I. -Non and {Mohr}, Joseph J. and {McDonald}, Michael and {Benson}, Bradford and {Bautz}, Mark W. and {Bayliss}, Matthew and {Bleem}, Lindsey and {Brodwin}, Mark and {Bocquet}, Sebastian and {Capasso}, Raffaella and {Dietrich}, J{\"o}rg P. and {Forman}, Bill and {Hlavacek-Larrondo}, Julie and {Holzapfel}, W.~L. and {Khullar}, Gourav and {Klein}, Matthias and {Kraft}, Ralph and {Miller}, Eric D. and {Reichardt}, Christian and {Saro}, Alex and {Sharon}, Keren and {Stalder}, Brian and {Schrabback}, Tim and {Stanford}, Adam},
        title = "{X-Ray Properties of SPT-selected Galaxy Clusters at 0.2 < z < 1.5 Observed with XMM-Newton}",
      journal = {\apj},
         year = 2019,
        month = jan,
       volume = {871},
       number = {1},
          eid = {50},
        pages = {50},
          doi = {10.3847/1538-4357/aaf230},
archivePrefix = {arXiv},
       eprint = {1807.02556},
 primaryClass = {astro-ph.CO},
       adsurl = {https://ui.adsabs.harvard.edu/abs/2019ApJ...871...50B}
}

@ARTICLE{2019Ghirardini,
       author = {{Ghirardini}, V. and {Eckert}, D. and {Ettori}, S. and {Pointecouteau}, E. and {Molendi}, S. and {Gaspari}, M. and {Rossetti}, M. and {De Grandi}, S. and {Roncarelli}, M. and {Bourdin}, H. and et al.},
        title = "{Universal thermodynamic properties of the intracluster medium over two decades in radius in the X-COP sample}",
      journal = {\aap},
         year = 2019,
        month = jan,
       volume = {621},
          eid = {A41},
        pages = {A41},
          doi = {10.1051/0004-6361/201833325},
archivePrefix = {arXiv},
       eprint = {1805.00042},
 primaryClass = {astro-ph.CO},
       adsurl = {https://ui.adsabs.harvard.edu/abs/2019A&A...621A..41G}
}

@ARTICLE{2019Gu,
       author = {{Gu}, Liyi and {Akamatsu}, Hiroki and {Shimwell}, Timothy W. and {Intema}, Huib T. and {van Weeren}, Reinout J. and {de Gasperin}, Francesco and {Mernier}, Fran{\c{c}}ois and {Mao}, Junjie and {Urdampilleta}, Igone and {de Plaa}, Jelle and et al.},
        title = "{Observations of a pre-merger shock in colliding clusters of galaxies}",
      journal = {Nature Astronomy},
         year = 2019,
        month = jun,
       volume = {3},
        pages = {838-843},
          doi = {10.1038/s41550-019-0798-8},
archivePrefix = {arXiv},
       eprint = {1906.10285},
 primaryClass = {astro-ph.HE},
       adsurl = {https://ui.adsabs.harvard.edu/abs/2019NatAs...3..838G}
}

@ARTICLE{2020Comparat,
       author = {{Comparat}, Johan and {Eckert}, Dominique and {Finoguenov}, Alexis and {Schmidt}, Robert and {Sanders}, Jeremy S. and {Nagai}, Daisuke and {Lau}, Erwin T. and {K{\"a}} and {fer}, Florian and {Pacaud}, Florian and et al.},
        title = "{Full-sky photon simulation of clusters and active galactic nuclei in the soft X-rays for eROSITA}",
      journal = {The Open Journal of Astrophysics},
         year = 2020,
        month = dec,
       volume = {3},
       number = {1},
          eid = {13},
        pages = {13},
          doi = {10.21105/astro.2008.08404},
archivePrefix = {arXiv},
       eprint = {2008.08404},
 primaryClass = {astro-ph.CO},
       adsurl = {https://ui.adsabs.harvard.edu/abs/2020OJAp....3E..13C}
}

@ARTICLE{2021Brueggen,
       author = {{Br{\"u}ggen}, M. and {Reiprich}, T.~H. and {Bulbul}, E. and {Koribalski}, B.~S. and {Andernach}, H. and {Rudnick}, L. and {Hoang}, D.~N. and {Wilber}, A.~G. and {Duchesne}, S.~W. and {Veronica}, A. and {Pacaud}, F. and {Hopkins}, A.~M. and {Norris}, R.~P. and {Johnston-Hollitt}, M. and {Brown}, M.~J.~I. and {Bonafede}, A. and {Brunetti}, G. and {Collier}, J.~D. and {Sanders}, J.~S. and {Vardoulaki}, E. and {Venturi}, T. and {Kapinska}, A.~D. and {Marvil}, J.},
        title = "{Radio observations of the merging galaxy cluster system Abell 3391-Abell 3395}",
      journal = {\aap},
         year = 2021,
        month = mar,
       volume = {647},
          eid = {A3},
        pages = {A3},
          doi = {10.1051/0004-6361/202039533},
archivePrefix = {arXiv},
       eprint = {2012.08775},
 primaryClass = {astro-ph.HE},
       adsurl = {https://ui.adsabs.harvard.edu/abs/2021A&A...647A...3B}
}

@ARTICLE{2021Eckert,
       author = {{Eckert}, Dominique and {Gaspari}, Massimo and {Gastaldello}, Fabio and {Le Brun}, Amandine M.~C. and {O'Sullivan}, Ewan},
        title = "{Feedback from Active Galactic Nuclei in Galaxy Groups}",
      journal = {Universe},
         year = 2021,
        month = may,
       volume = {7},
       number = {5},
          eid = {142},
        pages = {142},
          doi = {10.3390/universe7050142},
archivePrefix = {arXiv},
       eprint = {2106.13259},
 primaryClass = {astro-ph.GA},
       adsurl = {https://ui.adsabs.harvard.edu/abs/2021Univ....7..142E}
}

@ARTICLE{2021Oppenheimer,
       author = {{Oppenheimer}, Benjamin D. and {Babul}, Arif and {Bah{\'e}}, Yannick and {Butsky}, Iryna S. and {McCarthy}, Ian G.},
        title = "{Simulating Groups and the IntraGroup Medium: The Surprisingly Complex and Rich Middle Ground between Clusters and Galaxies}",
      journal = {Universe},
         year = 2021,
        month = jun,
       volume = {7},
       number = {7},
          eid = {209},
        pages = {209},
          doi = {10.3390/universe7070209},
archivePrefix = {arXiv},
       eprint = {2106.13257},
 primaryClass = {astro-ph.GA},
       adsurl = {https://ui.adsabs.harvard.edu/abs/2021Univ....7..209O}
}

@ARTICLE{2021Predehl,
       author = {{Predehl}, P. and {Andritschke}, R. and {Arefiev}, V. and {Babyshkin}, V. and {Batanov}, O. and {Becker}, W. and {B{\"o}hringer}, H. and {Bogomolov}, A. and {Boller}, T. and {Borm}, K. and et al.},
        title = "{The eROSITA X-ray telescope on SRG}",
      journal = {\aap},
         year = 2021,
        month = mar,
       volume = {647},
          eid = {A1},
        pages = {A1},
          doi = {10.1051/0004-6361/202039313},
archivePrefix = {arXiv},
       eprint = {2010.03477},
 primaryClass = {astro-ph.HE},
       adsurl = {https://ui.adsabs.harvard.edu/abs/2021A&A...647A...1P}
}

@ARTICLE{2021Ruppin,
       author = {{Ruppin}, F. and {McDonald}, M. and {Bleem}, L.~E. and {Allen}, S.~W. and {Benson}, B.~A. and {Calzadilla}, M. and {Khullar}, G. and {Floyd}, B.},
        title = "{Stability of Cool Cores during Galaxy Cluster Growth: A Joint Chandra/SPT Analysis of 67 Galaxy Clusters along a Common Evolutionary Track Spanning 9 Gyr}",
      journal = {\apj},
         year = 2021,
        month = sep,
       volume = {918},
       number = {2},
          eid = {43},
        pages = {43},
          doi = {10.3847/1538-4357/ac0bba},
archivePrefix = {arXiv},
       eprint = {2012.14669},
 primaryClass = {astro-ph.CO},
       adsurl = {https://ui.adsabs.harvard.edu/abs/2021ApJ...918...43R}
}

@ARTICLE{2022Akino,
       author = {{Akino}, Daichi and {Eckert}, Dominique and {Okabe}, Nobuhiro and {Sereno}, Mauro and {Umetsu}, Keiichi and {Oguri}, Masamune and {Gastaldello}, Fabio and {Chiu}, I.-Non and {Ettori}, Stefano and {Evrard}, August E. and {Farahi}, Arya and {Maughan}, Ben and {Pierre}, Marguerite and {Ricci}, Marina and {Valtchanov}, Ivan and {McCarthy}, Ian and {McGee}, Sean and {Miyazaki}, Satoshi and {Nishizawa}, Atsushi J. and {Tanaka}, Masayuki},
        title = "{HSC-XXL: Baryon budget of the 136 XXL groups and clusters}",
      journal = {\pasj},
         year = 2022,
        month = feb,
       volume = {74},
       number = {1},
        pages = {175-208},
          doi = {10.1093/pasj/psab115},
archivePrefix = {arXiv},
       eprint = {2111.10080},
 primaryClass = {astro-ph.CO},
       adsurl = {https://ui.adsabs.harvard.edu/abs/2022PASJ...74..175A}
}

@ARTICLE{2022Driver,
       author = {{Driver}, Simon P. and {Robotham}, Aaron S.~G. and {Obreschkow}, Danail and {Peacock}, John A. and {Baldry}, Ivan K. and {Bellstedt}, Sabine and {Bland-Hawthorn}, Joss and {Brough}, Sarah and {Cluver}, Michelle and {Holwerda}, Benne W. and et al.},
        title = "{An empirical measurement of the halo mass function from the combination of GAMA DR4, SDSS DR12, and REFLEX II data}",
      journal = {\mnras},
         year = 2022,
        month = sep,
       volume = {515},
       number = {2},
        pages = {2138-2163},
          doi = {10.1093/mnras/stac581},
archivePrefix = {arXiv},
       eprint = {2203.08540},
 primaryClass = {astro-ph.CO},
       adsurl = {https://ui.adsabs.harvard.edu/abs/2022MNRAS.515.2138D}
}

@INCOLLECTION{2022Hlavacek,
       author = {{Hlavacek-Larrondo}, Julie and {Li}, Yuan and {Churazov}, Eugene},
        title = "{AGN Feedback in Groups and Clusters of Galaxies}",
    booktitle = {Handbook of X-ray and Gamma-ray Astrophysics},
         year = 2022,
       editor = {{Bambi}, Cosimo and {Sangangelo}, Andrea},
          eid = {5},
        pages = {5},
          doi = {10.1007/978-981-16-4544-0_122-1},
       adsurl = {https://ui.adsabs.harvard.edu/abs/2022hxga.book....5H}
}

@ARTICLE{2022Pratt,
       author = {{Pratt}, G.~W. and {Arnaud}, M. and {Maughan}, B.~J. and {Melin}, J. -B.},
        title = "{Linking a universal gas density profile to the core-excised X-ray luminosity in galaxy clusters up to z {\ensuremath{\sim}} 1.1}",
      journal = {\aap},
         year = 2022,
        month = sep,
       volume = {665},
          eid = {A24},
        pages = {A24},
          doi = {10.1051/0004-6361/202243074},
archivePrefix = {arXiv},
       eprint = {2206.06656},
 primaryClass = {astro-ph.CO},
       adsurl = {https://ui.adsabs.harvard.edu/abs/2022A&A...665A..24P}
}

@ARTICLE{2022Seppi,
       author = {{Seppi}, R. and {Comparat}, J. and {Bulbul}, E. and {Nandra}, K. and {Merloni}, A. and {Clerc}, N. and {Liu}, T. and {Ghirardini}, V. and {Liu}, A. and {Salvato}, M. and {Sanders}, J.~S. and {Wilms}, J. and {Dwelly}, T. and {Dauser}, T. and {K{\"o}nig}, O. and {Ramos-Ceja}, M.~E. and {Garrel}, C. and {Reiprich}, T.~H.},
        title = "{Detecting clusters of galaxies and active galactic nuclei in an eROSITA all-sky survey digital twin}",
      journal = {\aap},
         year = 2022,
        month = sep,
       volume = {665},
          eid = {A78},
        pages = {A78},
          doi = {10.1051/0004-6361/202243824},
archivePrefix = {arXiv},
       eprint = {2207.09242},
 primaryClass = {astro-ph.CO},
       adsurl = {https://ui.adsabs.harvard.edu/abs/2022A&A...665A..78S}
}

@ARTICLE{2023Ayromlou,
       author = {{Ayromlou}, Mohammadreza and {Nelson}, Dylan and {Pillepich}, Annalisa},
        title = "{Feedback reshapes the baryon distribution within haloes, in halo outskirts, and beyond: the closure radius from dwarfs to massive clusters}",
      journal = {\mnras},
         year = 2023,
        month = oct,
       volume = {524},
       number = {4},
        pages = {5391-5410},
          doi = {10.1093/mnras/stad2046},
archivePrefix = {arXiv},
       eprint = {2211.07659},
 primaryClass = {astro-ph.GA},
       adsurl = {https://ui.adsabs.harvard.edu/abs/2023MNRAS.524.5391A}
}

@ARTICLE{2023Bartalucci,
       author = {{Bartalucci}, I. and {Molendi}, S. and {Rasia}, E. and {Pratt}, G.~W. and {Arnaud}, M. and {Rossetti}, M. and {Gastaldello}, F. and {Eckert}, D. and {Balboni}, M. and {Borgani}, S. and {Bourdin}, H. and {Campitiello}, M.~G. and {De Grandi}, S. and {De Petris}, M. and {Duffy}, R.~T. and {Ettori}, S. and {Ferragamo}, A. and {Gaspari}, M. and {Gavazzi}, R. and {Ghizzardi}, S. and {Iqbal}, A. and {Kay}, S.~T. and {Lovisari}, L. and {Mazzotta}, P. and {Maughan}, B.~J. and {Pointecouteau}, E. and {Riva}, G. and {Sereno}, M.},
        title = "{CHEX-MATE: Constraining the origin of the scatter in galaxy cluster radial X-ray surface brightness profiles}",
      journal = {\aap},
         year = 2023,
        month = jun,
       volume = {674},
          eid = {A179},
        pages = {A179},
          doi = {10.1051/0004-6361/202346189},
archivePrefix = {arXiv},
       eprint = {2305.03082},
 primaryClass = {astro-ph.CO},
       adsurl = {https://ui.adsabs.harvard.edu/abs/2023A&A...674A.179B}
}

@ARTICLE{2023Kempf,
       author = {{Kempf}, J.~M. and {Rincon}, F. and {Clerc}, N.},
        title = "{Dynamical properties and detectability of the magneto-thermal instability in the intracluster medium}",
      journal = {\aap},
         year = 2023,
        month = dec,
       volume = {680},
          eid = {A24},
        pages = {A24},
          doi = {10.1051/0004-6361/202347123},
archivePrefix = {arXiv},
       eprint = {2306.12460},
 primaryClass = {astro-ph.HE},
       adsurl = {https://ui.adsabs.harvard.edu/abs/2023A&A...680A..24K}
}

@ARTICLE{2023Ettori,
       author = {{Ettori}, S. and {Lovisari}, L. and {Eckert}, D.},
        title = "{i(cm)z, a semi-analytic model for the thermodynamic properties in galaxy clusters: Calibrations with mass and redshift, and implication for the hydrostatic bias}",
      journal = {\aap},
         year = 2023,
        month = jan,
       volume = {669},
          eid = {A133},
        pages = {A133},
          doi = {10.1051/0004-6361/202245002},
archivePrefix = {arXiv},
       eprint = {2211.03082},
 primaryClass = {astro-ph.CO},
       adsurl = {https://ui.adsabs.harvard.edu/abs/2023A&A...669A.133E}
}

@ARTICLE{2023Liu,
       author = {{Liu}, A. and {Bulbul}, E. and {Ramos-Ceja}, M.~E. and {Sanders}, J.~S. and {Ghirardini}, V. and {Bahar}, Y.~E. and {Yeung}, M. and {Gatuzz}, E. and {Freyberg}, M. and {Garrel}, C. and {Zhang}, X. and {Merloni}, A. and {Nandra}, K.},
        title = "{X-ray analysis of JWST's first galaxy cluster lens SMACS J0723.3{\ensuremath{-}}7327}",
      journal = {\aap},
         year = 2023,
        month = feb,
       volume = {670},
          eid = {A96},
        pages = {A96},
          doi = {10.1051/0004-6361/202245118},
archivePrefix = {arXiv},
       eprint = {2210.00633},
 primaryClass = {astro-ph.CO},
       adsurl = {https://ui.adsabs.harvard.edu/abs/2023A&A...670A..96L}
}

@ARTICLE{2024Bahar,
       author = {{Bahar}, Y.~E. and {Bulbul}, E. and {Ghirardini}, V. and {Sanders}, J.~S. and {Zhang}, X. and {Liu}, A. and {Clerc}, N. and {Artis}, E. and {Balzer}, F. and {Biffi}, V. and {Bose}, S. and {Comparat}, J. and {Dolag}, K. and {Garrel}, C. and {Hadzhiyska}, B. and {Hern{\'a}ndez-Aguayo}, C. and {Hernquist}, L. and {Kluge}, M. and {Krippendorf}, S. and {Merloni}, A. and {Nandra}, K. and {Pakmor}, R. and {Popesso}, P. and {Ramos-Ceja}, M. and {Seppi}, R. and {Springel}, V. and {Weller}, J. and {Zelmer}, S.},
        title = "{The SRG/eROSITA All-Sky Survey: Constraints on AGN feedback in galaxy groups}",
      journal = {\aap},
         year = 2024,
        month = nov,
       volume = {691},
          eid = {A188},
        pages = {A188},
          doi = {10.1051/0004-6361/202449399},
archivePrefix = {arXiv},
       eprint = {2401.17276},
 primaryClass = {astro-ph.CO},
       adsurl = {https://ui.adsabs.harvard.edu/abs/2024A&A...691A.188B}
}

@ARTICLE{2024Braspenning,
       author = {{Braspenning}, Joey and {Schaye}, Joop and {Schaller}, Matthieu and {McCarthy}, Ian G. and {Kay}, Scott T. and {Helly}, John C. and {Kugel}, Roi and {Elbers}, Willem and {Frenk}, Carlos S. and {Kwan}, Juliana and et al.},
        title = "{The FLAMINGO project: galaxy clusters in comparison to X-ray observations}",
      journal = {\mnras},
         year = 2024,
        month = sep,
       volume = {533},
       number = {3},
        pages = {2656-2676},
          doi = {10.1093/mnras/stae1436},
archivePrefix = {arXiv},
       eprint = {2312.08277},
 primaryClass = {astro-ph.GA},
       adsurl = {https://ui.adsabs.harvard.edu/abs/2024MNRAS.533.2656B}
}

@ARTICLE{2024Bulbul,
       author = {{Bulbul}, E. and {Liu}, A. and {Kluge}, M. and {Zhang}, X. and {Sanders}, J.~S. and {Bahar}, Y.~E. and {Ghirardini}, V. and {Artis}, E. and {Seppi}, R. and {Garrel}, C. and {Ramos-Ceja}, M.~E. and {Comparat}, J. and {Balzer}, F. and {B{\"o}ckmann}, K. and {Br{\"u}ggen}, M. and {Clerc}, N. and {Dennerl}, K. and {Dolag}, K. and {Freyberg}, M. and {Grandis}, S. and {Gruen}, D. and {Kleinebreil}, F. and {Krippendorf}, S. and {Lamer}, G. and {Merloni}, A. and {Migkas}, K. and {Nandra}, K. and {Pacaud}, F. and {Predehl}, P. and {Reiprich}, T.~H. and {Schrabback}, T. and {Veronica}, A. and {Weller}, J. and {Zelmer}, S.},
        title = "{The SRG/eROSITA All-Sky Survey. The first catalog of galaxy clusters and groups in the Western Galactic Hemisphere}",
      journal = {\aap},
         year = 2024,
        month = may,
       volume = {685},
          eid = {A106},
        pages = {A106},
          doi = {10.1051/0004-6361/202348264},
archivePrefix = {arXiv},
       eprint = {2402.08452},
 primaryClass = {astro-ph.CO},
       adsurl = {https://ui.adsabs.harvard.edu/abs/2024A&A...685A.106B}
}

@ARTICLE{2024Clerc,
       author = {{Clerc}, N. and {Comparat}, J. and {Seppi}, R. and {Artis}, E. and {Bahar}, Y.~E. and {Balzer}, F. and {Bulbul}, E. and {Dauser}, T. and {Garrel}, C. and {Ghirardini}, V. and {Grandis}, S. and {Kirsch}, C. and {Kluge}, M. and {Liu}, A. and {Pacaud}, F. and {Ramos-Ceja}, M.~E. and {Reiprich}, T.~H. and {Sanders}, J. and {Wilms}, J. and {Zhang}, X.},
        title = "{The SRG/eROSITA All-Sky Survey. X-ray selection function models for the eRASS1 galaxy cluster cosmology}",
      journal = {\aap},
         year = 2024,
        month = jul,
       volume = {687},
          eid = {A238},
        pages = {A238},
          doi = {10.1051/0004-6361/202449447},
archivePrefix = {arXiv},
       eprint = {2402.08457},
 primaryClass = {astro-ph.CO},
       adsurl = {https://ui.adsabs.harvard.edu/abs/2024A&A...687A.238C}
}

@ARTICLE{2024Ghirardini,
       author = {{Ghirardini}, V. and {Bulbul}, E. and {Artis}, E. and {Clerc}, N. and {Garrel}, C. and {Grandis}, S. and {Kluge}, M. and {Liu}, A. and {Bahar}, Y.~E. and {Balzer}, F. and {Chiu}, I. and {Comparat}, J. and {Gruen}, D. and {Kleinebreil}, F. and {Krippendorf}, S. and {Merloni}, A. and {Nandra}, K. and {Okabe}, N. and {Pacaud}, F. and {Predehl}, P. and {Ramos-Ceja}, M.~E. and {Reiprich}, T.~H. and {Sanders}, J.~S. and {Schrabback}, T. and {Seppi}, R. and {Zelmer}, S. and {Zhang}, X. and {Bornemann}, W. and {Brunner}, H. and {Burwitz}, V. and {Coutinho}, D. and {Dennerl}, K. and {Freyberg}, M. and {Friedrich}, S. and {Gaida}, R. and {Gueguen}, A. and {Haberl}, F. and {Kink}, W. and {Lamer}, G. and {Li}, X. and {Liu}, T. and {Maitra}, C. and {Meidinger}, N. and {Mueller}, S. and {Miyatake}, H. and {Miyazaki}, S. and {Robrade}, J. and {Schwope}, A. and {Stewart}, I.},
        title = "{The SRG/eROSITA all-sky survey: Cosmology constraints from cluster abundances in the western Galactic hemisphere}",
      journal = {\aap},
         year = 2024,
        month = sep,
       volume = {689},
          eid = {A298},
        pages = {A298},
          doi = {10.1051/0004-6361/202348852},
archivePrefix = {arXiv},
       eprint = {2402.08458},
 primaryClass = {astro-ph.CO},
       adsurl = {https://ui.adsabs.harvard.edu/abs/2024A&A...689A.298G}
}

@ARTICLE{2024Grandis,
       author = {{Grandis}, S. and {Ghirardini}, V. and {Bocquet}, S. and {Garrel}, C. and {Mohr}, J.~J. and {Liu}, A. and {Kluge}, M. and {Kimmig}, L. and {Reiprich}, T.~H. and {Alarcon}, A. and {Amon}, A. and {Artis}, E. and {Bahar}, Y.~E. and {Balzer}, F. and {Bechtol}, K. and {Becker}, M.~R. and {Bernstein}, G. and {Bulbul}, E. and {Campos}, A. and {Carnero Rosell}, A. and {Carrasco Kind}, M. and {Cawthon}, R. and {Chang}, C. and {Chen}, R. and {Chiu}, I. and {Choi}, A. and {Clerc}, N. and {Comparat}, J. and {Cordero}, J. and {Davis}, C. and {Derose}, J. and {Diehl}, H.~T. and {Dodelson}, S. and {Doux}, C. and {Drlica-Wagner}, A. and {Eckert}, K. and {Elvin-Poole}, J. and {Everett}, S. and {Ferte}, A. and {Gatti}, M. and {Giannini}, G. and {Giles}, P. and {Gruen}, D. and {Gruendl}, R.~A. and {Harrison}, I. and {Hartley}, W.~G. and {Herner}, K. and {Huff}, E.~M. and {Kleinebreil}, F. and {Kuropatkin}, N. and {Leget}, P.~F. and {Maccrann}, N. and {Mccullough}, J. and {Merloni}, A. and {Myles}, J. and {Nandra}, K. and {Navarro-Alsina}, A. and {Okabe}, N. and {Pacaud}, F. and {Pandey}, S. and {Prat}, J. and {Predehl}, P. and {Ramos}, M. and {Raveri}, M. and {Rollins}, R.~P. and {Roodman}, A. and {Ross}, A.~J. and {Rykoff}, E.~S. and {Sanchez}, C. and {Sanders}, J. and {Schrabback}, T. and {Secco}, L.~F. and {Seppi}, R. and {Sevilla-Noarbe}, I. and {Sheldon}, E. and {Shin}, T. and {Troxel}, M. and {Tutusaus}, I. and {Varga}, T.~N. and {Wu}, H. and {Yanny}, B. and {Yin}, B. and {Zhang}, X. and {Zhang}, Y. and {Alves}, O. and {Bhargava}, S. and {Brooks}, D. and {Burke}, D.~L. and {Carretero}, J. and {Costanzi}, M. and {da Costa}, L.~N. and {Pereira}, M.~E.~S. and {De Vicente}, J. and {Desai}, S. and {Doel}, P. and {Ferrero}, I. and {Flaugher}, B. and {Friedel}, D. and {Frieman}, J. and {Garc{\'\i}a-Bellido}, J. and {Gutierrez}, G. and {Hinton}, S.~R. and {Hollowood}, D.~L. and {Honscheid}, K. and {James}, D.~J. and {Jeffrey}, N. and {Lahav}, O. and {Lee}, S. and {Marshall}, J.~L. and {Menanteau}, F. and {Ogando}, R.~L.~C. and {Pieres}, A. and {Plazas Malag{\'o}n}, A.~A. and {Romer}, A.~K. and {Sanchez}, E. and {Schubnell}, M. and {Smith}, M. and {Suchyta}, E. and {Swanson}, M.~E.~C. and {Tarle}, G. and {Weaverdyck}, N. and {Weller}, J.},
        title = "{The SRG/eROSITA All-Sky Survey: Dark Energy Survey year 3 weak gravitational lensing by eRASS1 selected galaxy clusters}",
      journal = {\aap},
         year = 2024,
        month = jul,
       volume = {687},
          eid = {A178},
        pages = {A178},
          doi = {10.1051/0004-6361/202348615},
archivePrefix = {arXiv},
       eprint = {2402.08455},
 primaryClass = {astro-ph.CO},
       adsurl = {https://ui.adsabs.harvard.edu/abs/2024A&A...687A.178G}
}

@ARTICLE{2024Kluge,
       author = {{Kluge}, M. and {Comparat}, J. and {Liu}, A. and {Balzer}, F. and {Bulbul}, E. and {Ider Chitham}, J. and {Ghirardini}, V. and {Garrel}, C. and {Bahar}, Y.~E. and {Artis}, E. and {Bender}, R. and {Clerc}, N. and {Dwelly}, T. and {Fabricius}, M.~H. and {Grandis}, S. and {Hern{\'a}ndez-Lang}, D. and {Hill}, G.~J. and {Joshi}, J. and {Lamer}, G. and {Merloni}, A. and {Nandra}, K. and {Pacaud}, F. and {Predehl}, P. and {Ramos-Ceja}, M.~E. and {Reiprich}, T.~H. and {Salvato}, M. and {Sanders}, J.~S. and {Schrabback}, T. and {Seppi}, R. and {Zelmer}, S. and {Zenteno}, A. and {Zhang}, X.},
        title = "{The SRG/eROSITA All-Sky Survey. Optical identification and properties of galaxy clusters and groups in the western galactic hemisphere}",
      journal = {\aap},
         year = 2024,
        month = aug,
       volume = {688},
          eid = {A210},
        pages = {A210},
          doi = {10.1051/0004-6361/202349031},
archivePrefix = {arXiv},
       eprint = {2402.08453},
 primaryClass = {astro-ph.CO},
       adsurl = {https://ui.adsabs.harvard.edu/abs/2024A&A...688A.210K}
}

@ARTICLE{2024Merloni,
       author = {{Merloni}, A. and {Lamer}, G. and {Liu}, T. and {Ramos-Ceja}, M.~E. and {Brunner}, H. and {Bulbul}, E. and {Dennerl}, K. and {Doroshenko}, V. and {Freyberg}, M.~J. and {Friedrich}, S. and {Gatuzz}, E. and {Georgakakis}, A. and {Haberl}, F. and {Igo}, Z. and {Kreykenbohm}, I. and {Liu}, A. and {Maitra}, C. and {Malyali}, A. and {Mayer}, M.~G.~F. and {Nandra}, K. and {Predehl}, P. and {Robrade}, J. and {Salvato}, M. and {Sanders}, J.~S. and {Stewart}, I. and {Tub{\'\i}n-Arenas}, D. and {Weber}, P. and {Wilms}, J. and {Arcodia}, R. and {Artis}, E. and {Aschersleben}, J. and {Avakyan}, A. and {Aydar}, C. and {Bahar}, Y.~E. and {Balzer}, F. and {Becker}, W. and {Berger}, K. and {Boller}, T. and {Bornemann}, W. and {Br{\"u}ggen}, M. and {Brusa}, M. and {Buchner}, J. and {Burwitz}, V. and {Camilloni}, F. and {Clerc}, N. and {Comparat}, J. and {Coutinho}, D. and {Czesla}, S. and {Dannhauer}, S.~M. and {Dauner}, L. and {Dauser}, T. and {Dietl}, J. and {Dolag}, K. and {Dwelly}, T. and {Egg}, K. and {Ehl}, E. and {Freund}, S. and {Friedrich}, P. and {Gaida}, R. and {Garrel}, C. and {Ghirardini}, V. and {Gokus}, A. and {Gr{\"u}nwald}, G. and {Grandis}, S. and {Grotova}, I. and {Gruen}, D. and {Gueguen}, A. and {H{\"a}mmerich}, S. and {Hamaus}, N. and {Hasinger}, G. and {Haubner}, K. and {Homan}, D. and {Ider Chitham}, J. and {Joseph}, W.~M. and {Joyce}, A. and {K{\"o}nig}, O. and {Kaltenbrunner}, D.~M. and {Khokhriakova}, A. and {Kink}, W. and {Kirsch}, C. and {Kluge}, M. and {Knies}, J. and {Krippendorf}, S. and {Krumpe}, M. and {Kurpas}, J. and {Li}, P. and {Liu}, Z. and {Locatelli}, N. and {Lorenz}, M. and {M{\"u}ller}, S. and {Magaudda}, E. and {Mannes}, C. and {McCall}, H. and {Meidinger}, N. and {Michailidis}, M. and {Migkas}, K. and {Mu{\~n}oz-Giraldo}, D. and {Musiimenta}, B. and {Nguyen-Dang}, N.~T. and {Ni}, Q. and {Olechowska}, A. and {Ota}, N. and {Pacaud}, F. and {Pasini}, T. and {Perinati}, E. and {Pires}, A.~M. and {Pommranz}, C. and {Ponti}, G. and {Poppenhaeger}, K. and {P{\"u}hlhofer}, G. and {Rau}, A. and {Reh}, M. and {Reiprich}, T.~H. and {Roster}, W. and {Saeedi}, S. and {Santangelo}, A. and {Sasaki}, M. and {Schmitt}, J. and {Schneider}, P.~C. and {Schrabback}, T. and {Schuster}, N. and {Schwope}, A. and {Seppi}, R. and {Serim}, M.~M. and {Shreeram}, S. and {Sokolova-Lapa}, E. and {Starck}, H. and {Stelzer}, B. and {Stierhof}, J. and {Suleimanov}, V. and {Tenzer}, C. and {Traulsen}, I. and {Tr{\"u}mper}, J. and {Tsuge}, K. and {Urrutia}, T. and {Veronica}, A. and {Waddell}, S.~G.~H. and {Willer}, R. and {Wolf}, J. and {Yeung}, M.~C.~H. and {Zainab}, A. and {Zangrandi}, F. and {Zhang}, X. and {Zhang}, Y. and {Zheng}, X.},
        title = "{The SRG/eROSITA all-sky survey. First X-ray catalogues and data release of the western Galactic hemisphere}",
      journal = {\aap},
         year = 2024,
        month = feb,
       volume = {682},
          eid = {A34},
        pages = {A34},
          doi = {10.1051/0004-6361/202347165},
archivePrefix = {arXiv},
       eprint = {2401.17274},
 primaryClass = {astro-ph.HE},
       adsurl = {https://ui.adsabs.harvard.edu/abs/2024A&A...682A..34M}
}

@ARTICLE{2024Pisek,
       author = {{Pl{\v{s}}ek}, T. and {Werner}, N. and {Topinka}, M. and {Simionescu}, A.},
        title = "{CAvity DEtection Tool (CADET): pipeline for detection of X-ray cavities in hot galactic and cluster atmospheres}",
      journal = {\mnras},
         year = 2024,
        month = jan,
       volume = {527},
       number = {2},
        pages = {3315-3346},
          doi = {10.1093/mnras/stad3371},
archivePrefix = {arXiv},
       eprint = {2304.05457},
 primaryClass = {astro-ph.HE},
       adsurl = {https://ui.adsabs.harvard.edu/abs/2024MNRAS.527.3315P}
}

@ARTICLE{2025Lucie-Smith,
       author = {{Lucie-Smith}, Luisa and {Peiris}, Hiranya V. and {Pontzen}, Andrew and {Halder}, Anik and {Schaye}, Joop and {Schaller}, Matthieu and {Helly}, John and {McGibbon}, Robert J. and {Elbers}, Willem},
        title = "{Cosmological feedback from a halo assembly perspective}",
      journal = {\prd},
         year = 2025,
        month = sep,
       volume = {112},
       number = {6},
          eid = {063541},
        pages = {063541},
          doi = {10.1103/vh8n-9cr2},
archivePrefix = {arXiv},
       eprint = {2505.18258},
 primaryClass = {astro-ph.CO},
       adsurl = {https://ui.adsabs.harvard.edu/abs/2025PhRvD.112f3541L}
}

@ARTICLE{2025Molendi,
       author = {{Molendi}, S. and {Balboni}, M. and {Bartalucci}, I. and {De Grandi}, S. and {Gaspari}, M. and {Gastaldello}, F. and {Ghizzardi}, S. and {Lovisari}, L. and {Riva}, G. and {Rossetti}, M. and et al.},
        title = "{Understanding entropy in massive halos: The role of baryon decoupling}",
      journal = {\aap},
         year = 2025,
        month = jul,
       volume = {699},
          eid = {A112},
        pages = {A112},
          doi = {10.1051/0004-6361/202453299},
archivePrefix = {arXiv},
       eprint = {2503.02933},
 primaryClass = {astro-ph.GA},
       adsurl = {https://ui.adsabs.harvard.edu/abs/2025A&A...699A.112M}
}

@ARTICLE{2026AndreonMoretti,
       author = {{Andreon}, S. and {Moretti}, A.},
        title = "{Testing X-ray selection effects with four rich, yet X─ray─faint, galaxy clusters}",
      journal = {\aap},
         year = 2026,
        month = jul,
       volume = {711},
          eid = {A140},
        pages = {A140},
          doi = {10.1051/0004-6361/202659921},
archivePrefix = {arXiv},
       eprint = {2606.19434},
 primaryClass = {astro-ph.CO},
       adsurl = {https://ui.adsabs.harvard.edu/abs/2026A&A...711A.140A}
}

@ARTICLE{2025Sanders,
       author = {{Sanders}, J.~S. and {Bahar}, Y.~E. and {Bulbul}, E. and {Ghirardini}, V. and {Liu}, A. and {Clerc}, N. and {Ramos-Ceja}, M.~E. and {Reiprich}, T.~H. and {Balzer}, F. and {Comparat}, J. and et al.},
        title = "{The SRG/eROSITA all-sky survey: The morphologies of clusters of galaxies: I. A catalogue of morphological parameters}",
      journal = {\aap},
         year = 2025,
        month = mar,
       volume = {695},
          eid = {A160},
        pages = {A160},
          doi = {10.1051/0004-6361/202452618},
archivePrefix = {arXiv},
       eprint = {2502.02239},
 primaryClass = {astro-ph.CO},
       adsurl = {https://ui.adsabs.harvard.edu/abs/2025A&A...695A.160S}
}

@ARTICLE{2026Popesso,
       author = {{Popesso}, P. and {Biviano}, A. and {Marini}, I. and {Dolag}, K. and {Vladutescu-Zopp}, S. and {Csizi}, B. and {Biffi}, V. and {Lamer}, G. and {Robothan}, A. and {Bravo}, M. and et al.},
        title = "{The hot gas mass fraction in halos: From Milky Way-like groups to massive clusters}",
      journal = {\aap},
         year = 2026,
        month = mar,
       volume = {707},
          eid = {A362},
        pages = {A362},
          doi = {10.1051/0004-6361/202453256},
archivePrefix = {arXiv},
       eprint = {2411.16555},
 primaryClass = {astro-ph.GA},
       adsurl = {https://ui.adsabs.harvard.edu/abs/2026A&A...707A.362P}
}

@ARTICLE{2026Sanders,
       author = {{Sanders}, J.~S. and {Bahar}, Y.~E. and {Bulbul}, E. and {Clerc}, N. and {Comparat}, J. and {Kluge}, M. and {Liu}, A. and {Malavasi}, N. and {Ramos-Ceja}, M.~E. and {Reiprich}, T.~H. and et al.},
        title = "{The SRG/eROSITA all-sky survey: The morphologies of clusters of galaxies: II. The intrinsic distributions of morphological parameters}",
      journal = {\aap},
         year = 2026,
        month = feb,
       volume = {706},
          eid = {A334},
        pages = {A334},
          doi = {10.1051/0004-6361/202556830},
archivePrefix = {arXiv},
       eprint = {2601.00636},
 primaryClass = {astro-ph.CO},
       adsurl = {https://ui.adsabs.harvard.edu/abs/2026A&A...706A.334S}
}

@ARTICLE{2026Siegel,
       author = {{Siegel}, Jared C. and {Amon}, Alexandra and {McCarthy}, Ian G. and {Bigwood}, Leah and {Yamamoto}, Masaya and {Bulbul}, Esra and {Greene}, Jenny E. and {McCullough}, Jamie and {Schaller}, Matthieu and {Schaye}, Joop},
        title = "{Joint X-Ray, Kinetic Sunyaev─Zeldovich, and Weak Lensing Measurements: Toward a Consensus Picture of Efficient Gas Expulsion from Groups and Clusters}",
      journal = {\apj},
         year = 2026,
        month = jun,
       volume = {1003},
       number = {2},
          eid = {151},
        pages = {151},
          doi = {10.3847/1538-4357/ae5dc2},
archivePrefix = {arXiv},
       eprint = {2509.10455},
 primaryClass = {astro-ph.CO},
       adsurl = {https://ui.adsabs.harvard.edu/abs/2026ApJ..1003..151S}
}

@ARTICLE{2026Zhang,
       author = {{Zhang}, X. and {Bulbul}, E. and {Diemer}, B. and {Bahar}, Y.~E. and {Comparat}, J. and {Ghirardini}, V. and {Liu}, A. and {Malavasi}, N. and {Mistele}, T. and {Ramos-Ceja}, M. and {Sanders}, J.~S. and {Zhang}, Y. and {Artis}, E. and {Ding}, Z. and {Fiorino}, L. and {Kluge}, M. and {Merloni}, A. and {Nandra}, K. and {Zelmer}, S.},
        title = "{The SRG/eROSITA All-Sky Survey: Detection of shock-heated gas beyond the halo boundary into the accretion region}",
      journal = {\aap},
         year = 2026,
        month = may,
       volume = {709},
          eid = {A72},
        pages = {A72},
          doi = {10.1051/0004-6361/202557423},
archivePrefix = {arXiv},
       eprint = {2509.25317},
 primaryClass = {astro-ph.CO},
       adsurl = {https://ui.adsabs.harvard.edu/abs/2026A&A...709A..72Z}
}


\begin{appendix}

\section{Visualizing the selection function}
	\label{app:visu_selfunc}
	
\begin{figure}[h!]
   \centering
	   \includegraphics[width=0.85\linewidth]{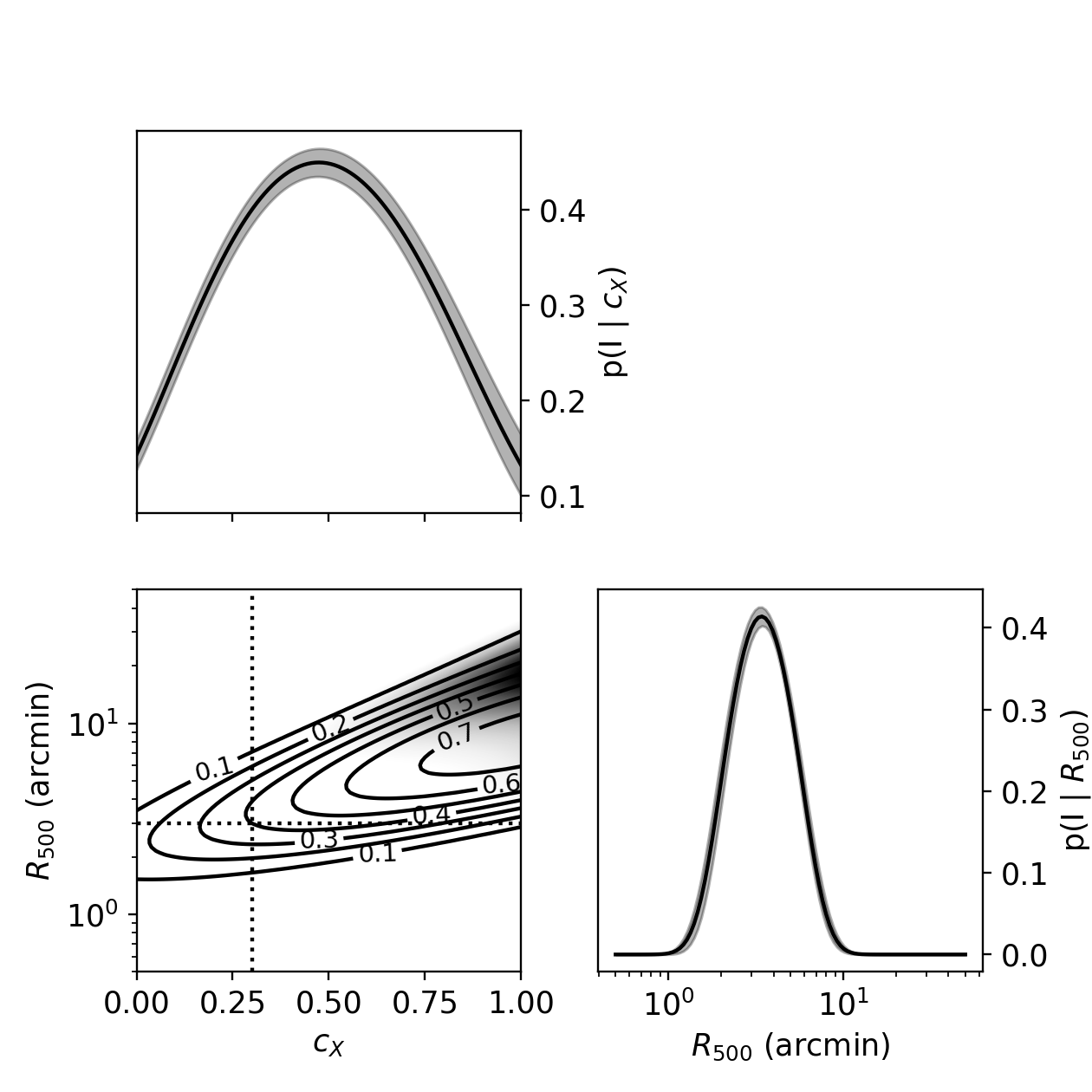}
   \caption{Model of the selection function for our sample. Contours indicate the probability of including a cluster at $z=0.3$ with luminosity $L_X=10^{44}$\,erg\,s$^{-1}$. Slices are displayed through fixed values $\rcinqcentproj=3$\,arcmin (top panel) and $c_X=0.3$ (right panel). Darker shading in the bottom-left panel indicates regions of low confidence due to a lack of simulated clusters.}
    \label{fig:slice_selection_function}
\end{figure}

Fig.~\ref{fig:slice_selection_function} shows a slice of the selection function model $p\left( I \mathrel{}\middle|\mathrel{} L_X, z, c_X, \rcinqcentproj \right)$ where $I$ represents the inclusion of a halo in our sample ($\extlike>10$), at fixed $L_X=10^{44}$\,erg\,s$^{-1}$ and $z=0.3$. We refer the reader to \citet{2024Clerc} for further details about the construction of the model involving simulated eRASS1 skies and series of Gaussian Process interpolating functions.

\FloatBarrier

	\section{Central density determination}
	\label{app:compare_sanders}

\begin{figure}[h!]
\centering
            \includegraphics[width=0.67\linewidth]{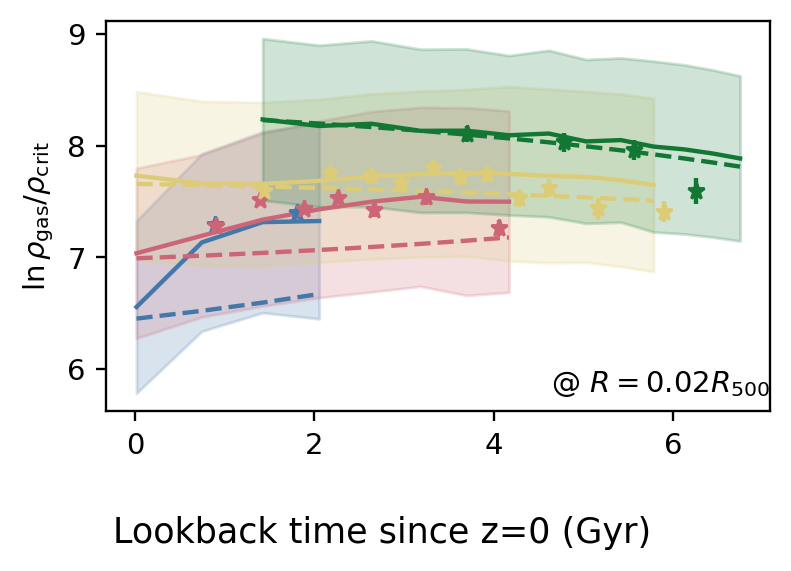}
      \caption{Similar figure as Fig.~\ref{fig:simutevol_model} showing data and the prediction of our universal model (Eq.~\ref{eq:evolution_equation}) at $r=0.02\,\rcinqcent$.}
         \label{fig:simutevol_model_inner}
\end{figure}

Fig.~\ref{fig:sample_mz} demonstrates that only a small fraction of the selected eRASS1 cluster sample appear large enough in survey imaging for the instrument to resolve their innermost parts. For all others, determination of the central ($r \lesssim 0.1\,\rcinqcent$) density relies on priors submitted to \mbproj{}.
Fig.~\ref{fig:simutevol_model_inner} completes Fig.~\ref{fig:simutevol_model} by displaying results in the $r=0.02\,\rcinqcent$ inner bin. There is good agreement between our baseline model and data inferred from \mbproj{}.

\begin{figure}[h!]
\centering
            \includegraphics[width=\linewidth]{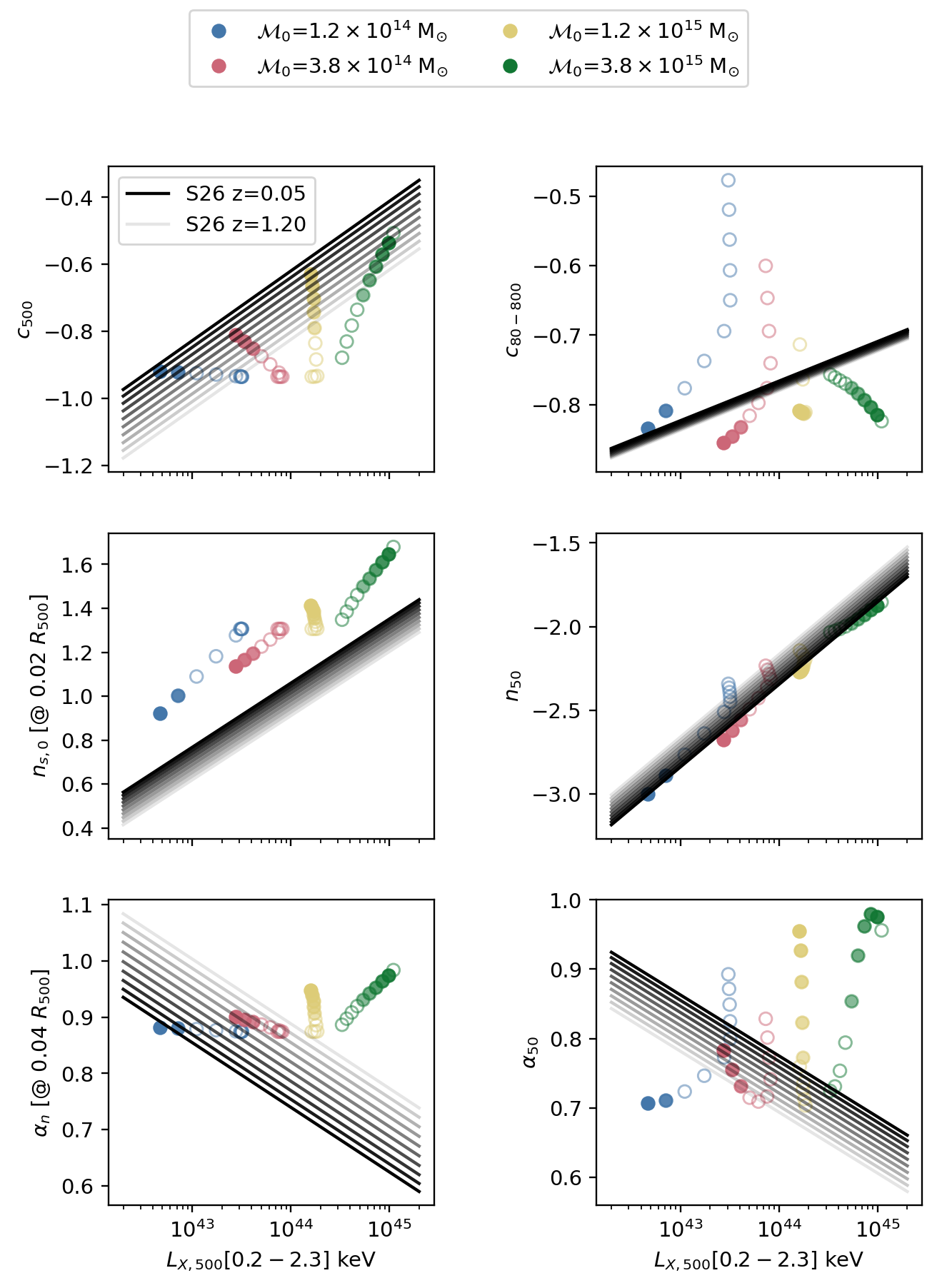}
      \caption{Comparison of the inner density properties of our model (coloured dots) and the eRASS1 morphology scaling relations \citep[plain lines,][]{2026Sanders}. Hollow dots show redshifts at which our model extrapolates. Lines and dots are shown at redshifts running from $z=1.2$ (light grey) to $z=0..05$ (black).}
         \label{fig:compare_sanders2026}
\end{figure}

A thorough description of the inner density profiles in eRASS1 clusters is actually presented in the morphological analyses \citep{2025Sanders, 2026Sanders}. We show in Fig.~\ref{fig:compare_sanders2026} an overall comparison between the inner morphological properties predicted by our universal density model, with the scaling relations inferred in \citet{2026Sanders}. We restrict this comparison to 6 of their morphological parameters: concentration parameters $c_{500}$ and $c_{80-800}$ ; inner slope\footnote{We use notation $\alpha_n$ to indicate the inner logarithmic slope at $0.04\,\rcinqcent$, in order to differentiate with $\alpha$ intervening in Eq.~\ref{eq:vikhlininprofile}. We have $\alpha = 2 \alpha_n$.} values $\alpha_{n}$ and $\alpha_{50}$ and density parameters $n_{s,0}$ and $n_{50}$.
To produce this figure we have queried our density model on a grid of 10 redshifts from $z=1.2$ to $z=0.1$ along each track $\mvirfinal$. Because some epochs are not constrained by data, our model performs extrapolation (shown with hollow dots).
Clearly, the only morphological parameters that match  between our analysis and \citet{2026Sanders} are $c_{500}$ (surface brightness concentration between 0.1 and $1\,\rcinqcent$) and $n_{50}$ (gas density at a radius 50\,kpc). Parameters relating to the innermost part of the profile (e.g.~$n_{s, 0}$ or $\alpha_n$) show differences. Although \citet{2026Sanders} used a similar dataset and methodology as that of this paper, a fundamental difference in the choice of priors for the inner slope $\alpha$ is the cause for the discrepancy. In this work, the prior on $\alpha \sim \mathcal{N}(1,2)$ while \citet{2026Sanders} chose $\alpha \sim \mathcal{TN}(0, 5, -10, 10)$, that is a truncated normal distribution centred on zero with width 5.

\FloatBarrier


\section{Model in physical units}
\label{app:modelprofilesphys}

\begin{figure}[h!]
   \centering
	   \includegraphics[width=\linewidth]{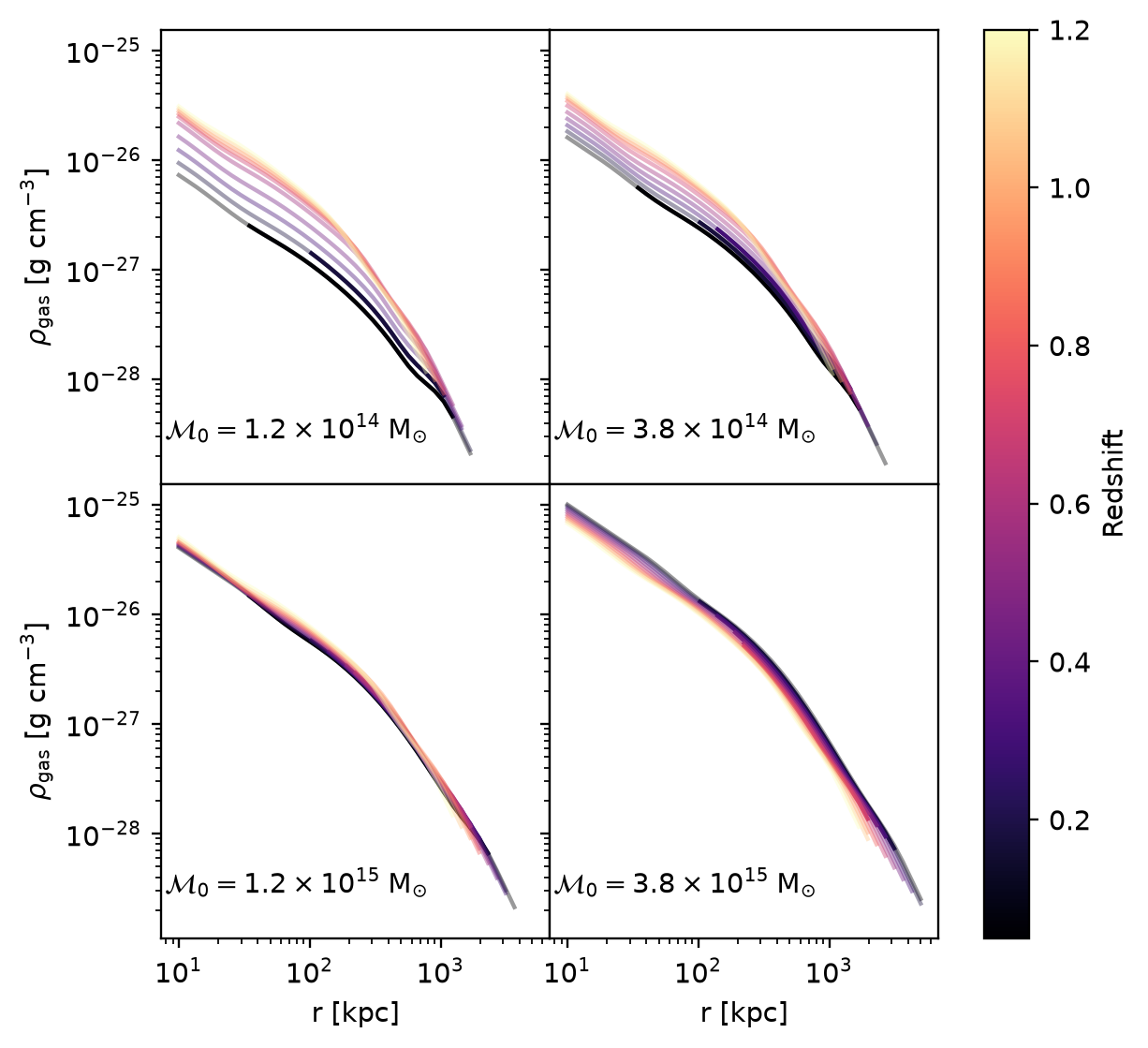}
   \caption{Figure similar as Fig.~\ref{fig:model_profiles}. Here gas density and radial distance ($10$\,kpc $ < r < 3\,\rcinqcent$) are expressed in physical units.}
    \label{fig:model_profiles_phys}
\end{figure}

Fig.~\ref{fig:model_profiles_phys} represents the model of Eq.~\ref{eq:evolution_equation} in physical units (both radius on the x-axis and gas density on the y-axis).

\FloatBarrier


\section{Impact of inner and outer slope assumptions}
\label{app:choiceslopes}

The model depicted Sect.~\ref{sect:model_results} involves two fixed parameters describing the inner ($x \equiv r/\rcinqcent <0.02$) and outer ($x>2$) gas density slopes, set at $-0.8$ and $-2.5$ respectively. Our methodology is not designed to constrain their values \citep[see][for specific studies of these quantities in the context of eRASS1]{2026Sanders, 2026Zhang}. However, they have to be specified because our selection-bias correction procedure requires continuous, integrable and well-defined density profiles at any reasonable cluster mass, redshift and radius. We detail here the impact of these assumptions on our results.

	\subsection{Outer slope value}

Most (98\%) systems selected for this study have associated $\rcinqcent$ larger than $90\arcsec$ in angular units. Our mock-assisted study of selection effects shows that cluster counts originating from regions beyond $90\arcsec$ play negligible role in the selection and classification process leading to the eRASS1 cluster sample \citep[][their Fig.~4]{2024Clerc}. Therefore we expect the exact shape and amplitude of density profiles beyond $\rcinqcent$ (a fortiori beyond $2\times\rcinqcent$) to play negligible role in the selection process. Hence the selection model selected for this study depends only on quantities interior to $\rcinqcent$ (App.~\ref{app:visu_selfunc}). Our analysis is essentially insensitive to the exact assumption of slope beyond $2\times\rcinqcent$ and we chose value $-2.5$ for consistency with other studies. This argument also drove our decision to arbitrarily extrapolate intrinsic scatter at $x=2$ by assuming the same value as at $x=1$ (Sect.~\ref{sect:selection_effects}); we have checked that doubling this value does not impact our results.

	\subsection{Inner slope value}

First we have verified that the $c_X$ parameter associated to the $x<0.15$ emission region (see Sect.~\ref{sect:selection_effects}) is sufficient to describe selection biases attributed to central surface brightness excess (or deficit thereof). To this end, we have used the vast library or realistic cluster morphologies input of mock eRASS1 simulations \citep{2020Comparat}. Their central emission measure EM$_0$ -- associated to $x<0.025$ surface brightness -- and the $c_X$ parameter correlate extremely well; moreover at fixed $c_X$ the dependence of detection probability on EM$_0$ is a second-order effect. Armed with this finding, we have run our entire analysis with two extreme values for the inner ($x<0.02$) slope, namely $0$ and $-1.1$ \citep[e.g.][]{2008Croston}. Due to the tiny size of the region impacted by this change, the distribution of clusters in the $c_X-L_X$ plane is left unchanged and therefore selection bias corrections amount to identical value as in our fiducial case (slope of $-0.8$). We conclude that within reasonable bounds, the choice of the innermost density slope does not impact our results.

\FloatBarrier
	\section{Gas fractions: model predictions vs. measurements}
	\label{app:fgas_details}

\begin{figure}[h!]
\centering
            \includegraphics[width=0.85\linewidth]{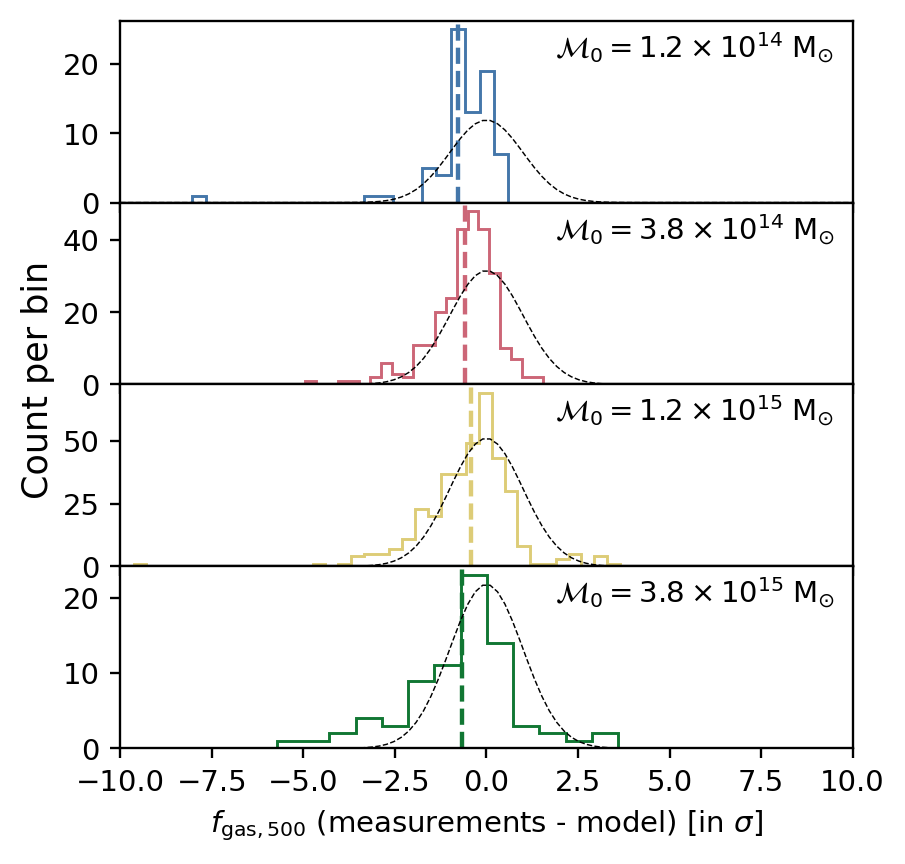}
      \caption{Histograms of deviations between gas fraction predicted by our ICM density model and actual measurements. Values are expressed in units of the measurement uncertainty reported for each cluster. Each panel stands for a sample selected along one growth track $\mvirfinal$. Vertical lines indicate mean values.} A zero-mean Gaussian of unitary width normalised to the number of cluster in each subsample is shown as a thin dashed curve.
         \label{fig:gasfractions_histograms}
\end{figure}

Integrating the model depicted in Sect.~\ref{sect:model_results} provides gas mass fractions along each growth track $\mvirfinal$. We compare the predictions for all clusters in the eRASS1 catalogue lying close to a given track with a tolerance of $\pm 0.05$ in $\log_{10}(\mcinqcent)$, i.e.~with thinner a selection than shown in Fig.~\ref{fig:sample_mz} (tolerance of $\pm 0.25$). This restriction ensures that masses and $\rcinqcent$ radii of these clusters are closely matching the values running along a given track. Fig.~\ref{fig:gasfractions_histograms} shows the relative deviations (in units of the measurement uncertainties) between individual measurements and model predictions. Gaussian curves indicate a fair agreement between model and data, hence validating a posteriori our model parametrisation.

\FloatBarrier
	\section{One-dimensional models of gas accretion}
	\label{app:onedimensional_models}

In this Appendix we briefly describe the numerical models developed to predict gas density profiles in cluster along their growth.

		\subsection{Basic accretion model}

The equations for accretion of gas shells into a gravitational potential well in the context of galaxy cluster formation are well-established in the literature \citep[e.g.][]{2001TozziNorman, 2003Voit}.
We start with a simple smooth accretion model in one dimension, involving only gravitational heating of the gas and no radiative cooling nor AGN feedback are accounted for. We therefore do not expect it to realistically represent gas thermodynamics within the innermost regions of the cluster.
We reuse the formalism and equations from \citet{2013McCourt} in the case of vanishing thermal conduction (i.e.~$f_{\rm Sp} = 0$ in the notations of these authors). Using $f_{\rm b} \equiv \Omega_{\rm b}/\Omega_{\rm m}$ we define the gas numerical density $n = \rhogas/(\mu m_p)$ and the following dimensionless variables related to pressure ($P$), temperature ($T$) and entropy ($K \equiv P/\rhogas^{5/3}$):
\begin{eqnarray}
 \rho_1 & \equiv & \left(\frac{f_{\rm b}}{4 \pi} \frac{\mvirfinal}{r_{\rm vir, 0}^3}\right)^{-1} \rhogas\\
 P_1 & \equiv & \left( \frac{f_{\rm b}}{4 \pi} \frac{G \mvirfinal^2}{r_{\rm vir, 0}^4}\right)^{-1} P\\
 K_1 & \equiv & \frac{P_1}{\rho_1^{5/3}}
\end{eqnarray}

Consistently with our notations, $\mvirfinal = \mvir(z=0)$ is the final virial mass of a halo and we have introduced $r_{\rm vir, 0}$ the virial radius at redshift $z=0$.
The formation of the halo is tracked by the parameter $m=\mvir(t)/\mvirfinal$. We rely on the mass growth model \citep{2014vandenBosch} depicted in Sect.~\ref{sect:subsamples} to specify the form of $m(z)$. The dynamical time is $t_{\rm dyn} \equiv \left(G \mvir/r_{\rm vir}^3\right)^{-1/2}$, which also writes $t_{\rm dyn}=\left(\Delta_{\rm vir}/2\right)^{-1/2} H^{-1}$. Here $H$ is the Hubble parameter and $\Delta_{\rm vir}$ is the halo virial overdensity, which may evolve with time\footnote{The original paper uses $\Delta_{\rm vir}=200$ throughout halo evolution.}, so we introduce $\delta \equiv \Delta_{\rm vir} / \Delta_{\rm vir, 0}$. We also introduce the dimensionless accretion rate $\eta \equiv t_{\rm dyn}  \left(\partial \ln \mvir/\partial t \right)$.

The shock radius is the radius at which a gas shell encounters gas already settled in the halo and gets shock heated. We introduce the unknown parameter\footnote{Several authors \citep[e.g.][]{2003Voit} use instead $\xi^{\prime} = 1-r_{\rm sh}/r_{\rm ta}$.} $\xi = r_{\rm sh}/r_{\rm ta}$, that will be solved consistently with other variables in our problem. We assume that the turnaround radius $r_{\rm ta}$ is twice the virial radius, as a consequence of the virial theorem. Therefore, we have that $r_{\rm sh}= 2\xi r_{\rm vir}$.

The equations for mass conservation and hydrostatic equilibrium of the gas write:
\begin{eqnarray}
\frac{dx}{dy} &= & \frac{h^2  \delta}{x^2} \left(\frac{K_1(y)}{P_1(y)}\right)^{3/5} \\
\frac{dP_1}{dy} & = & - \frac{m^{2/3} h^{8/3} \delta^{4/3}}{x^4} \frac{M(<x)}{\mvir}
\end{eqnarray}

 Those equations involve a spatial coordinate $x=r/r_{\rm vir}$ and a Lagrangian coordinate $y=M_{\rm gas}(<r)/f_{\rm b}\mvir$ associated to each infalling shell. The computation of the total enclosed mass $M(<x)$ within a certain radius $x$ requires knowledge of a total mass profile. We assume a NFW mass density model \citep{1997NFW} with concentration specified by \citet{2014vandenBosch}, i.e.~we maintain full consistency between our mass growth model and our mass profile evolution model. Calculation of halo profiles, enclosed mass and virial overdensities rely on the \textsc{Colossus} library \citep{2018Diemer}. This model also assumes that dark matter and gas first separate at the shock radius, that is to say, after the shock the dark matter continues to collapse towards the virial radius and forms a NFW profile, while the gas reaches hydrostatic equilibrium.
 
 This model must specify the post-shock entropy of a shell. We assume each accreted shell (labelled by the coordinate $y$) passes through a strong shock and its entropy is uniformly raised to a value $K_1^{\rm str}$. After the shock, it evolves adiabatically hence we can easily define a function $K_1(y)$ throughout the evolution of the model. We have:
\begin{equation}\label{eq:strong_shock_entropy}
K_1^{\rm str}(y) = \frac{1}{3 \delta^{1/3}} \left( \frac{y}{\eta \times h} \right)^{2/3} \left(1-\xi\right)^{4/3}
\end{equation}
where $\eta, h$ are taken at the time at which shell $y$ is accreted and $\xi$ is the shock radius of the cluster at this time.
Finally, the following boundary conditions close the set of equations, still under the assumption of a strong shock:
\begin{eqnarray}
P_1(y=1) & = & \frac{4 \sqrt{2}}{3} m^{2/3} h^{8/3} \delta^{4/3} \eta \sqrt{\frac{1-\xi}{(2 \xi)^5}} \label{eq:strong_shock_pressure}\\
x(y=1) & = & 2\xi \\
x(y=0) & = & 0.
\end{eqnarray}

We define a series of time steps at which we solve the problem, starting from earlier times and progressing towards $z=0$. For practical numerical reasons, we evenly space the logarithm of the total accreted gas mass ($M_{\rm gas} = f_{\rm b} \mvir$). At each time step we solve the above differential equations with \textsc{Scipy}'s \texttt{odeint} and we simultaneously search for $\xi$ using an iterative method.

	\subsection{Preheating}

As a first extension to \citet{2013McCourt} model, we consider the case of infalling gas being heated before its accretion onto the existing halo. We correct Eq.~\ref{eq:strong_shock_entropy} accounting for the entropy of the preheated gas, $K_{*}$, following \citet{2003Voit}:
\begin{multline}
K_1^{\rm sh} = K_1^{\rm str} \times \left( \frac{1+ \sqrt{1+2 q_K}}{2} + \frac{2 q_K}{5} \right) \\
\times \left( 1+ \frac{3 q_K}{1 +q_K+\sqrt{1+2 q_K}} \right)^{5/3}
\end{multline}
with $q_K = 10 K_{*}/4^{8/3} K_1^{\rm str}$.

Similarly, the pressure of the gas at the shock radius (Eq.~\ref{eq:strong_shock_pressure}) must be multiplied by a factor $\left( 1+\sqrt{1+2 q_K} \right)/2 + 2 q_K/5$.

	\subsection{Implementation of `baryon decoupling'}
	
\citet{2025Molendi} proposed a variation to the above model by introducing `baryon decoupling'. In short, accretion of baryons in the hot gas phase decouple from that of dark matter due to feedback processes, a phenomenon predominantly occurring at halo masses around $10^{13}\,M_{\odot}$. Consequently the rate of accreted gas is generally lower than $f_{\rm b}$ times the rate of accreted (total) matter. \citet{2025Molendi} prescribes an empirical, flexible formula for the gas fraction (computed within the virial radius) as a function of total halo mass. In our formalism, this translates into ascribing to each accreted shell a gas fraction $f^*$ given by:
\begin{equation}
f^* = f_{\rm gas} \left(1 + \frac{d \ln f_{\rm gas}}{d \ln \mvir} \right)
\end{equation}
where $f_{\rm gas} = M_{\rm gas}(<r_{\rm sh})/\mvir$. The evolution of $f_{\rm gas}$ is fully specified with a formula involving parameters $l_{\rm m}$, $l_{\rm n}$ and $l_{\sigma}$:
\begin{equation}\label{eq:fgas_decoupling_formula}
\log_{10} \left( \frac{f_{\rm gas}}{  f_{\rm b}} \right) = l_{\rm n} \exp\left[ - \frac{1}{2} \left( \frac{\log_{10} \mvir - l_{\rm m}}{l_{\sigma}}\right)^2 \right]
\end{equation}

The accretion model presented above needs to incorporate the following adjustments. The post-shock entropy (Eq.~\ref{eq:strong_shock_entropy}) must be multiplied by a factor $(f_{\rm b}/f^*)^{2/3}$; similarly the pressure at the shock radius (Eq.~\ref{eq:strong_shock_pressure}) is multiplied by a factor $f^*/f_{\rm b}$. We keep the Lagrangian variable $y$ to describe our problem and we use that $M_{\rm gas}(<x) = M(<x) f_{\rm gas}(<x)$ to update its value at each step of the solver. Besides the reorganisation of the shells required so to fulfil the hydrostatic equilibrium, no rearrangement of matter between shells does take place in this model.

Our main difference with the original implementation of `baryon decoupling' is our shock radius $\xi$ being a unknown variable in the problem, while the original paper assumes the shock occurs at the virial radius (i.e.~$\xi_{\rm M25}=1/2$). In practice, this change induces modifications only in the core of the clusters, where both models are in fact unreliable due to the very short cooling times of the gas. We have otherwise verified that our model gives entropy and density profiles in good agreement with those shown in \citet{2025Molendi} when using identical input parameters. For simplicity reasons, our model does not include corrections for non-thermal pressure support, nor did we introduce a radial gradient in entropy at the shock radius \citep[e.g.~Sect.~6 in][]{2025Molendi}.

	\subsection{Assumption for $f_{\rm b}$}\label{app:fb_minus_fstar}

\begin{figure*}
   \centering
	   \includegraphics[width=\linewidth]{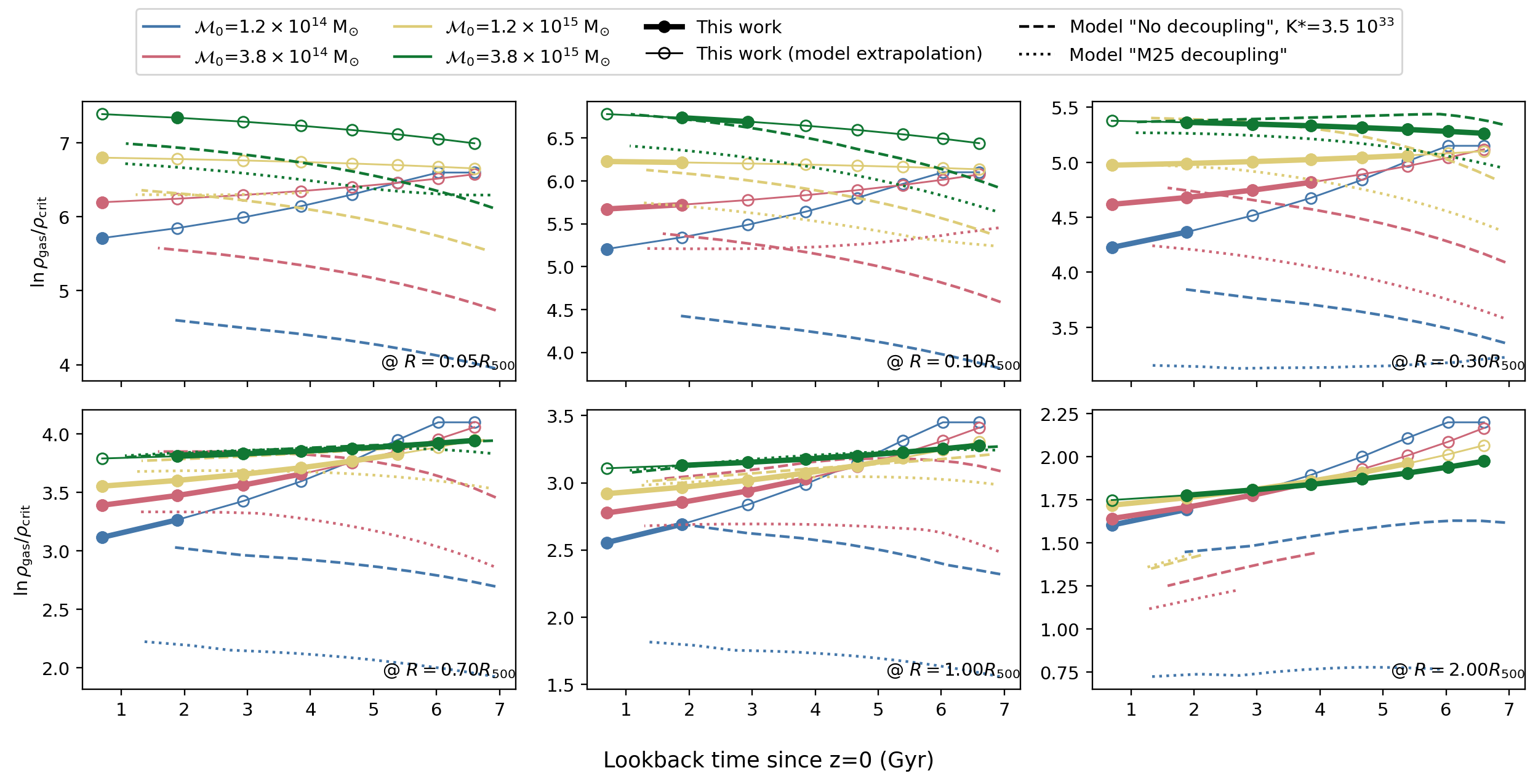}
   \caption{Figure similar to Fig.~\ref{fig:simutevol_model_comparison_1dmodels}, obtained by decreasing the assumed accreted gas fraction by a factor 0.75, i.e.~assuming 4\% of infalling matter reside outside the dark and hot phases (e.g.~in the form of stars). This choice brings closer agreement between data and model in the highest-mass track at all radii $x > 0.1$.}
    \label{fig:simutevol_model_comparison_1dmodels_fbminus4pc}
\end{figure*}

Given the formulas shown above, the retrieved density profiles scale proportionally with the parameter $f_{\rm b}$. Throughout this paper, we assume this parameter equals the cosmic baryon fraction, as is customary \citep[e.g.][]{2003Voit, 2025Molendi}. We may instead consider that part of the accreted baryons do not reside in the hot gaseous phase concerned by these accretion models, rather in the form of colder material such as stars, that do not play any role in shaping the gas thermodynamics. Fig.~\ref{fig:simutevol_model_comparison_1dmodels_fbminus4pc} shows the outcome of a computation similar to that shown in Fig.~\ref{fig:simutevol_model_comparison_1dmodels}, with the replacement of $f_{\rm b}$ by $f_{\rm b, hot} = (f_{\rm b} - f_{*})$. We specifically set $f_{*} = 4\%$ in this calculation to bring the closest agreement between data in our highest $\mvirfinal$ bin and calculations of both accretion models, by automatically decreasing predicted profiles by a factor $1-f_{*}/f_{\rm b} \simeq 0.75$.

\FloatBarrier

\section{Impact of total mass uncertainties}

\begin{figure*}[h!]
            \includegraphics[width=\linewidth]{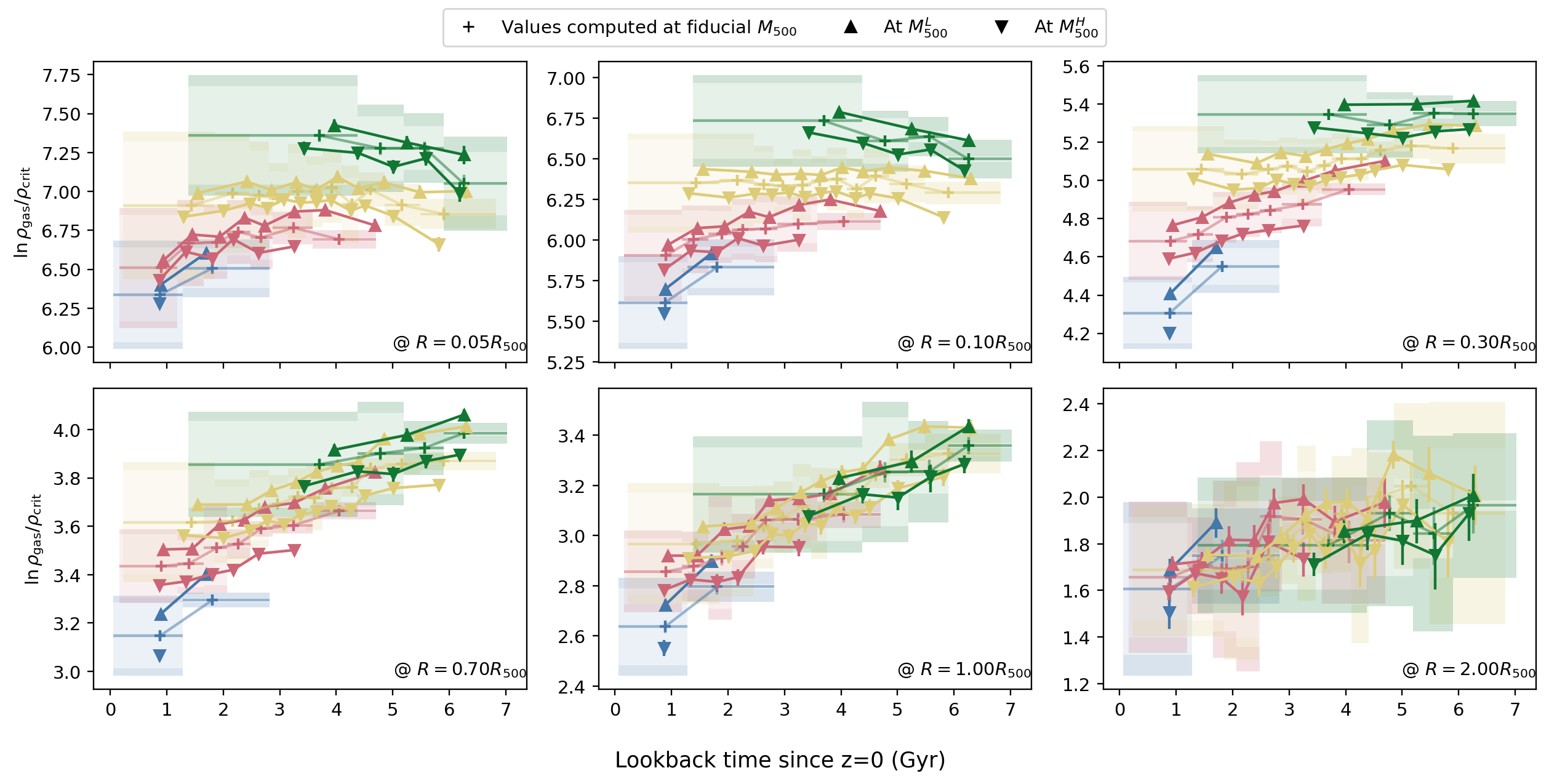}
      \caption{Impact of mass uncertainties on the determination of scaled gas density profiles in bins of epoch and growth track. This figure is similar to Fig.~\ref{fig:pnormevol}, light curves and shading are reproduced from this figure, obtained with the fiducial values of masses $\mcinqcent$ listed in the eRASS1 cluster catalogue. Triangle symbols show the same quantities computed with the lower and upper boundary of the 68\% confidence interval $[\mcinqcent^L, \mcinqcent^H]$ for each cluster.}
         \label{fig:pnormevol_m500var}
\end{figure*}

Pale colours in Fig.~\ref{fig:pnormevol_m500var} reproduces the curves shown in Fig.~\ref{fig:pnormevol}. These were computed by assigning to each cluster in the sample the median of its $\mcinqcent$ PDF, which constitutes our fiducial analysis.
We added the points computed with the same method, but assigning the value $\mcinqcent^L$ (resp.~$\mcinqcent^H$) for all clusters in the catalogue, that being the lower (resp.~upper) bound of the 68\% confidence interval for mass $\mcinqcent$, as defined in \citet{2024Bulbul}, their Eq.~5. As discussed in Sect.~\ref{sect:systematics_mass}, changing the value of mass in our analysis has two main consequences. First, the population in each growth track bin (Fig.~\ref{fig:sample_mz}) slightly changes. Second, the value of $\rcinqcent$ for each cluster becomes systematically lower when setting $\mcinqcent^L$ (conversely for $\mcinqcent^H$), hence the value of density at fixed $x=r/\rcinqcent$ becomes higher (resp.~lower). The second effect has a dominant impact on the results shown in Fig.~\ref{fig:pnormevol_m500var}; however the overall trends and ordering across bins remains similar as in the fiducial case.

This short analysis does not account for the covariance between estimated mass and density profile shape, that is unavoidable due to the assumed scaling between count-rate and mass. A full, consistent treatment including uncertainties on $\mcinqcent$ and model fit uncertainties is reported for future analyses and likely requires extensive numerical effort, that is beyond the scope of this study.

\end{appendix}
\end{document}